\documentclass[%
 aip,
 amsmath,amssymb,
 reprint,%
]{revtex4-1}

\usepackage{graphicx}% Include figure files
\usepackage{dcolumn}% Align table columns on decimal point
\usepackage{bm}% bold math

\usepackage[utf8]{inputenc}
\usepackage[T1]{fontenc}
\usepackage{mathptmx}
\usepackage{etoolbox}
\usepackage{multirow}
\usepackage{caption}
\usepackage{subcaption}

\makeatletter
\def\@email#1#2{%
 \endgroup
 \patchcmd{\titleblock@produce}
  {\frontmatter@RRAPformat}
  {\frontmatter@RRAPformat{\produce@RRAP{*#1\href{mailto:#2}{#2}}}\frontmatter@RRAPformat}
  {}{}
}%
\makeatother
\begin{document}

\preprint{AIP/123-QED}

\title[A patch-based adversarial wall model for large-eddy simulation of separated flows]{A patch-based adversarial wall model for large-eddy simulation of separated flows\\}
\author{Takumi Endo}
 \email{takumi.endo@tum.de}
\author{Thomas Indinger}%
\affiliation{ 
Chair of Aerodynamics and Fluid Mechanics, 
Technical University of Munich, Boltzmann str.\ 15, 85748 Garching bei M\"{u}nchen, Germany.
}%

\date{\today}% It is always \today, today,

\begin{abstract}
Wall-modeled large eddy simulation avoids resolving the near-wall region, but many conventional wall models---and recent machine-learning ones---rely on the equilibrium assumption and struggle with separated flows.
This study proposes a patch-based adversarial wall model that estimates wall shear stress from local outer-layer flow information. A $12\times12$ wall-parallel patch of seven flow quantities is mapped to local wall stresses by a U-Net generator trained in a Wasserstein generative adversarial network for a periodic hill flow at $Re = 5600$.
\textit{A priori} tests show the pressure-gradient inputs are needed for the windward skin-friction peak and, with the present loss function, the adversarial term for locating the wall-stress pattern and retaining its temporal variability.
Coupled with Large Eddy Simulation (LES) through a body force at the training condition (hill-shape parameter $\alpha = 1.0$), the model predicts reattachment within 0.2 hill heights of Direct Numerical Simulation (DNS) and reduces the separation-length error from $-31\%$ (no wall model) and $-40\%$ (equilibrium wall model) to $-7\%$; imposing the reference mean wall stress gives a comparable mean flow. Without retraining, it is closer to the DNS than both baselines in separation length and reattachment point at an unseen Reynolds number ($Re = 10595$), though not in mean velocity. For unseen geometries, the improvement is not consistent: it is closer to the DNS at $\alpha = 1.5$, whereas at $\alpha = 0.8$ the reattachment point depends strongly on the detection criterion. It costs $0.4\%$ of wall-resolved LES and 1.2 times the equilibrium wall model.
\end{abstract}

\maketitle
\noindent\textit{The following article has been submitted to Physics of Fluids. After it is published, it will be found at \url{https://pubs.aip.org/aip/pof}.}\par\medskip

\section{Introduction}
\label{sec:1}

High-Reynolds-number turbulent flows with separation are ubiquitous in engineering applications such as automobiles, aircraft, and turbomachinery. The accuracy of near-wall turbulence structures directly impacts aerodynamic design.

Direct Numerical Simulation (DNS) is the most reliable method because it resolves structures down to the Kolmogorov scale.
However, the number of grid points scales as $Re^{9/4}$, making computational costs prohibitively high at Reynolds numbers relevant to engineering applications \cite{chapman1979computational}.

Large Eddy Simulation (LES), on the other hand, directly resolves only large-scale vortices and reduces computational cost by modeling sub-grid-scale (SGS) structures.
However, resolving the fine-scale turbulent structures in the near-wall region requires a grid size proportional to $Re^{13/7}$, making it still too costly for full-scale engineering simulations \cite{choi2012grid}.
Piomelli and Balaras \cite{piomelli_wall-layer_2002} investigated the number of grid cells required for boundary layer analysis and confirmed that 99$\%$ of the grid cells are needed for analyzing the inner layer. Therefore, it is clear that in flows with this Reynolds number, the number of grid cells in the inner layer is critical.

In this context, a technique known as a ``wall model'' that models the region near the wall surface has been proposed.
Wall-modeling approaches are generally categorized into two frameworks: Hybrid Reynolds-averaged Navier–Stokes (RANS)-LES methods and Wall-Stress Models.
The former solves the near-wall region using RANS and the outer region using LES, is collectively referred to as Detached Eddy Simulation and is widely used \cite{spalart1997comments}.
Although widely used in engineering applications, these approaches suffer from persistent challenges in achieving a smooth, consistent coupling between the RANS and LES regions \cite{spalart2006new, shur2008hybrid, spalart2009detached}.
On the other hand, the latter models wall shear stress using data obtained away from the wall surface and uses it as a boundary condition.
Deardorff and Schumann proposed an early LES wall model \cite{deardorff1970numerical, schumann1975subgrid}. Designed for surface boundary layers and channel flows, it assumes a local equilibrium between the wall shear stress and the velocity at the first grid level via the log-law.
In addition, Log-Layer Mismatch (LLM) is often mentioned and is caused by underestimation or overestimation of the wall shear stress.
Kawai and Larsson mentioned that using information from an outer layer slightly away from the wall as the input height dramatically improved the LLM \cite{kawai_wall-modeling_2012}.
Yang \textit{et al.} conducted a detailed investigation into the effects of local filtering in LES on log-layer mismatch, revealing that this implicit influence of LES plays a role \cite{yang2017log}.

However, under conditions involving adverse pressure gradients or separation, the flow near the wall deviates significantly from local equilibrium. The standard law of the wall no longer provides reliable velocity-stress relationships, and this correlation breaks down completely in the vicinity of the separation and reattachment points. Consequently, estimating wall shear stress from a single-point velocity measurement away from the wall using a fixed correlation is difficult, posing a fundamental challenge for existing wall models.

In this respect, several non-equilibrium wall models have been proposed to account for the effects neglected by the equilibrium assumption. Balaras \textit{et al.}~\cite{balaras1996two} and Cabot and Moin~\cite{cabot2000approximate} proposed solving simplified governing equations---either RANS or boundary-layer equations---in a thin subgrid region near the wall, retaining the pressure-gradient and convection terms that are omitted in equilibrium models. This approach enabled the prediction of attached flows under mild pressure gradients and, to some extent, simple separation. Building on this idea, Wang and Moin~\cite{wang2002dynamic} and Kawai and Larsson~\cite{kawai2013dynamic} introduced modifications to the eddy-viscosity coefficient to better capture non-equilibrium effects near separation. Park and Moin~\cite{park2014improved} further extended this framework by solving the three-dimensional thin-shear-layer RANS equations in the near-wall region, yielding the dynamic non-equilibrium wall model capable of capturing more general unsteady effects.
Manhart \textit{et al.}~\cite{manhart2008near} used DNS of the periodic hill flow, a non-equilibrium flow with strong pressure gradients, to assess near-wall scalings that extend the law of the wall to adverse-pressure-gradient conditions. Building on this work, Duprat \textit{et al.}~\cite{duprat2011wall} proposed a wall-layer model whose velocity scale combines the friction velocity and a pressure-gradient velocity scale, so that the same model can be applied in both the viscous sublayer and the inertial region without changing its parameters, and assessed it in LES of the periodic hill flow.

Despite these advances, both equilibrium and non-equilibrium wall models exhibit notable limitations when applied to flows with strong pressure gradients~\cite{larsson2016large, bose2018wall}. For instance, in simulations of the NACA4412 airfoil, even the non-equilibrium model of Kawai and Larsson~\cite{kawai2013dynamic} showed clear discrepancies with experimental data. Similarly, for periodic hill flow, Balakumar \textit{et al.}~\cite{balakumar2014dns} reported notable differences between equilibrium and non-equilibrium model predictions, although Bose and Park~\cite{bose2018wall} suggested that these discrepancies might be partly attributable to the numerical methods employed rather than the wall models themselves.

Because the law-of-the-wall correlation no longer holds under strong pressure gradients, the velocity--stress relationship becomes a complex, nonlinear mapping that is difficult to capture with prescribed functional forms. This motivates data-driven approaches that can learn such mappings directly. The resolved flow above the wall that carries this information is spatially organized, multi-scale, and geometry-dependent, so that extracting it can be regarded as a pattern-recognition problem. Neural networks (NNs) are well suited to this task because their nonlinearity allows them to extract such features. Convolutional architectures, in particular, are especially effective at capturing the local, multi-scale spatial patterns involved. Reflecting this strength, NNs have been applied extensively to a wide range of turbulence problems~\cite{kutz2017deep,brunton2020machine}, and a number of machine-learning-based wall models have been proposed, as reviewed by Vadrot \textit{et al.}~\cite{vadrot_survey_2023}.

A useful way to organize these models is by the spatial support of their input---that is, how much of the surrounding flow each model uses to predict the wall shear stress at a given location. Most Feed-Forward Neural Network (FFNN) approaches are pointwise: they map quantities sampled at a single off-wall location to the local wall stress \cite{yang_predictive_2019, huang_wall-modeled_2019, huang_bayesian_2021, zhou_wall_2021, maejima_physics-informed_2024, lozano2020self, lozano2023machine}. While this pointwise formulation is computationally inexpensive and easily coupled to LES, it suffers from a fundamental limitation in non-equilibrium flows. Specifically, although a neural network can, in principle, learn a nonlinear velocity--stress mapping, a single off-wall sample lacks the spatial context---the surrounding outer-layer flow and its upstream history---that is relevant to separation and reattachment. Enriching the pointwise input with additional variables, such as the pressure gradient, mitigates but does not remove this limitation, because the missing information is spatial in nature rather than a matter of which local quantities are sampled. Convolutional Neural Networks (CNN)-based approaches \cite{tabe_jamaat_priori_2023, tabe_jamaat_posteriori_2024}, by contrast, take a wall-parallel plane as input and can therefore capture these spatial correlations.
Generative adversarial networks (GANs), first introduced by Goodfellow \textit{et al.}~\cite{goodfellow_generative_2014}, offer a further option. Compared with CNNs trained solely with mean squared error (MSE) loss, GANs better preserve high-wavenumber components, which is important for reproducing the fine spatial structure of wall shear stress. GANs have demonstrated high accuracy in fluid-dynamics applications, including flow-field estimation and reconstruction~\cite{guemes2021coarse, cuellar_effects_2024, cuellar2024three}, modeling~\cite{maejima2025unsupervised}, and super-resolution~\cite{xie2018tempogan, kim2021unsupervised}.
Endo \textit{et al.}~\cite{Endo2025ETMM} applied a GAN to wall modeling. Like the CNN-based approaches, their model takes the entire wall-parallel plane as input, thereby capturing the global spatial structure. The predicted wall-shear-stress distribution closely matched the high-resolution data, and imposing the prediction as a body-force term reproduced flow fields that were close to those of the high-resolution simulations. However, because the network operates on the entire field, it is tied to a specific domain size and grid resolution, which limits its transferability across different geometries and its scalability to large engineering configurations.
Endo and Indinger~\cite{endo2027aiaa} subsequently extended the model to the periodic hill flow and made a preliminary assessment of the use of local flow information. That model was validated only on the training geometry, where it gave results closer to those of the high-resolution simulation than the coarse simulation did. Owing to its choice of input quantities and its feedback through the eddy viscosity, however, it was not a general-purpose wall model.

The present model differs from these earlier works in that the full-plane GAN is replaced by a U-Net generator acting on a local wall-parallel patch, so that the model does not depend on the domain size, and, unlike Endo and Indinger~\cite{endo2027aiaa}, the predicted stress is imposed through a body force rather than through the eddy viscosity. The model is also evaluated at a Reynolds number and on geometries not included in the training set.
Reinforcement Learning (RL) has likewise been used to construct wall models \cite{bae_scientific_2022, zhou2023wall, cato2026development}, differing in the training paradigm rather than in the spatial support of the input.
Despite these advances, most of these models have been validated only for flat-channel flow or zero-pressure-gradient boundary layers, and their applicability to separated flows under pressure gradients remains limited.
These observations point to a gap: a model that is spatially local yet captures the surrounding flow structure---using a compact neighborhood rather than a single point or the entire wall-parallel plane---would combine the scalability and transferability of pointwise models with the structural awareness of field-based ones. Such a model rests on the assumption, discussed in Section~\ref{sec:3A}, that the information needed to estimate the wall shear stress is contained in a local region of the resolved outer-layer flow.

Building on the preceding discussion, existing wall models face two major challenges. First, their predictions break down under adverse pressure gradients and flow separation. Second, they generalize poorly across Reynolds numbers and geometries.

To address these challenges, the present study investigates whether a patch-based adversarial model can predict wall shear stress in separated turbulent flows using local outer-layer flow information and how such a model performs when coupled online with LES. Because the model is trained on coarse-grid inputs and fine-grid targets that are not time-synchronized, it is assessed by the statistics of the predicted wall stress and the resulting LES rather than by instantaneous reconstruction.
The main findings of this study are as follows. First, in \textit{a priori} tests with the tiled assembly used in training, the model predicts, from local outer-layer patches, wall-shear-stress distributions whose mean, temporal fluctuations, and spectra agree with those of the coarse-grained wall-resolved LES (WRLES). In the present loss formulation, the adversarial term is necessary to place the mean pattern at the correct location and to preserve fluctuations. Second, when coupled with LES at the training condition, the model reduces the error of the separation length from $-30.9\%$ (no wall model) and $-40.0\%$ (equilibrium wall model) to $-7.0\%$, and predicts the reattachment point within $0.17H$ of the DNS, where $H$ is the hill height. The mean flow is comparable to that obtained by imposing the reference mean wall shear stress. Third, without retraining, at a higher Reynolds number on the training geometry ($Re = 10595$) and on a geometry outside the training range ($\alpha = 1.5$), the model is closer to the DNS than both the simulation without a wall model and the equilibrium wall model, in both the separation length and the reattachment point. At $Re = 10595$, however, the mean velocity profiles are not visibly improved, and the reattachment point is determined from the wall stress in the first cell, which is directly influenced by the coupling. For the intermediate geometry ($\alpha = 0.8$), the reattachment point depends strongly on the detection criterion. Fourth, the computational cost is about $0.4\%$ of that of WRLES and about 1.2 times that of the equilibrium wall model on the same grid.
As with existing wall models, the present method has parameters chosen for the problem: the relaxation factor $\gamma$, the update interval $N$, the input height, and the patch size. The input height and the patch size are chosen in Section~\ref{sec:4}, and $\gamma$ and $N$ in coupled simulations at the training condition (Section~\ref{sec:coupling_sensitivity}). They are kept unchanged for all other conditions; the input height is in outer units.

The remainder of this paper is organized as follows. Section~\ref{sec:2} describes the numerical setting, and Section~\ref{sec:3} presents the proposed wall-modeling methodology. Section~\ref{sec:4} reports an ablation study, and Section~\ref{sec:aposteriori} presents the \textit{a posteriori} results. Section~\ref{sec:generalization} evaluates the model's generalizability, and Section~\ref{sec:cost} examines its computational cost. Finally, Section~\ref{sec:conclusions} concludes the paper.

\section{Numerical Settings}
\label{sec:2}

\subsection{Computational domain and flow configuration}

In the present study, the periodic hill flow is considered. The periodic hill flow exhibits both adverse and favorable pressure gradients near the inlet and outlet, making it well-suited for the construction of a wall model under pressure gradients, which is the objective of the present study. In addition, this configuration has been studied extensively, and several reference databases are available. Fr{\"o}hlich \textit{et al.} performed a highly resolved LES of the periodic hill flow, which has become a benchmark for this configuration~\cite{frohlich2005highly}. Breuer \textit{et al.} conducted numerical simulations and experiments over a wide range of Reynolds numbers~\cite{breuer2009flow}. Xiao \textit{et al.} performed DNS at $Re=5600$ for a family of hill geometries with different values of the hill shape parameter~\cite{xiao_flows_2020}. All walls are treated as hydraulically smooth, and surface roughness is not considered in the present study. The present study addresses engineering LES, in which the wall shear stress is estimated from the resolved outer-layer flow; the inverse problem of inferring outer-layer properties from wall information, as in atmospheric boundary layers, is not considered.

\begin{figure*}[t]
    \centering
    \includegraphics[width=0.8\textwidth]{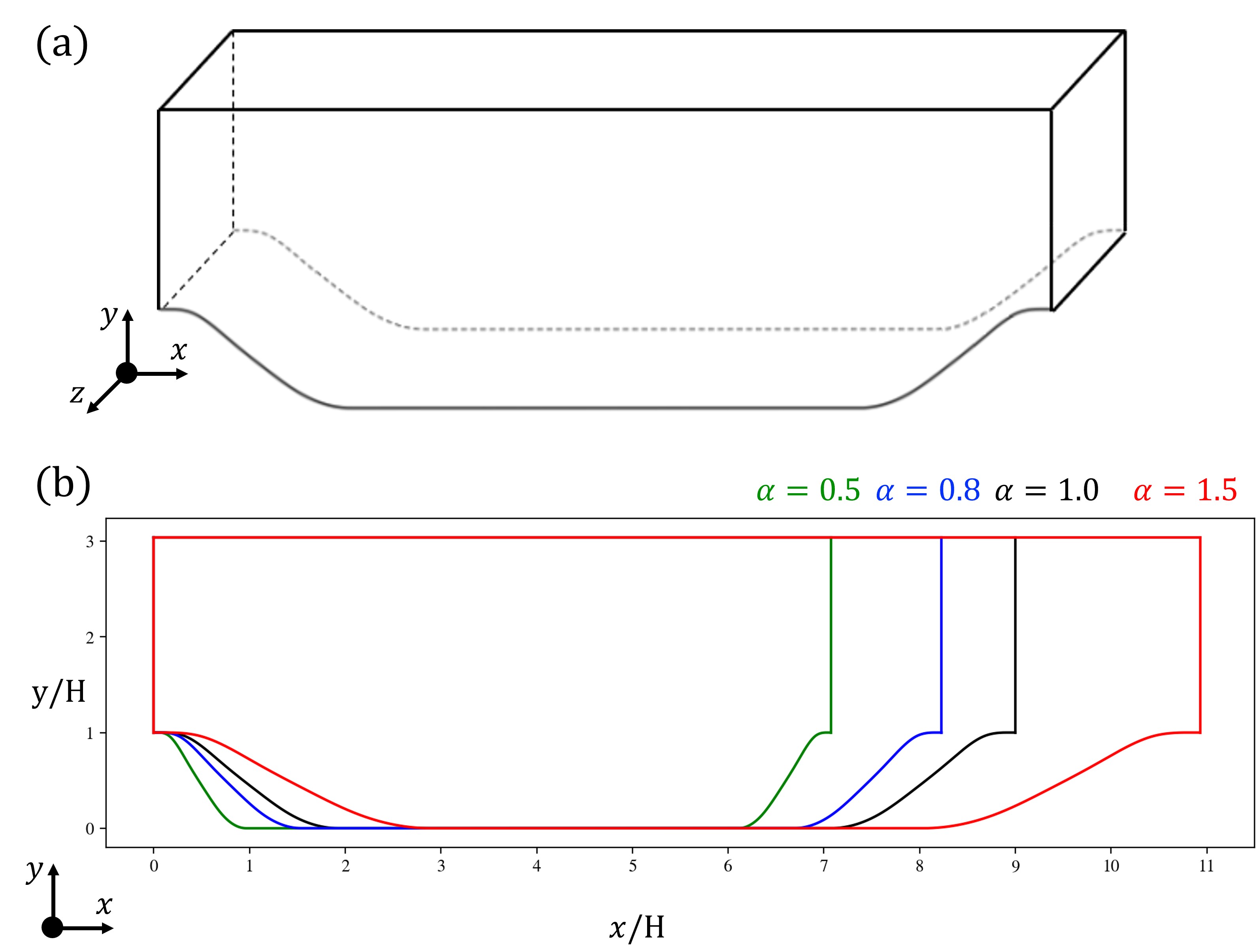}
    \caption{(a) Schematic of the periodic hill flow, and (b) the $x$--$y$ plane for an $\boldsymbol{\alpha}$ factor of 0.5, 0.8, 1.0, and 1.5.}
    \label{fig:domain}
\end{figure*}

The streamwise direction is denoted by $x$, the wall-normal direction by $y$, and the spanwise direction by $z$.
The periodic hill geometry is constructed following Xiao \textit{et al.}~\cite{xiao_flows_2020}.
As shown in Fig.~\ref{fig:domain}, the total streamwise domain length is determined by the hill shape parameter $\alpha$ as
\begin{equation}
    \frac{L_x}{H} = 3.858\alpha + 5.142,
\end{equation}
where $L_x$ is the streamwise domain length and $H$ is the hill height.
In the present study, four domain configurations are considered, namely $\alpha = 0.5$, $\alpha = 0.8$, $\alpha = 1.0$, and $\alpha = 1.5$. Fig.~\ref{fig:domain} shows the computational domain of the present study together with the $x$--$y$ plane for each value of $\alpha$.

The flow rate is kept constant, so that the bulk velocity $U_b$ above the hill crest, $U_b = \frac{1}{L_y - H}\int_{H}^{L_y} \langle u \rangle \,\mathrm{d}y$ at $x = 0$, is fixed.
Periodic boundary conditions are imposed in the streamwise and spanwise directions, and no-slip boundary conditions are applied at the top and bottom walls.

\subsection{Governing equations and SGS model}

The LES used in this study is based on governing equations obtained by spatially filtering the incompressible Navier--Stokes equation and the continuity equation. The filtered velocity field and pressure satisfy the following equations:
\begin{equation}
    \frac{\partial \widetilde{u}_i}{\partial t}
    + \widetilde{u}_j \frac{\partial \widetilde{u}_i}{\partial x_j}
    = -\frac{\partial \widetilde{p}}{\partial x_i}
    + \frac{1}{Re} \frac{\partial^2 \widetilde{u}_i}{\partial x_j \partial x_j}
    - \frac{\partial \tau^{\mathrm{sgs}}_{ij}}{\partial x_j}
    + f_i,
    \label{eq:navier}
\end{equation}
\begin{equation}
    \frac{\partial \widetilde{u}_i}{\partial x_i} = 0,
    \label{eq:conti}
\end{equation}
where $\tau^{\mathrm{sgs}}_{ij}$ is the subgrid-scale (SGS) stress tensor, representing unresolved-scale turbulent effects, and $f_i$ is the body force used for the wall-model coupling (Sec.~\ref{sec:3}; $f_i = 0$ in all other simulations). The SGS stresses are modeled based on the eddy viscosity assumption as
\begin{equation}
    \tau^{\mathrm{sgs}}_{ij} - \frac{1}{3} \tau^{\mathrm{sgs}}_{kk} \delta_{ij} = -2 \nu_{\mathrm{sgs}} \widetilde{S}_{ij},
\end{equation}
where $\widetilde{S}_{ij}$ is the resolved-scale strain rate tensor.
For the sub-grid-scale model, the Wall-Adapting Local Eddy-viscosity (WALE) model proposed by Ducros \textit{et al.}~\cite{ducros_wall-adapting_1998} is used.
The WALE model ensures appropriate scaling properties near walls by evaluating the eddy viscosity using a dimensionless quantity derived from the square of the velocity gradient tensor.

For comparison, a wall-modeled LES (WMLES) based on an equilibrium wall law is employed using the OpenFOAM library developed by Mukha \textit{et al.}~\cite{mukha2019library}, hereafter called Conventional WMLES (CWMLES). The friction velocity $u_\tau$ is obtained from the wall-parallel velocity $u_s$ sampled at the wall distance $y_s$ by solving Spalding's law,
\begin{equation}
    y^+ = u^+ + e^{-\kappa B}\left[ e^{\kappa u^+} - 1 - \kappa u^+ - \frac{(\kappa u^+)^2}{2} - \frac{(\kappa u^+)^3}{6} \right],
\end{equation}
with $u^+ = u_s/u_\tau$, $y^+ = y_s u_\tau/\nu$, $\kappa = 0.4$ and $B = 5.5$. Spalding's law covers the viscous sublayer, the buffer layer, and the logarithmic region.
Following Kawai and Larsson~\cite{kawai_wall-modeling_2012}, the velocity is sampled away from the wall, at the same wall distance as the input of the proposed model ($y_s = y_h$, Table~\ref{tab:grid}); the same setting is used on the lower and the upper wall.
The wall shear stress $\tau_w = \rho u_\tau^2$ obtained in this way is imposed as the boundary condition of the LES. Its $C_{f,x}$ is the wall shear stress computed by OpenFOAM with the wall eddy viscosity set by the wall model, i.e.\ the modeled stress itself. %
This model assumes local equilibrium between the wall shear stress and the sampled velocity.

\subsection{Numerical setups}
All simulations are performed using the open-source finite-volume solver $OpenFOAM\text{-}v2206$~\cite{openfoam2206}. Second-order finite-volume schemes are used for spatial discretization, with second-order accuracy for time integration.

Following Xiao \textit{et al.}~\cite{xiao_flows_2020}, the computations are carried out at Reynolds numbers $Re = U_b H/\nu$ of 5600 and 10595, defined using $H$ as the reference length, $U_b$ as the reference velocity, and the kinematic viscosity $\nu$.

Two types of grids are prepared in the present study: a fine grid for the WRLES and a coarse grid. On the coarse grid, the wall-under-resolved LES (WURLES) uses the no-slip condition without a wall model, so that its wall shear stress is obtained from the velocity gradient across the first cell, whose center lies at $\Delta y_1^+ \approx 3$--$22$ (Table~\ref{tab:grid}). On the same coarse grid, the CWMLES is carried out as a comparison case, together with the GAN-based WMLES (GWMLES) proposed in the present study. In CWMLES and GWMLES, the respective wall models are applied to both the lower and upper walls, and all quantities are evaluated on the lower wall unless stated otherwise (the upper wall is discussed in Sec.~\ref{sec:pmles}). In addition, a control simulation, prescribed-mean wall-stress LES (PMLES), is carried out at $Re=5600$, $\alpha=1.0$, in which the time- and span-averaged WRLES wall shear stress, coarse-grained onto the LES grid, is imposed through the same body-force coupling as in GWMLES without the network (Sec.~\ref{sec:aposteriori}).
Regarding grid resolution, relative to the DNS of Xiao \textit{et al.}~\cite{xiao_flows_2020}, the WRLES grid is twice as coarse in each direction, and the coarse grid is eight times as coarse in the streamwise and spanwise directions and twelve times as coarse in the wall-normal direction.

The grid configurations and input heights for the wall models are summarized in Table~\ref{tab:grid}.

\begin{table*}[t]
    \centering
    \caption{Grid configurations. $L_y=3.036H$ and $L_z=4.5H$ for all grids. ``Coarse'' denotes the grid of WURLES, CWMLES, GWMLES and PMLES (PMLES only at $Re=5600$, $\alpha=1.0$). 
    $\Delta y_1$ is the wall-normal distance of the first cell center from the wall face; the columns give its range along the lower wall, and $\Delta y_1^+$ gives the range of the time-mean first-cell distance in wall units along the lower wall (from WRLES and WURLES, respectively).
    $y_h$ is the height of the input plane of GWMLES, which is also the sampling height of CWMLES on both walls. In each grid column, the cell whose center is closest to the target height ($0.30H$) is selected; it is the $m$-th cell from the wall. 
    $y_h/H$ is the mean height of the centers of the selected cells. $y_h^+$ is evaluated with the minimum and maximum friction velocities on the lower wall, obtained from the range of $\Delta y_1^+$ with the smallest $\Delta y_1$.
    }
    \label{tab:grid} %
    \begin{tabular}{lcccccccc}
        \hline\hline
        Method & $Re$ & $\alpha$ & $L_x/H$ & $N_x \times N_y \times N_z$ & $\Delta y_1/H$ & $\Delta y_1^+$ & $m$ & $y_h/H$ ($y_h^+$) \\
        \hline
        \multirow{2}{*}{WRLES} & \multirow{2}{*}{5600} & 0.5 & 7.07 & $384 \times 192 \times 64$ & -- & 0.39--2.63 & -- & -- \\
         &  & 1.0 & 9.00 & $384 \times 192 \times 64$ & -- & 0.79--2.54 & -- & -- \\
        \hline
        \multirow{4}{*}{Coarse} & \multirow{4}{*}{5600} & 0.5 & 7.07 & $96 \times 32 \times 16$ & 0.021--0.030 & 3.4--12.4 & 5--7 & 0.305 (50--182) \\
         &  & 0.8 & 8.23 & $88 \times 32 \times 16$ & 0.022--0.033 & 4.2--14.3 & 5--7 & 0.337 (64--221) \\
         &  & 1.0 & 9.00 & $96 \times 32 \times 16$ & 0.022--0.033 & 5.3--13.5 & 5--7 & 0.305 (74--188) \\
         &  & 1.5 & 10.93 & $96 \times 32 \times 16$ & 0.022--0.033 & 4.9--12.3 & 5--7 & 0.333 (74--186) \\
        \hline
        Coarse & 10595 & 1.0 & 9.00 & $96 \times 32 \times 16$ & 0.022--0.033 & 9.1--21.6 & 5--7 & 0.305 (127--298) \\
        \hline\hline
    \end{tabular}
\end{table*}

At $Re=5600$, WRLES computations are performed for $\alpha = 0.5$ and $1.0$, and WURLES, CWMLES and GWMLES computations for $\alpha = 0.5$, $0.8$, $1.0$ and $1.5$; PMLES is performed for $\alpha = 1.0$. At $Re=10595$, WURLES, CWMLES, and GWMLES computations are performed for $\alpha = 1.0$.

\subsection{Validation against reference data}
\label{sec:validation}

\begin{figure*}[t]
    \centering
    \includegraphics[scale=0.6]{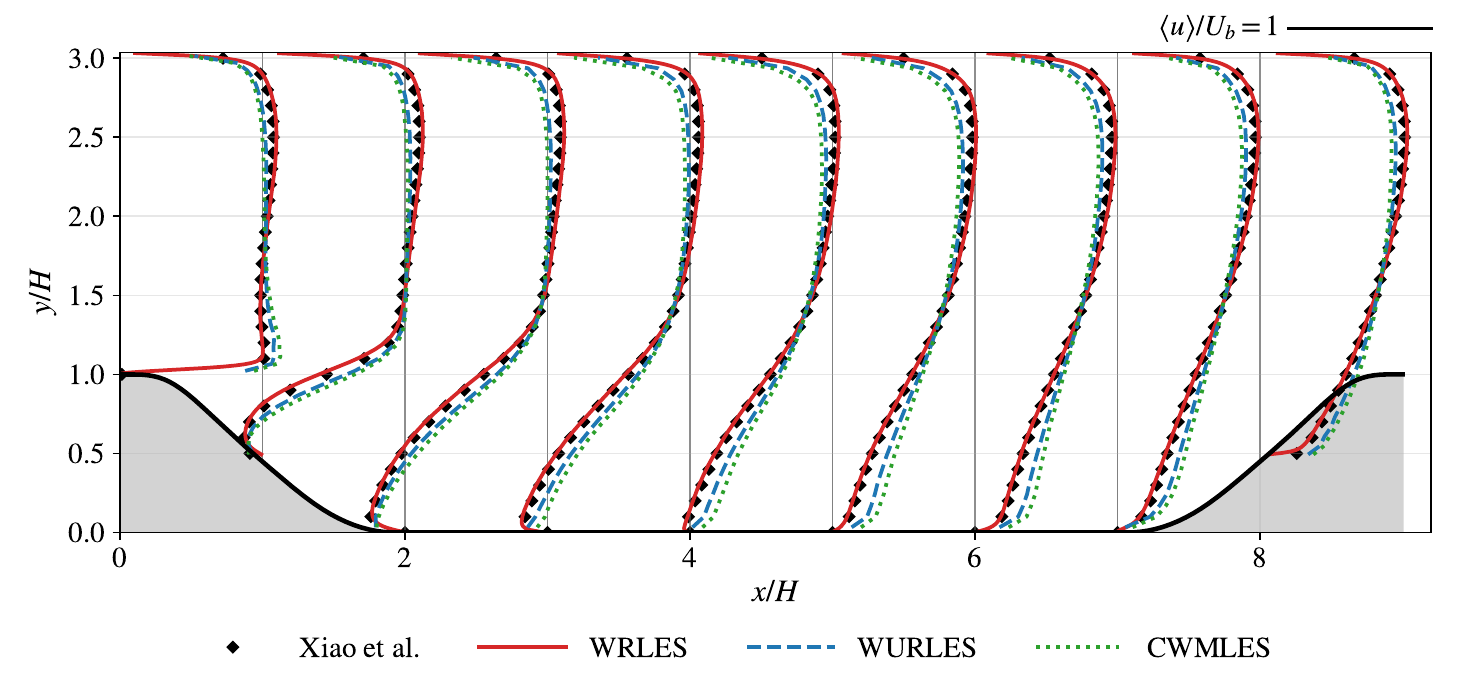}
    \caption{Mean streamwise velocity profiles at $x/H=0$--$8$ for $\alpha = 1.0$ at $Re=5600$. Black diamonds: DNS of Xiao \textit{et al.}~\cite{xiao_flows_2020}; red solid: WRLES; blue dashed: WURLES; green dotted: CWMLES. Each profile is offset by its streamwise location (thin vertical lines); the bar at the top right indicates $\langle u\rangle/U_b = 1$.}
    \label{fig:umean_val_1}
\end{figure*}

As shown in Section~\ref{sec:3}, the present study uses the high-resolution data (WRLES) as the reference for training and evaluation. For this reason, the degree to which the WRLES data agrees with previous studies is first verified. Likewise, the extent to which WURLES and CWMLES deviate from WRLES is examined.
Fig.~\ref{fig:umean_val_1} presents the mean streamwise velocity profiles at $x/H=0$--$8$ for $\alpha = 1.0$ at $Re=5600$, comparing the reference data of Xiao \textit{et al.}~\cite{xiao_flows_2020} with the present baseline simulations.

The WRLES results show good agreement with the reference data of Xiao \textit{et al.}~\cite{xiao_flows_2020} at all streamwise locations, including the adverse-pressure-gradient region on the leeward side of the hill, the flat-bottom region, and the favorable-pressure-gradient region on the windward side, confirming the validity of WRLES as the reference data in the present study.
In contrast, WURLES shows significant deviation from WRLES at all locations. CWMLES does not substantially improve on WURLES, and a significant discrepancy with WRLES remains throughout the computational domain.

\begin{figure*}[t]
    \centering
    \includegraphics[scale=0.6]{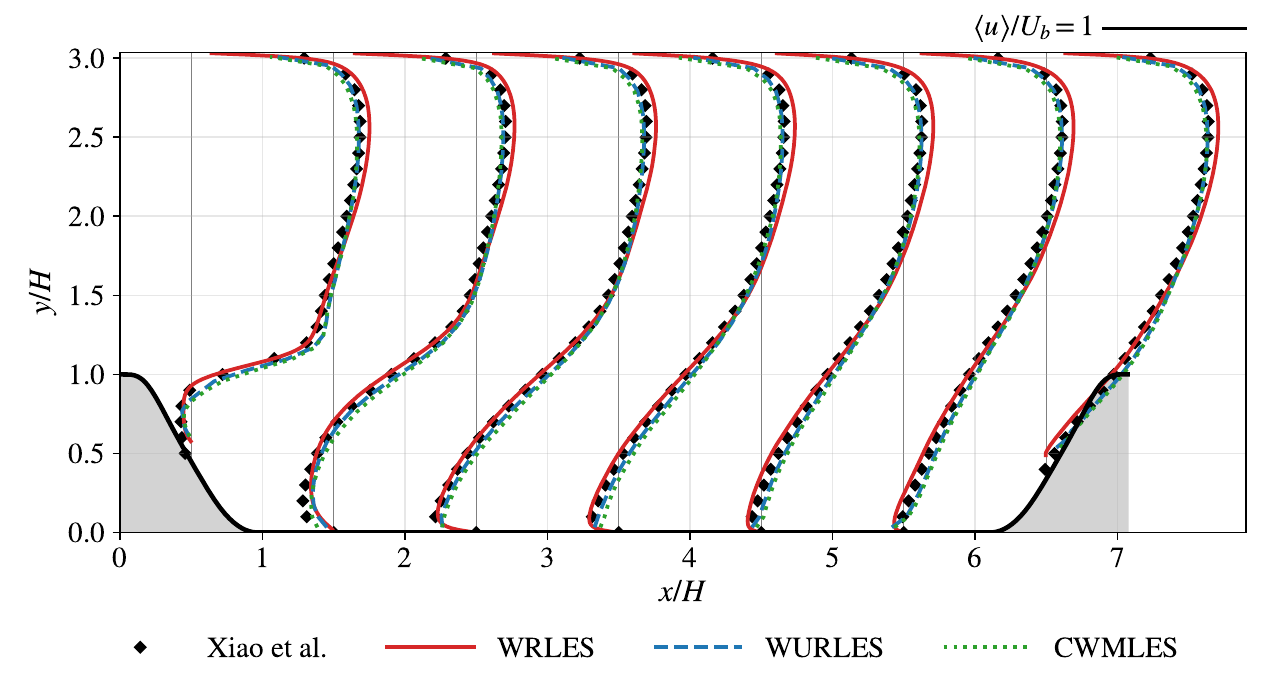}
    \caption{Mean streamwise velocity profiles at $x/H=0.5$--$6.5$ for $\alpha = 0.5$ at $Re=5600$. Line styles and offsets as in Fig.~\ref{fig:umean_val_1}.}
    \label{fig:umean_val_05}
\end{figure*}

Next, Fig.~\ref{fig:umean_val_05} presents the mean streamwise velocity profiles at $x/H=0.5$--$6.5$ for $\alpha = 0.5$ at $Re=5600$, comparing the reference data of Xiao \textit{et al.}~\cite{xiao_flows_2020} with the present baseline simulations.

As in the case of $\alpha = 1.0$, the WRLES results show sufficient agreement with the reference data of Xiao \textit{et al.}~\cite{xiao_flows_2020} at all streamwise locations, including the adverse-pressure-gradient region on the leeward side of the hill, the flat-bottom region, and the favorable-pressure-gradient region on the windward side.
Likewise, WURLES shows significant deviation from WRLES at all locations, and a discrepancy with WRLES remains for CWMLES throughout the computational domain.

In addition to the velocity profiles, the separation and reattachment points are compared with the reference data. They are obtained from the time- and span-averaged skin friction coefficient $C_{f,x} = 2\tau_{wx}/(\rho U_b^2)$, where $\tau_{wx}$ is the Cartesian $x$ component of the wall-shear-stress vector given by OpenFOAM, not the component along the sloped wall, and $\rho$ is the density. Throughout this paper, $\tau_{wx}$ denotes this quantity in the training targets, the network output and the evaluation of $C_{f,x}$. For WURLES, GWMLES and PMLES, this stress is computed by OpenFOAM from the velocity gradient at the wall with the effective viscosity $\nu + \nu_\mathrm{sgs}$, where the subgrid-scale viscosity at the wall is extrapolated from the first cell (zero-gradient condition); for CWMLES, the wall eddy viscosity is set by the wall model. Throughout this paper, $C_{f,x}$ denotes this time- and span-averaged value unless stated otherwise. Because $C_{f,x}$ can change sign more than once near separation and reattachment, the rule given in the caption of Table~\ref{tab:sep_a10_val} is used; the same rule is applied to all methods and cases in this paper. The results are summarized in Table~\ref{tab:sep_a10_val} and Table~\ref{tab:sep_a05_val}, comparing with the DNS results of Krank \textit{et al.}~\cite{krank2018direct} for $\alpha = 1.0$ and Xiao \textit{et al.}~\cite{xiao_flows_2020} for $\alpha = 0.5$.

\begin{table}[t]
  \caption{Separation point $x_\mathrm{sep}$, reattachment point $x_\mathrm{reat}$ and separation length $L_\mathrm{sep}$ at $Re=5600$, $\alpha=1.0$ (baseline simulations). $C_{f,x}$ is time- and span-averaged. The main recirculation region is the longest region of negative $C_{f,x}$ after merging negative segments separated by positive $C_{f,x}$ over less than $0.5H$ (but not across the windward peak of $C_{f,x}$); $x_\mathrm{reat}$ is its downstream end and $x_\mathrm{sep}$ is the upstream end of its first negative segment longer than $0.2H$. The error is that of $L_\mathrm{sep}$ relative to the DNS. $L_\mathrm{std}$ is the standard deviation of $L_\mathrm{sep}$ over four equal sub-windows of the averaging interval ($tU_b/H = 1000$, and $500$ for WRLES) (--: not evaluated).}
  \label{tab:sep_a10_val}
  \centering
  \begin{tabular}{lccccc}
    \hline\hline
    Method & $x_\mathrm{sep}/H$ & $x_\mathrm{reat}/H$ & $L_\mathrm{sep}/H$ & Error (\%) & $L_\mathrm{std}/H$ \\
    \hline
    Krank \textit{et al.}\cite{krank2018direct} & 0.17 & 5.04 & 4.87 & -- & -- \\
    WRLES & 0.16 & 4.94 & 4.78 & $-$1.9 & 0.24 \\
    WURLES & 0.40 & 3.76 & 3.37 & $-$30.9 & 0.12 \\
    CWMLES & 0.47 & 3.39 & 2.92 & $-$40.0 & 0.12 \\
    \hline\hline
  \end{tabular}
\end{table}

\begin{table}[t]
  \caption{Separation point $x_\mathrm{sep}$, reattachment point $x_\mathrm{reat}$ and separation length $L_\mathrm{sep}$ at $Re=5600$, $\alpha=0.5$ (baseline simulations). Quantities and separation rule as in Table~\ref{tab:sep_a10_val}.}
  \label{tab:sep_a05_val}
  \centering
  \begin{tabular}{lccccc}
    \hline\hline
    Method & $x_\mathrm{sep}/H$ & $x_\mathrm{reat}/H$ & $L_\mathrm{sep}/H$ & Error (\%) & $L_\mathrm{std}/H$ \\
    \hline
    Xiao \textit{et al.}\cite{xiao_flows_2020} & 1.27 & 6.57 & 5.30 & -- & -- \\
    WRLES & 1.35 & 6.63 & 5.28 & $-$0.5 & 0.01 \\
    WURLES & 1.14 & 6.43 & 5.28 & $-$0.4 & 0.51 \\
    CWMLES & 0.22 & 6.43 & 6.21 & $+$17.2 & 0.02 \\
    \hline\hline
  \end{tabular}
\end{table}

For $\alpha = 1.0$, WRLES reproduces the separation length of the DNS of Krank \textit{et al.}~\cite{krank2018direct} within $1.9\%$, whereas WURLES and CWMLES underestimate it by $30.9\%$ and $40.0\%$, respectively.
For $\alpha = 0.5$, WRLES agrees with the DNS of Xiao \textit{et al.}~\cite{xiao_flows_2020} within $0.5\%$ in the separation length. The separation-length error of WURLES is also small ($-0.4\%$), but this results from a cancellation: its separation and reattachment points both lie about $0.2H$ upstream of those of WRLES ($1.14H$ and $6.43H$, against $1.35H$ and $6.63H$), and its separation point is sensitive to the separation rule ($L_\mathrm{std} = 0.51H$; Sec.~\ref{sec:aposteriori_a05}). CWMLES separates much farther upstream ($x_\mathrm{sep} = 0.22H$) and overestimates the separation length by $17.2\%$.
In both configurations, the equilibrium wall model does not improve the separation length over WURLES.

\section{Wall modeling approaches}
\label{sec:3}

\subsection{Physical basis of the local patch input}
\label{sec:3A}
Near-wall turbulence is sustained by the transport of momentum from the outer layer toward the wall, and this momentum exchange directly determines the wall shear stress~\cite{panton2001overview}. The transport is not random but is carried by organized coherent structures of finite size~\cite{robinson1991coherent}. The wall shear stress is therefore expected to depend not only on the flow at a single point but also on the spatial distribution of the surrounding flow.

Representative structures in the buffer layer are the near-wall streaks, with a spanwise spacing of approximately 100 wall units, and the streamwise vortices, with a diameter of approximately 30 wall units~\cite{kim1987turbulence, rajaee1995streak}. These structures, however, cannot be resolved on the coarse grid of the present study. The input plane lies at $y_h^+ \approx 50$--$300$ (Table~\ref{tab:grid}), and one spanwise cell corresponds to $\Delta z^+ \approx 50$--$280$ (i.e.\ one twelfth of $L_z^+$ in Table~\ref{tab:patch_plus}). The input patch contains the larger, resolved motions of the outer layer.
These outer-layer motions are nevertheless linked to the wall shear stress. Large-scale motions in the logarithmic region leave a footprint at the wall and modulate the amplitude of the near-wall turbulence~\cite{hutchins2007evidence, mathis2009large}. Based on this relation, models have been developed that predict near-wall statistics from outer-layer velocity signals~\cite{marusic2010predictive, mathis2011predictive}. The use of off-wall velocity samples in wall-modeled LES rests on the same relation~\cite{kawai_wall-modeling_2012}.

The outer-layer motions have a finite size. In the present study, we therefore assume that the dominant information needed to estimate the wall shear stress at a given wall location is contained in a local region of the outer layer around it, rather than in the entire computational domain. This assumption forms the basis of the patch-based approach of the present study.

Near separation and reattachment, however, the friction velocity approaches zero, so that wall units are not well defined, and the size of the outer-layer motions also varies along the hill. The patch size is therefore not determined from wall-unit arguments. Instead, several candidate sizes of the order of $H$ were prepared and compared \textit{a priori} (Sec.~\ref{spatialextent}, Table~\ref{tab:apriori}).

\subsection{GAN-based wall model: architecture and training}
\label{sec:architecture}
In the present study, a GAN-based wall model is proposed for coarse-grid LES. In this model, the two components of the wall shear stress ($\tau_{wx}$, $\tau_{wz}$) are estimated directly from the instantaneous flow field, from which a three-component body force is computed and fed back to the solver.
 
The GAN framework is based on the Wasserstein GAN with Gradient Penalty (WGAN-GP) framework~\cite{gulrajani2017improved}. The generator adopts a U-Net architecture consisting of a two-stage encoder (32 and 64 channels), a bottleneck (128 channels), and a two-stage decoder with skip connections.

Rather than a single sampling point, the proposed model uses a local flow patch: a $12 \times 12$ patch with 7 channels. This patch representation enables the model to use the spatial organization of the resolved outer-layer motions around each wall location (Sec.~\ref{sec:3A}). The patch size was selected by the \textit{a priori} comparison in Sec.~\ref{spatialextent}.

The velocity and pressure-gradient channels are sampled at the input height $y_h$ (Table~\ref{tab:grid}). For each wall face, the cell in the same grid column whose center is closest to the target height above the wall ($0.30H$, the same for all conditions) is selected; it is the $m$-th cell from the wall, with $m=5$--$7$. The wall-shear-stress channel is taken from the first cell. The seventh channel, $d_h$, is the wall-normal distance of the center of the selected input cell, which is smaller than the input height on the slopes ($0.22H$--$0.33H$ at $\alpha = 1.0$ and $0.19H$--$0.31H$ at $\alpha = 0.5$ in the training data).
Each channel corresponds to the following dimensionless quantities:
\begin{equation}
    \frac{u}{U_b},\quad \frac{v}{U_b},\quad \frac{w}{U_b},\quad
    \frac{\partial p / \partial x}{\rho{U_b}^2/H},\quad \frac{\partial p/\partial z}{\rho{U_b}^2/H},\quad
    \frac{|\tau_w|}{\rho{U_b}^2},\quad \frac{d_h}{H},
    \label{eq:channels}
\end{equation}

where $|\tau_w|$ is the magnitude of the wall shear stress. In training, it is taken from the wall shear stress written by OpenFOAM for WURLES; in the coupled simulations, it is computed in the boundary condition from the velocity of the first cell as $\nu|\mathbf{u}_1|/\Delta y_1$ (Sec.~\ref{sec:online}). The former includes the subgrid-scale viscosity at the wall, whereas the latter does not; the influence of this channel on the prediction is negligible (Sec.~\ref{sec:importance}). Here, $\mathbf{u}_1$ is the velocity vector of the first cell (not its $x_1$ component), and $|\tau_w|$ is computed from the $x$ and $z$ components of $\mathbf{u}_1$. %
 The channels are made dimensionless with $U_b$, $H$, and $\rho$ only; no further channel-wise standardization is applied. The velocity components are taken in the Cartesian frame, and the input patch is built in the same way on the lower and the upper wall.
The output is an $8 \times 8$ patch with two channels, representing the dimensionless values of $\tau_{wx}$ and $\tau_{wz}$. Each block consists of two layers of Conv2d $\to$ InstanceNorm $\to$ LeakyReLU(0.2), and the final output is obtained by cropping the central $8 \times 8$ region.

The discriminator functions as the critic in the WGAN-GP framework. It applies Spectral Normalization to four convolutional layers (16, 32, 64, and 64 channels), followed by two fully connected layers that output a scalar score. During training, the critic receives wall-shear-stress fields of size $96 \times 16 \times 2$, either generated by the generator ($\mathbf{x}_{\mathrm{gen}}$) or taken from the coarse-grained WRLES data ($\mathbf{x}_{\mathrm{ref}}$); it does not see the input flow field.
 
The critic loss $\mathcal{L}_D$ and the generator loss $\mathcal{L}_G$ are defined as
\begin{equation}
\mathcal{L}_D
=
\left\langle D(\mathbf{x}_{\mathrm{gen}})\right\rangle_{\mathcal{B}}
-
\left\langle D(\mathbf{x}_{\mathrm{ref}})\right\rangle_{\mathcal{B}}
+
\lambda_{\mathrm{GP}}
\mathcal{L}_{\mathrm{GP}},
\label{eq:dis_loss}
\end{equation}
\begin{equation}
\mathcal{L}_G
=
\lambda_{\mathrm{adv}}\mathcal{L}_{\mathrm{adv}}
+
\lambda_{\mathrm{L1}}\mathcal{L}_{\mathrm{L1}}
+
\lambda_{\mathrm{spec}}\mathcal{L}_{\mathrm{spec}}
+
\lambda_{\mathrm{mean}}\mathcal{L}_{\mathrm{mean}},
\label{eq:gen_loss}
\end{equation}
where
\begin{equation}
\mathcal{L}_{\mathrm{adv}}
=
-
\left\langle D(\mathbf{x}_{\mathrm{gen}})\right\rangle_{\mathcal{B}},
\qquad
\mathcal{L}_{\mathrm{GP}}
=
\left\langle\left(\left\| \nabla_{\hat{\mathbf{x}}} D(\hat{\mathbf{x}}) \right\|_2 - 1\right)^2\right\rangle_{\mathcal{B}}.
\end{equation}

Here, $D(\cdot)$ is the critic score, $\langle\cdot\rangle_{\mathcal{B}}$ denotes the average over a mini-batch $\mathcal{B}$, and $\hat{\mathbf{x}} = \epsilon\,\mathbf{x}_{\mathrm{ref}} + (1-\epsilon)\,\mathbf{x}_{\mathrm{gen}}$ with $\epsilon$ drawn uniformly from $[0,1]$ for each sample~\cite{gulrajani2017improved}.
$\mathcal{L}_{\mathrm{L1}}$ is the pixel-wise L1 loss between the generated and reference wall-shear-stress fields,
$\mathcal{L}_{\mathrm{spec}}$ is the L1 loss between the magnitudes of their two-dimensional Fourier spectra, and
$\mathcal{L}_{\mathrm{mean}}$ is the MSE between the domain-averaged wall shear stress of each generated field and that of its reference field.
The weighting coefficients are set to $\lambda_{\mathrm{adv}}=0.1$, $\lambda_{\mathrm{L1}}=10$, $\lambda_{\mathrm{spec}}=1$, $\lambda_{\mathrm{mean}}=1$, and $\lambda_{\mathrm{GP}}=10$.
 
The training dataset is constructed from the WRLES and WURLES results at $Re=5600$ for $\alpha = 1.0$ and $\alpha = 0.5$. All four cases use a fully developed flow field. Snapshots are collected over a time interval of $t U_b / H = 500$ for WRLES and $t U_b / H = 2500$ for WURLES, where time is non-dimensionalized by the reference length and reference velocity.
Snapshots are extracted at every 100 time steps for both WRLES and
WURLES, yielding 500 snapshots for each of the four cases (WRLES and
WURLES, for $\alpha = 1.0$ and $\alpha = 0.5$); only the bottom-wall wall
shear stress field is used. Combining all four cases, a total of 1000
input--target sample pairs (1000 WURLES input fields paired with 1000
WRLES target fields, 2000 fields in total) are used for training.

Because WRLES and WURLES are performed independently on different grids, no instantaneous (time-synchronized) correspondence exists between individual WURLES input samples and WRLES wall-stress fields. Instead, for each geometry ($\alpha = 1.0$ and $\alpha = 0.5$ separately), the WURLES input samples and the coarsened WRLES wall-stress fields are shuffled independently and paired at random during training. Consequently, the losses $\mathcal{L}_{\mathrm{L1}}$, $\mathcal{L}_{\mathrm{spec}}$, and $\mathcal{L}_{\mathrm{mean}}$ in Eq.~\eqref{eq:gen_loss} should not be interpreted as instantaneous supervision against a ground-truth snapshot. Averaged over the randomly paired samples, they act as statistical constraints: $\mathcal{L}_{\mathrm{L1}}$ on the typical amplitude at each position, $\mathcal{L}_{\mathrm{spec}}$ on the spatial spectrum, and $\mathcal{L}_{\mathrm{mean}}$ on the domain-averaged level of each field. The adversarial loss matches the distribution of the generated wall-stress fields to that of the WRLES data. None of the terms penalizes a lack of correspondence between the instantaneous input and output. As shown in Sec.~\ref{sec:adv}, the location of the predicted wall-stress pattern is fixed mainly by the critic, which sees the whole field. No separate validation set is used, and the checkpoint with the lowest generator training loss is used in all coupled simulations.

\begin{figure*}[t]
\centering
\includegraphics[width=.8\textwidth]{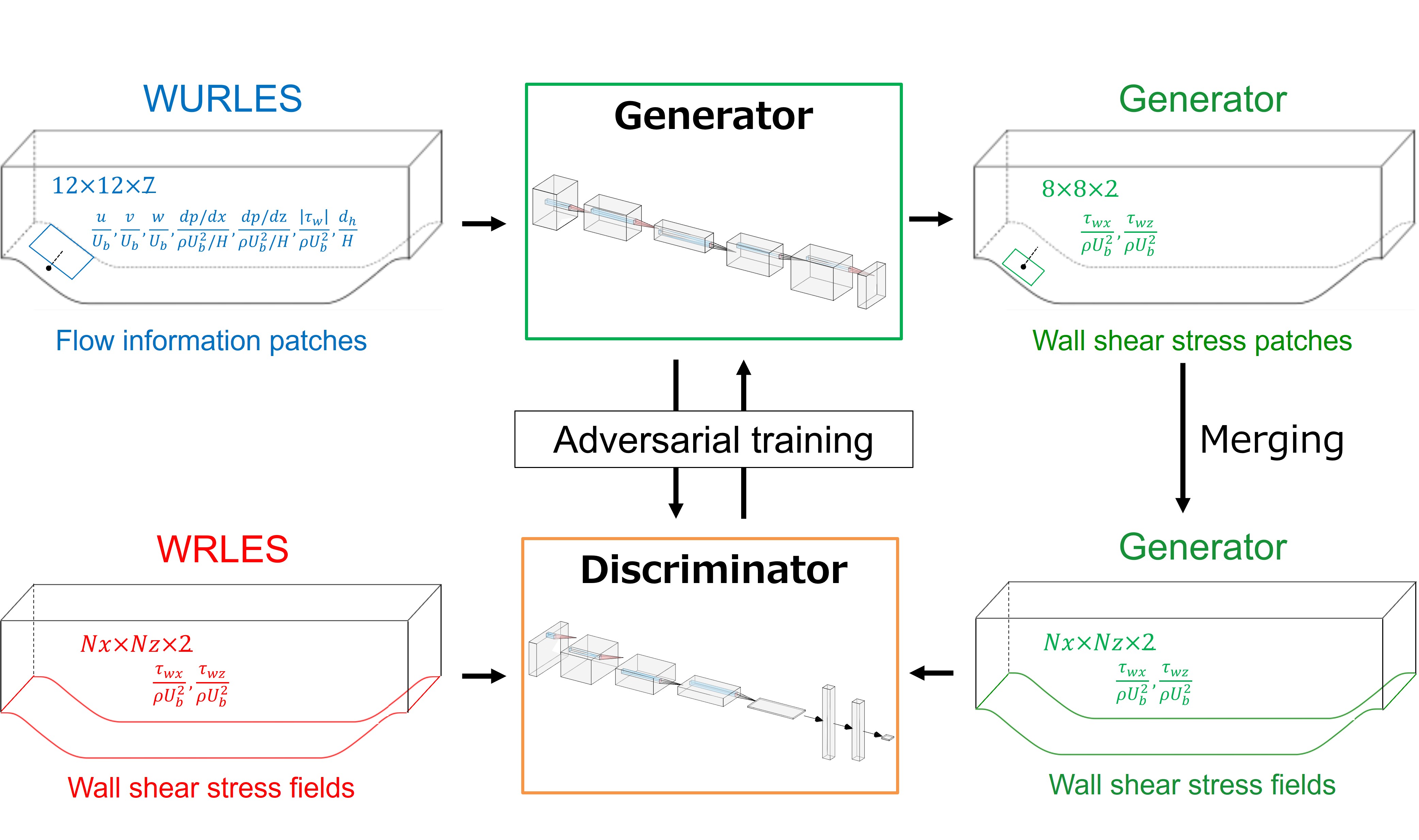}
\caption{Schematic of the wall-modeling approach used in the present study. In training, the $8\times8$ outputs are assembled into the full $96\times16$ field, which the critic compares with the coarse-grained WRLES field.}
\label{fig:wallmodeling}
\end{figure*}

An overview of the training procedure is shown in Fig.~\ref{fig:wallmodeling}. A $12 \times 12 \times 7$ patch extracted from WURLES is input to the generator, which outputs an $8 \times 8 \times 2$ wall-shear-stress patch. The wall is divided into non-overlapping $8 \times 8$ tiles (12 in the streamwise and 2 in the spanwise direction). Each tile is predicted from the $12 \times 12$ input patch that contains it with a margin of two cells on each side; at the domain boundaries, the input patches are built periodically in both directions. The predicted tiles are assembled into a wall-shear-stress field over the entire domain, of size $96 \times 16 \times 2$, which is provided to the critic as $\mathbf{x}_{\mathrm{gen}}$. The reference fields $\mathbf{x}_{\mathrm{ref}}$ are prepared by non-dimensionalizing the streamwise and spanwise components of the wall shear stress obtained from WRLES by the reference velocity, and then coarsening them to a size of $96 \times 16 \times 2$ by spatially averaging over every $4 \times 4$ grid cells. The critic is trained to distinguish between the generated and reference fields, and the resulting gradients are backpropagated to the generator. The prediction in the coupled simulations, which uses one output pixel per wall cell, is described in Sec.~\ref{sec:online}.
 
\subsection{Online coupling}
\label{sec:online}

Once training is complete, the generator functions as the wall model.
Every $N$ time steps (see below), seven-channel input data are constructed from the current velocity, pressure, and wall shear stress fields. The wall shear stress used as an input channel is computed by the solver from the velocity gradient in the wall-adjacent cell (the same viscous estimate used to evaluate $C_{f,x}$ in Section~\ref{sec:validation}), rather than from the generator's own prior prediction. Since the velocity in this cell is itself driven by the body force introduced below, the input is not completely independent of earlier predictions; the influence of this channel on the prediction is, however, negligible (Sec.~\ref{sec:importance}).

For each of the $N_x \times N_z$ wall cells, a $12\times12$ input patch is extracted such that the target cell is the seventh cell (index 6, counting from zero) in both directions, using the same input-cell selection and periodic treatment as in training (Sec.~\ref{sec:architecture}). Of the $8\times8$ output, only the pixel $(4,4)$ is retained; since the output is the central crop of the $12\times12$ field, this pixel corresponds exactly to the target cell, without a half-cell offset. Each wall cell's stress $(\tau_{wx}, \tau_{wz})$ is therefore determined by a single patch prediction, with no averaging over overlapping outputs. All patches are evaluated together in a single batched inference, so the prediction cost scales with the number of wall cells. The model is applied to both the lower and the upper wall.

In parallel runs, the input values of all wall columns are gathered on all processes before each process builds its patches, so that the patches do not depend on the domain decomposition. Wall faces are assigned to input columns by their order in $x$. With this selection, the input cell coincides with that of the training data for 1504 of the 1536 lower-wall faces at $\alpha = 1.0$; the remaining faces differ due to a small discrepancy between the wall reference height and the target height used in the training data. The $d_h$ channel differs from the training values by at most about $0.02H$.

The predicted wall shear stress is not imposed directly as a Neumann condition or through a wall eddy viscosity. In OpenFOAM, the wall eddy viscosity is a scalar, so that the direction of the imposed stress would follow the direction of the velocity in the first cell rather than the predicted ratio of $\tau_{wz}$ to $\tau_{wx}$. A body force, in contrast, is a vector source term through which both predicted components can be imposed along the local wall directions.

Instead, assuming a linear (viscous) velocity profile between the wall and the center of the first cell, it is converted into a target velocity at that cell center:
\begin{equation}
  \bm{u}_{\mathrm{target}}
  = \frac{\Delta y_1}{\nu \rho}
    \left( \tau_{wx}\,\hat{\bm{t}} + \tau_{wz}\,\hat{\bm{e}}_z \right),
  \label{eq:utarget}
\end{equation}

where $\hat{\bm{t}}$ is the wall-tangential unit vector in the $x$--$y$ plane and $\hat{\bm{e}}_z$ is the spanwise unit vector. The wall-tangential direction is reconstructed from the face-normal vector $\hat{\bm{n}}$ of each wall face. This aligns the imposed stress with the local wall geometry of the curved hill surface rather than with the Cartesian axes. On the flat upper wall, the predicted streamwise stress is imposed along $+x$. The predicted $\tau_{wx}$ is the $x$ component of the wall shear stress (Sec.~\ref{sec:validation}), whereas Eq.~(\ref{eq:utarget}) imposes it as the magnitude along the tangential direction $\hat{\bm{t}}$. On the slopes (inclined by up to about $41^\circ$ at $\alpha = 1.0$ and $60^\circ$ at $\alpha = 0.5$), the imposed tangential stress is therefore smaller, by a factor of $\cos\theta$, than the tangential stress corresponding to the predicted $x$ component. PMLES uses the same coupling, so that GWMLES and PMLES are compared under the same conditions. At the windward peak of $C_{f,x}$ ($x/H \approx 8.75$ at $\alpha = 1.0$), the slope is about $12^\circ$, so that this factor lowers the imposed stress by about $2\%$ (by at most $5\%$ for $x/H \ge 8.7$). Eq.~(\ref{eq:utarget}) also uses the molecular viscosity only, whereas the wall stress computed by the solver uses $\nu + \nu_\mathrm{sgs}$ (Sec.~\ref{sec:validation}). The time-mean $\nu_\mathrm{sgs}/\nu$ in the first cell on the lower wall is about $0.3$ on average for GWMLES and PMLES ($0.13$--$0.14$ near the windward peak, and $0.01$--$0.04$ on the upper wall), so that, for a first-cell velocity equal to the target, the resulting wall stress exceeds the predicted one by this factor; this is of the same magnitude as the difference between the imposed and the resulting wall-averaged stress in PMLES (Sec.~\ref{sec:pmles}). Near the windward peak, $\nu_\mathrm{sgs}$ raises the stress by about $13\%$ and $\cos\theta$ lowers it by about $2\%$, so that neither explains the reduction of the peak discussed in Sec.~\ref{sec:aposteriori_a10}.

The linear profile is exact only in the viscous sublayer, whereas the first cell center lies at $\Delta y_1^+ \approx 3$--$22$ (Table~\ref{tab:grid}); Eq.~\eqref{eq:utarget} is therefore an approximation, in particular in the high-shear regions and at $Re=10595$. Moreover, the body force below drives the cell velocity only partially toward the target. The wall shear stress that the solver actually sees, therefore, differs from the predicted one. We distinguish the two throughout: all reported $C_{f,x}$ for GWMLES and PMLES are the actual wall shear stress computed by the solver from the wall-normal velocity gradient (as for all other methods), not the predicted stress. This is the viscous part of the momentum exchange at the wall; the body force in the first cell contributes in addition. 

 The difference between the imposed and the resulting stress is quantified with PMLES in Sec.~\ref{sec:pmles}.

The present coupling procedure is characterized by two independent
parameters: the time-step interval at which inference is performed,
$N$ (the update interval), and a relaxation coefficient
$\gamma$ ($0 < \gamma \le 1$) that specifies the fraction of the
correction applied at each update. The body force at time step $n$ is
given by
\begin{equation}
  \bm{f}^{\,n} =
  \begin{cases}
    \dfrac{\gamma}{\Delta t}
    \left( \bm{u}_{\mathrm{target}}^{\,n} - \tilde{\bm{u}}^{\,n} \right),
    & n \bmod N = 0, \\[2.5mm]
    \bm{0}, & \text{otherwise},
  \end{cases}
  \label{eq:bodyforce}
\end{equation}

where $\tilde{\bm{u}}^{\,n}$ is the filtered velocity of the first cell at time step $n$,
i.e., the body force is applied only once every $N$ time steps and is
set to zero otherwise. $\gamma = 1$ corresponds to a correction that
drives the cell velocity fully to the target velocity
$\bm{u}_{\mathrm{target}}$ within a single step, while $\gamma < 1$
corresponds to a partial correction. This body force is added as the
source term $f_i$ in the filtered momentum equation~\eqref{eq:navier},
through which the modeled wall shear stress is imposed indirectly via
the near-wall momentum balance.

The effects of $\gamma$ and $N$ are examined in Sec.~\ref{sec:coupling_sensitivity}; $\gamma = 0.1$ and $N = 20$ are used in the present study.

\section{Ablation Study}
\label{sec:4}
This section assesses the input parameters (Secs.~\ref{subsub:pressure} and~\ref{spatialextent}), examines the adversarial term (Sec.~\ref{sec:adv}) and the cell-wise inference used in the coupled simulations (Sec.~\ref{sec:cellwise}), and analyzes the importance of the network inputs (Sec.~\ref{sec:importance}), all in an \textit{a priori} environment. The effects of the coupling parameters $\gamma$ and $N$ require coupled simulations and are examined in Sec.~\ref{sec:coupling_sensitivity}.

In the \textit{a priori} tests, the trained generator receives WURLES input fields, and its output is compared with the WRLES wall shear stress coarse-grained onto the LES grid. Since the input and the reference are not synchronized in time (Sec.~\ref{sec:architecture}), only statistics are compared; a good match therefore shows that the generator reproduces the statistics of the reference wall stress, not that it captures the instantaneous relation between input and output. The results are summarized in Table~\ref{tab:apriori} by the error of the time-mean $C_{f,x}$, the level of the temporal fluctuations, the errors of the spectra, and the streamwise shift of the time-mean pattern. Zero crossings of the predicted $C_{f,x}$ are not interpreted as separation or reattachment points, which are evaluated only in the coupled simulations (Sec.~\ref{sec:aposteriori}).

\subsection{Effect of Pressure-Gradient Information}
\label{subsub:pressure}

The influence of including pressure-gradient information in the input on the generator accuracy is investigated. Specifically, a model with the full seven-channel input (three velocity components, two pressure-gradient components, wall shear stress, and wall-normal distance) is compared with a model using a reduced five-channel input from which the two pressure-gradient channels have been removed. All other hyperparameters are kept identical between the two models.

\begin{figure*}[t]
    \centering
    \includegraphics[scale=0.6]{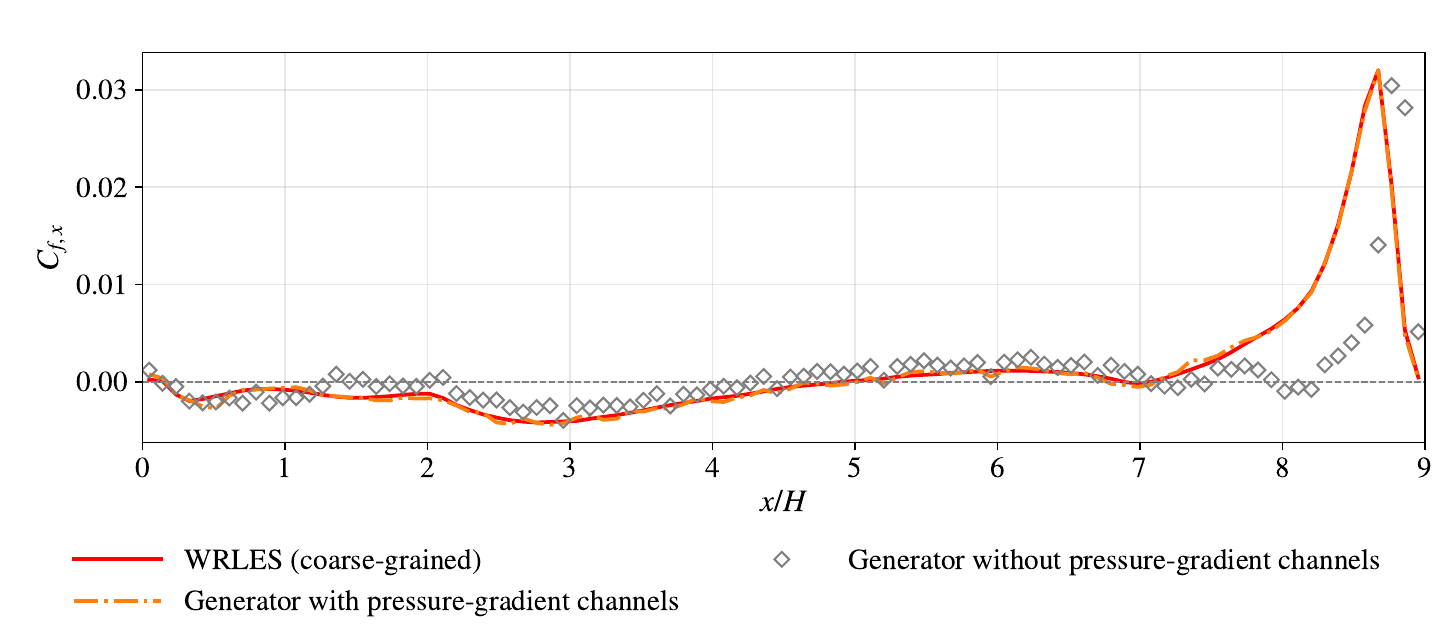}
    \caption{\textit{A priori} time-mean skin friction coefficient $C_{f,x}$ with and without the pressure-gradient input channels for $\alpha = 1.0$ at $Re = 5600$. Red solid: WRLES; orange dash-dotted: generator with pressure-gradient channels; open gray diamonds: generator without pressure-gradient channels.}
    \label{fig:pressure_information_cf}
\end{figure*}

Fig.~\ref{fig:pressure_information_cf} shows the time-mean streamwise distribution of the skin friction coefficient $C_{f,x}$. The red solid line denotes WRLES, the orange dash-dotted line the generator output with pressure-gradient channels, and the open gray diamonds the generator output without pressure-gradient channels.

The results show that removing the pressure-gradient channels prevents the model from predicting the peak in $C_{f,x}$ on the windward slope. The root-mean-square (r.m.s.) error of the time-mean $C_{f,x}$ increases from $0.3\times10^{-3}$ to $5.1\times10^{-3}$ (Table~\ref{tab:apriori}, row A). The pressure-gradient channels thus provide the model with information on the flow acceleration under the favorable pressure gradient that the other channels do not supply.

\begin{figure*}[t]
    \centering
    \includegraphics[scale=0.6]{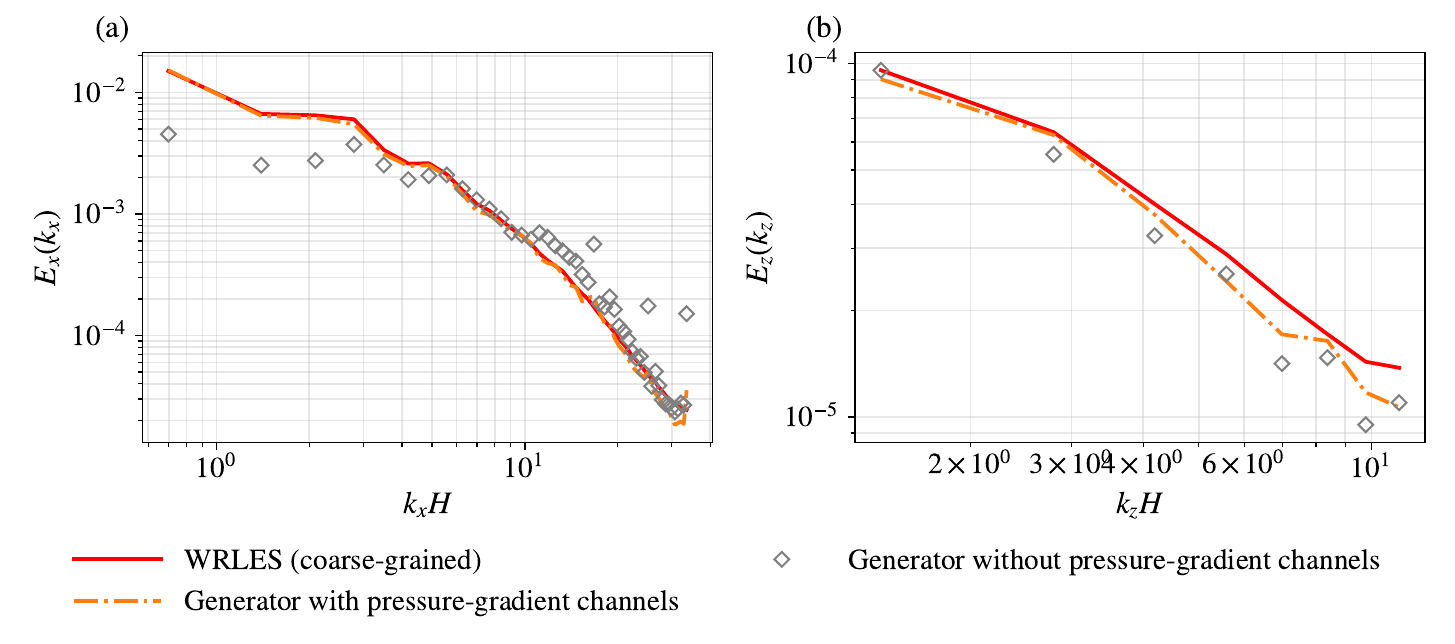}
    \caption{\textit{A priori} (a) streamwise and (b) spanwise power spectra $E_x(k_x)$ and $E_z(k_z)$ of the wall shear stress $\tau_{wx}$ with and without the pressure-gradient input channels for $\alpha = 1.0$ at $Re = 5600$. Line styles as in Fig.~\ref{fig:pressure_information_cf}.}
    \label{fig:pressure_information_spectrum}
\end{figure*}

The effect of pressure-gradient information on the spectral content of the predicted
wall shear stress is then examined. Fig.~\ref{fig:pressure_information_spectrum}
presents the one-dimensional power spectra in the streamwise and spanwise directions.
The line styles are the same as in Fig.~\ref{fig:pressure_information_cf}.
The streamwise and spanwise power spectra of the wall shear stress $\tau_{wx}$ are
defined as
\begin{equation}
    E_x(k_x) = \frac{\left\langle \left| \hat{\tau}_{wx}(k_x) \right|^2
    \right\rangle_{t,z} }{N_x^2},
    \qquad
    E_z(k_z) = \frac{\left\langle \left| \hat{\tau}_{wx}(k_z) \right|^2
    \right\rangle_{t,x}}{ N_z^2},
    \label{eq:spectrum_def}
\end{equation}
where $\hat{\tau}_{wx}(k_x)$ and $\hat{\tau}_{wx}(k_z)$ denote the
discrete Fourier transforms of $\tau_{wx}$ in the streamwise and spanwise directions,
respectively, $k_x$ and $k_z$ are the corresponding wavenumbers in
rad/$H$, $N_x$ and $N_z$ are the number of grid points in each direction, and
$\langle \cdot \rangle_{t,z}$ and $\langle \cdot \rangle_{t,x}$ denote averaging
over time and the spanwise or streamwise direction, respectively. All spectra are computed from 500 snapshots, consistent with the training dataset described in Sec.~\ref{sec:3}.

In the streamwise spectrum $E_x(k_x)$, the generator output with pressure-gradient channels closely follows the spectrum of the WRLES data spatially averaged onto the coarse grid (hereafter referred to as WRLES (coarse-grained)) across the entire wavenumber range. In contrast, the generator output without pressure-gradient channels exhibits excess energy at high wavenumbers, indicating spurious small-scale fluctuations in the absence of pressure-gradient information.

In the spanwise direction, similar trends are observed. The generator output with pressure-gradient channels closely matches WRLES (coarse-grained), while the generator output without pressure-gradient channels also shows reasonable agreement in the spanwise direction.

\begin{table*}[t]
  \caption{\textit{A priori} comparison of the generator variants at $Re=5600$ (offline predictions on the
  coarse-grid input data, no coupled simulation). $e_{C_f}$: r.m.s. error of the time-mean $C_{f,x}$;
  $r_\mathrm{rms}$: spatial mean of the temporal r.m.s.\ of $\tau_{wx}$ relative to coarse-grained WRLES;
  $e_x$, $e_z$: mean $|\log_{10}(E/E_\mathrm{WRLES})|$ of the streamwise and spanwise spectra;
  $\Delta$: streamwise shift (cells) that maximizes the correlation of the time-mean $C_{f,x}$ with WRLES.
  GAN is the model used in all coupled simulations (input $12\times12$, output $8\times8$, seven channels,
  adversarial term); each other row changes one ingredient. Three-seed results are the mean $\pm$ standard
  deviation; for $\Delta$, the three values are listed.}

  \label{tab:apriori}
  \centering
  \begin{tabular}{lccccc}
    \hline\hline
    Model & $e_{C_f}\,(10^{-3})$ & $r_\mathrm{rms}$ & $e_x$ & $e_z$ & $\Delta$ \\
    \hline
    GAN                                   & 0.3 & 0.81 & 0.06 & 0.06 & 0 \\
    \cline{1-6}
        \multicolumn{6}{l}{\textit{(A) Pressure gradient}} \\
        Without pressure-gradient channels    & 5.1 & 0.55 & 0.14 & 0.09 & 2 \\
    \cline{1-6}
        \multicolumn{6}{l}{\textit{(B) Patch size}} \\
        Input $8\times8$, output $4\times4$   & 1.6 & 0.63 & 0.25 & 0.26 & 0 \\
        Input $4\times4$, output $2\times2$   & 0.6 & 0.77 & 0.17 & 0.25 & 0 \\
    \cline{1-6}
        \multicolumn{6}{l}{\textit{(C) Adversarial term}} \\
        GAN (3 seeds)                         & $0.8\pm0.2$ & $0.79\pm0.02$ & $0.11\pm0.01$ & $0.10\pm0.01$ & 0, 0, 0 \\
        Without adversarial term (3 seeds)    & $6.6\pm3.0$ & $0.37\pm0.09$ & $0.10\pm0.01$ & $0.15\pm0.01$ & 17, 10, 1 \\
    \cline{1-6}
        \multicolumn{6}{l}{\textit{(D) Inference}} \\
        GAN, cell-wise inference              & 2.0 & 0.86 & 0.24 & 0.18 & 1 \\ % 
    \hline\hline
  \end{tabular}
\end{table*}

\subsection{Required Spatial Extent}
\label{spatialextent}

The effects of input and output patch sizes on generator accuracy are investigated. This assessment tests, in an \textit{a priori} sense, the assumption stated in Sec.~\ref{sec:3A}, namely that the dominant information required to estimate the wall shear stress is contained within a local region of the outer layer.

Three patch-size combinations are considered: input $12\times12$ with output $8\times8$ (12-8), input $8\times8$ with output $4\times4$ (8-4), and input $4\times4$ with output $2\times2$ (4-2). At $\alpha = 1.0$, the three inputs cover $1.125H\times3.375H$, $0.75H\times2.25H$ and $0.375H\times1.125H$, respectively. Table~\ref{tab:patch_plus} summarizes the maximum and minimum extents of the input patches in viscous (wall) units for each combination.

\begin{table}[t]
  \caption{Streamwise and spanwise extent of the input patch in wall units for each patch-size combination, $L_x^+=n_\mathrm{p}\,\Delta x\,u_\tau/\nu$ and $L_z^+=n_\mathrm{p}\,\Delta z\,u_\tau/\nu$ for an $n_\mathrm{p}\times n_\mathrm{p}$ input, where $\Delta x=L_x/N_x$ and $\Delta z=L_z/N_z$ are the mean grid spacings of the coarse grid (Table~\ref{tab:grid}). Min and Max are evaluated with the minimum and maximum friction velocity on the lower wall, obtained from the range of $\Delta y_1^+$ in Table~\ref{tab:grid}. The patch sizes were chosen from the \textit{a priori} comparison in Sec.~\ref{sec:4}; the values are given for reference only, since local wall units are ill-defined near separation and reattachment.}
  \label{tab:patch_plus}
  \centering
  \begin{tabular}{lllcccccc}
    \hline\hline
    & & & \multicolumn{2}{c}{12-8} & \multicolumn{2}{c}{8-4} & \multicolumn{2}{c}{4-2} \\
    $Re$ & $\alpha$ & & $L_x^+$ & $L_z^+$ & $L_x^+$ & $L_z^+$ & $L_x^+$ & $L_z^+$ \\
    \hline
    \multirow{2}{*}{5600} & \multirow{2}{*}{1.0} & Min & 270 & 820 & 180 & 550 & 90 & 270 \\
     &  & Max & 690 & 2070 & 460 & 1380 & 230 & 690 \\
    \hline
    \multirow{2}{*}{5600} & \multirow{2}{*}{0.5} & Min & 140 & 550 & 100 & 370 & 50 & 180 \\
     &  & Max & 530 & 2020 & 350 & 1340 & 180 & 670 \\
    \hline
    \multirow{2}{*}{5600} & \multirow{2}{*}{0.8} & Min & 210 & 640 & 140 & 430 & 70 & 210 \\
     &  & Max & 740 & 2210 & 490 & 1470 & 250 & 740 \\
    \hline
    \multirow{2}{*}{5600} & \multirow{2}{*}{1.5} & Min & 310 & 750 & 200 & 500 & 100 & 250 \\
     &  & Max & 760 & 1890 & 510 & 1260 & 250 & 630 \\
    \hline
    \multirow{2}{*}{10595} & \multirow{2}{*}{1.0} & Min & 470 & 1400 & 310 & 930 & 160 & 470 \\
     &  & Max & 1110 & 3320 & 740 & 2210 & 370 & 1110 \\
    \hline\hline
  \end{tabular}
\end{table}

\begin{figure*}[t]
    \centering
    \includegraphics[scale=0.6]{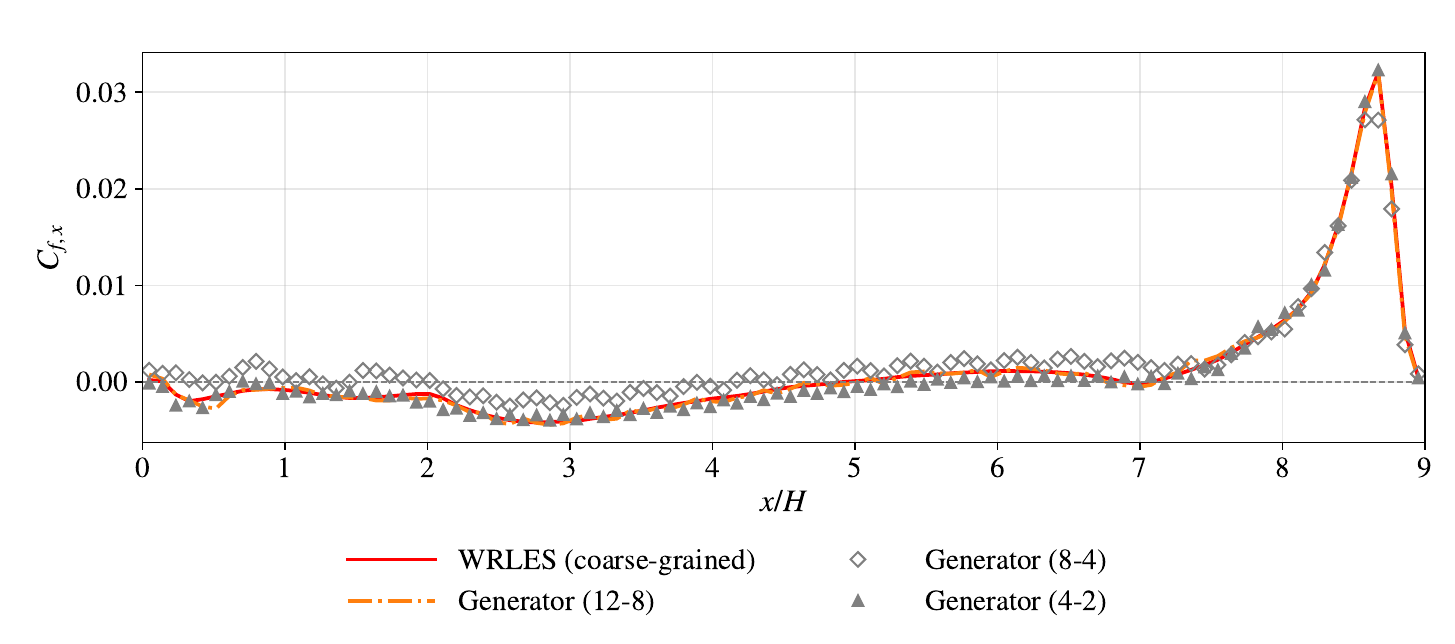}
    \caption{\textit{A priori} time-mean skin friction coefficient $C_{f,x}$ for the three patch-size combinations for $\alpha = 1.0$ at $Re = 5600$. Red solid: WRLES; orange dash-dotted: generator (12-8); open gray diamonds: generator (8-4); gray triangles: generator (4-2).}
    \label{fig:patchsize_information_cf}
\end{figure*}

Fig.~\ref{fig:patchsize_information_cf} shows the $C_{f,x}$ distributions for models trained with each patch-size combination at $\alpha = 1.0$. The red solid line denotes WRLES, the orange dash-dotted line Generator (12-8), the open gray diamonds Generator (8-4), and the gray triangles Generator (4-2).

While the peak location and magnitude of $C_{f,x}$ are comparable across all patch sizes, and the time-mean pattern is not shifted for any of them ($\Delta = 0$), the level of $C_{f,x}$ differs. The r.m.s.\ error of the time-mean $C_{f,x}$ is $0.3\times10^{-3}$ for 12-8, $1.6\times10^{-3}$ for 8-4 and $0.6\times10^{-3}$ for 4-2, and the temporal fluctuations are underestimated by the smaller patches ($r_\mathrm{rms} = 0.81$, $0.63$ and $0.77$; Table~\ref{tab:apriori}, row B).

\begin{figure*}[t]
    \centering
    \includegraphics[scale=0.6]{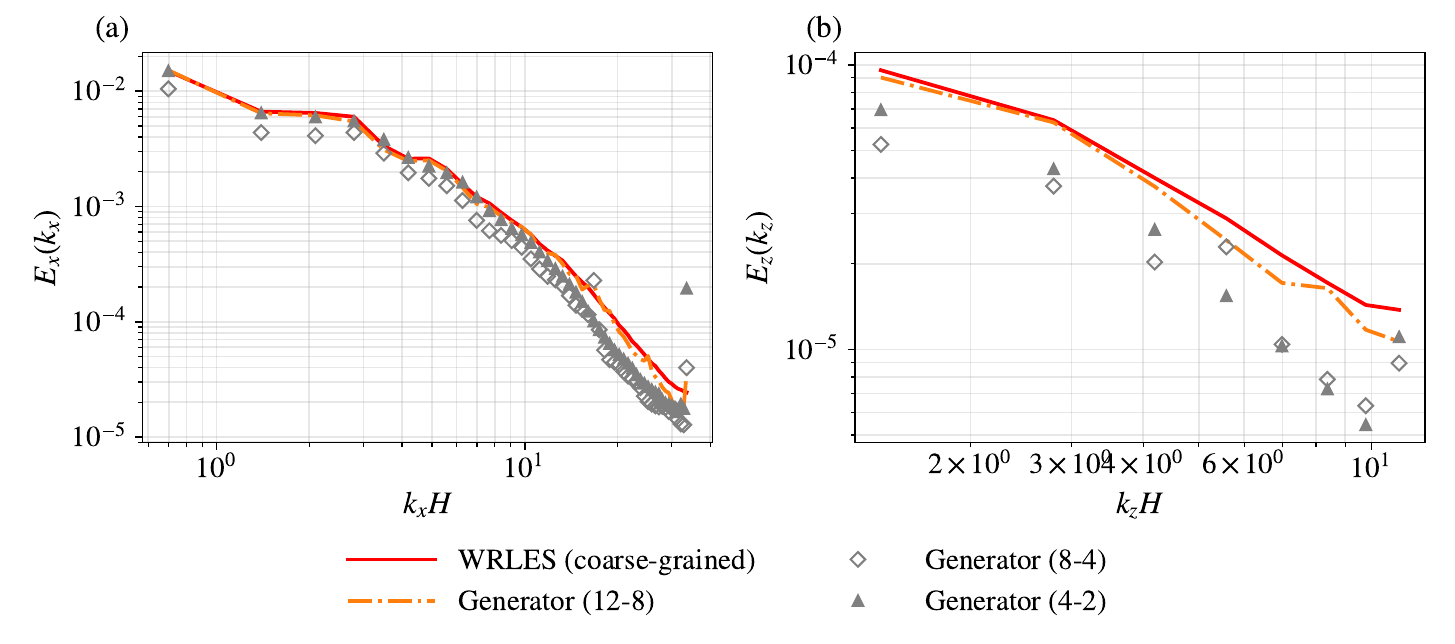}
    \caption{\textit{A priori} (a) streamwise and (b) spanwise power spectra $E_x(k_x)$ and $E_z(k_z)$ of the wall shear stress $\tau_{wx}$ for the three patch-size combinations for $\alpha = 1.0$ at $Re = 5600$. Line styles as in Fig.~\ref{fig:patchsize_information_cf}.}
    \label{fig:patchsize_information_spectrum}
\end{figure*}

The spectral content of the wall shear stress predicted by each model is then examined. Fig.~\ref{fig:patchsize_information_spectrum} presents the streamwise and spanwise power spectra, using the same line styles as in Fig.~\ref{fig:patchsize_information_cf}.

The 12-8 generator output closely matches WRLES (coarse-grained) throughout the entire wavenumber range. The 8-4 output also shows good overall agreement, although a slight deviation is evident at high wavenumbers. In contrast, the 4-2 output deviates from WRLES (coarse-grained) even at low wavenumbers, and a pronounced spectral peak appears at high wavenumbers.

Similar trends are observed in the spanwise spectrum. The 12-8 and 8-4 outputs broadly agree with WRLES (coarse-grained), though the high-wavenumber discrepancy is more pronounced for 8-4. The 4-2 output again deviates from low wavenumbers onward, with a high-wavenumber spectral peak analogous to that seen in the streamwise direction. Among the three combinations, 12-8 gives the smallest $e_x$ and $e_z$. It also gives the smallest $e_{C_f}$, but this 12-8 model was selected from several training runs (Sec.~\ref{sec:adv}); compared with the mean of the three seeds ($(0.8\pm0.2)\times10^{-3}$), 4-2 ($0.6\times10^{-3}$) gives a smaller value. 
Each patch-size model was trained with a single random seed; the difference in $e_{C_f}$ between 12-8 and 4-2 is comparable to the seed-to-seed scatter in Table~\ref{tab:apriori}(C), whereas the differences in $e_x$ and $e_z$ are larger than that scatter. The 12-8 combination is adopted in all coupled simulations; larger patches were not tested.

\subsection{Effect of the adversarial term}
\label{sec:adv}

To isolate the effect of the adversarial term, the generator is trained with the
same objective as the GAN, Eq.~(8), but without the adversarial term, i.e.\ with
the L1, spectral and mean terms only. The data, the architecture, the optimizer,
the number of epochs, and the checkpoint-selection rule are identical. Each
configuration is trained with three random seeds. As in the preceding sections, the
$96\times16$ field is assembled from non-overlapping $8\times8$ output tiles, as
in training.

\begin{figure*}[t]
  \centering
  \includegraphics[scale=0.6]{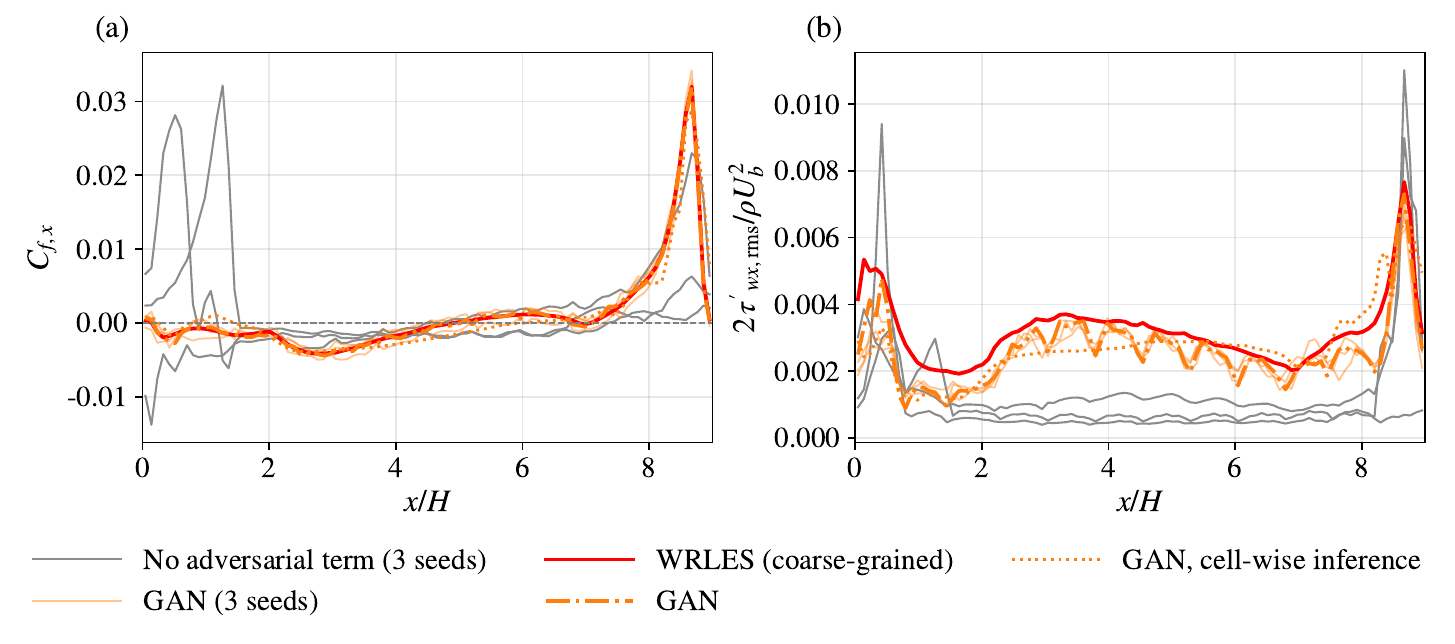}
  \caption{\textit{A priori} (a) time-mean skin friction coefficient $C_{f,x}$ and
  (b) temporal r.m.s.\ of the streamwise wall shear stress with and without the adversarial term for $\alpha = 1.0$ at $Re = 5600$. Red solid: WRLES (coarse-grained); orange dash-dotted: GAN (tiled assembly, as in training); thin orange: GAN (three seeds); orange dotted: GAN with the cell-wise
  inference used in the coupled simulations (Sec.~\ref{sec:cellwise}); thin gray: generator trained without
  the adversarial term (three seeds).}
  \label{fig:adv_cf}
\end{figure*}

\begin{figure*}[t]
  \centering
  \includegraphics[scale=0.6]{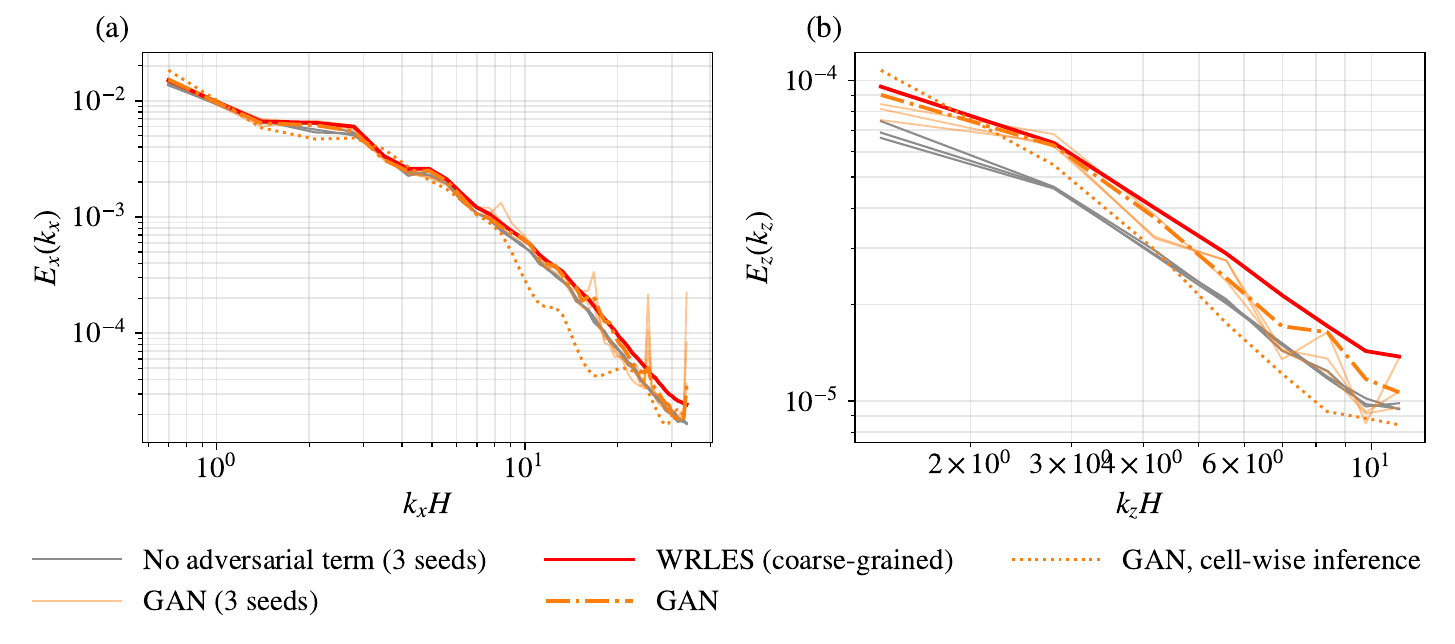}
  \caption{\textit{A priori} (a) streamwise and (b) spanwise power spectra $E_x(k_x)$ and $E_z(k_z)$ of the wall shear stress $\tau_{wx}$ with and without the adversarial term for $\alpha = 1.0$ at $Re = 5600$. Line styles as in
  Fig.~\ref{fig:adv_cf}.}
  \label{fig:adv_spec}
\end{figure*}

Table~\ref{tab:apriori} (row C) and Figs.~\ref{fig:adv_cf} and \ref{fig:adv_spec} summarize
the comparison. 
Both configurations were trained with the same three random seeds, so that the effect of the adversarial term can be separated from the seed-to-seed scatter. With the adversarial term, the time-mean $C_{f,x}$ is reproduced closely ($e_{C_f} = (0.8\pm0.2)\times10^{-3}$), and the temporal fluctuations retain about 80\% of the reference level ($r_\mathrm{rms} = 0.79\pm0.02$). The model used in the coupled simulations was selected, by its \textit{a priori} $C_{f,x}$ distribution, from several training runs with the same settings (architecture, loss, learning rate, number of epochs and checkpoint-selection rule) but without a fixed seed ($e_{C_f} = 0.3\times10^{-3}$). Its smaller error compared with the three seeds is a result of this selection.
Without the adversarial term, $e_{C_f}$ is about eight times that of the three GAN runs ($(6.6\pm3.0)\times10^{-3}$), and the temporal fluctuations drop to $r_\mathrm{rms} = 0.37\pm0.09$. The error of the spanwise spectrum is correspondingly larger ($e_z = 0.15$ against $0.10$), whereas that of the streamwise spectrum is similar for both models ($e_x = 0.10$ and $0.11$).

The large error of the mean $C_{f,x}$ without the adversarial term has a simple origin. The predicted mean distribution has nearly the correct shape but is displaced downstream by 17, 10, and 1 cells in the three runs
(1.6, 0.9 and $0.1H$; $\Delta$ in Table~\ref{tab:apriori}), whereas all three GAN runs place it correctly ($\Delta = 0$). The spectral term and the
mean term of Eq.~\ref{eq:gen_loss} are invariant to such a shift, because they depend only on the Fourier
amplitudes and on the domain average. The L1 term is the only position-dependent term, but it does not anchor the pattern, since the
inputs and targets are not synchronized. The critic, which sees the entire
$96\times16$ field, does. Within the present loss
formulation, the adversarial term is therefore needed both to locate the
wall-stress pattern and to retain its temporal variability. Other choices of the
loss weights were not explored.

\subsection{Cell-wise inference used online}
\label{sec:cellwise}

In training and in the \textit{a priori} assessments so far, the $96\times16$ field is assembled from non-overlapping $8\times8$ output tiles. In the coupled simulations, in contrast, a $12\times12$ input patch is constructed for each wall cell such that the cell is the seventh cell (index 6, counting from zero) in both directions, and only the output pixel $(4,4)$ is used (Sec.~\ref{sec:online}). The same network is therefore used differently from training.

This cell-wise inference was assessed \textit{a priori} with the same inputs (Table~\ref{tab:apriori}, row D, and the orange dotted line in Fig.~\ref{fig:adv_cf}). The r.m.s.\ error of the time-mean $C_{f,x}$ increases from $0.3\times10^{-3}$ for the tiled assembly to $2.0\times10^{-3}$, mainly because of a positive bias upstream of the recirculation region ($x/H \approx 0.5$--$1.5$). The spectral errors also increase, from $0.06$ to $0.24$ for $e_x$ and from $0.06$ to $0.18$ for $e_z$, whereas the temporal fluctuations are largely retained ($r_\mathrm{rms} = 0.86$). %
For the spanwise component $\tau_{wz}$, whose time mean vanishes, the same measures give $r_\mathrm{rms} = 0.84$, $e_x = 0.07$ and $e_z = 0.06$ for the tiled assembly and $1.10$, $0.33$ and $0.28$ for the cell-wise inference.

In the cell-wise inference, neighboring cells are predicted from different patches, so that their values are not guaranteed to vary smoothly from one cell to the next. The large increase of $e_x$ is consistent with this, although it has not been verified.

The \textit{a priori} results with the tiled assembly should therefore be regarded as an upper bound on the accuracy of the prediction used in the coupled simulations. When the cell-wise inference is applied \textit{a priori} to the WURLES inputs (with the local $d_h$ as in training), the r.m.s.\ deviation of the time-mean $C_{f,x}$ from its five-cell moving average is $1.3\times10^{-4}$ for $x/H = 3.5$--$7.5$.

\subsection{Input sensitivity}
\label{sec:importance}

\begin{figure*}[t]
  \centering
  \includegraphics[scale=0.6]{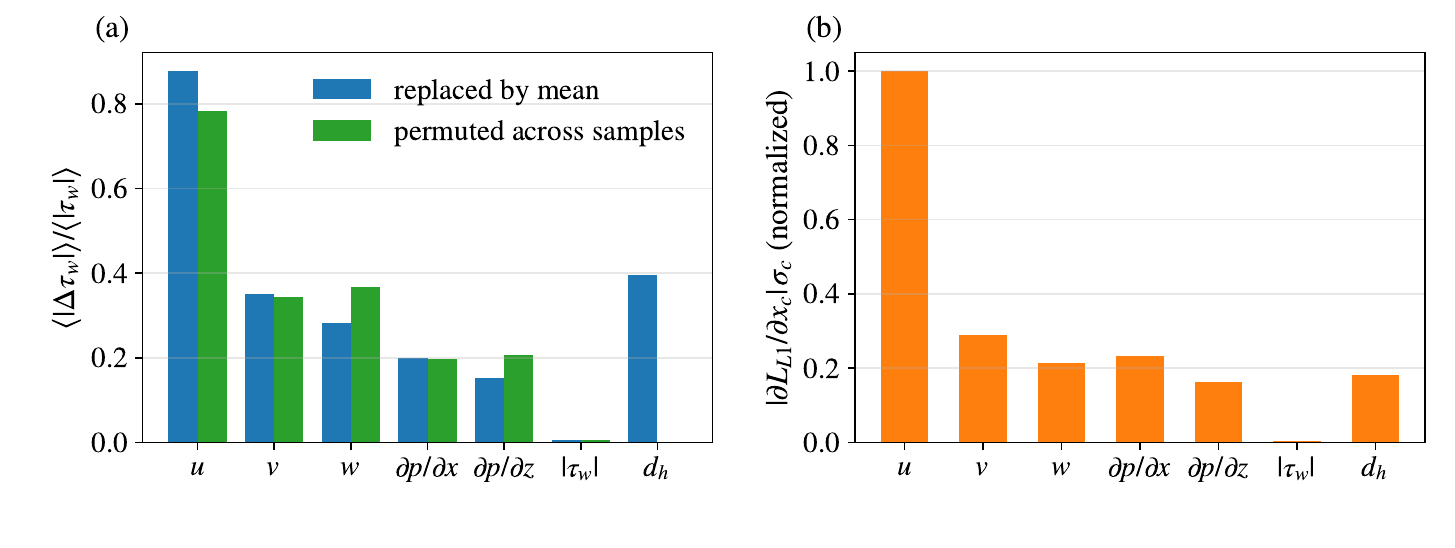}
  \caption{Input sensitivity of the GAN for $\alpha = 1.0$ at $Re = 5600$.
  (a) Relative change of the predicted wall stress when a channel is replaced
  by its mean (blue) or permuted across samples (green). (b) Gradient of the
  L1 term $\mathcal{L}_{\mathrm{L1}}$ with respect to each channel multiplied by the standard deviation of
  that channel, $|\partial\mathcal{L}_{\mathrm{L1}}/\partial x_c|\,\sigma_c$, normalized by its maximum.}
  \label{fig:importance}
\end{figure*}

To assess which input channels contribute most to the wall-stress prediction, the sensitivity of the trained generator to each input channel is quantified.
The input channels differ in magnitude by up to three orders ($u/U_b=O(1)$,
$d_h/H\approx0.3$, $|\tau_w|/\rho U_b^2=O(10^{-3})$), so measures that
weight the response by the raw input value, or replace an input by zero, mix
sensitivity with magnitude. We therefore use three measures that are
independent of the input scale (Fig.~\ref{fig:importance}): (i) the change of
the predicted wall stress when a channel is replaced by its mean over the data,
(ii) the same when a channel is permuted across samples, both normalized by the
mean magnitude of the prediction, and (iii) the gradient of the L1 term with
respect to each input multiplied by the standard deviation of that input,
i.e.\ the sensitivity to a change of one standard deviation. Measure (iii) is $|\partial\mathcal{L}_{\mathrm{L1}}/\partial x_c|\,\sigma_c$, where $\mathcal{L}_{\mathrm{L1}}$ is the L1 term in Eq.~(\ref{eq:gen_loss}), $x_c$ is the $c$-th input channel, and $\sigma_c$ is its standard deviation. Because the inputs and targets are not synchronized, the change in the prediction rather than the change in the loss is used in (i) and (ii). In (iii), the L1 term is evaluated against reference fields that are likewise not synchronized with the inputs, so that it measures the sensitivity of the prediction rather than that of a prediction error.

The streamwise velocity is the most influential input under all three measures (relative change 0.88
when replaced by its mean and 0.78 when permuted; normalized value 1 in measure (iii)), followed by the spanwise and
wall-normal velocities (0.28--0.37; 0.22--0.29 in measure (iii)) and the pressure gradients (0.15--0.21; 0.16--0.23).

The wall-stress channel has a negligible influence (0.005 under all three
measures), so its low importance is not an artifact of its small magnitude. Consequently, the indirect feedback through this channel in the coupled simulations (Sec.~\ref{sec:online}) has a negligible effect on the prediction.

The channel $d_h$ behaves differently: it is constant in time, so
permutation leaves the prediction unchanged, but replacing it by its mean
changes the prediction by 0.39. Since $d_h$ varies only with the
geometry, the network uses it as information on the position along the hill
rather than as a flow variable. This should be kept in mind 
 when the model is
applied to other geometries (Sec.~\ref{sec:generalization}).
These measures quantify the sensitivity of the network; they do not by themselves show that a particular physical mechanism has been learned. 

The pressure-gradient channels rank below the velocity channels in these measures, whereas the model retrained without them does not predict the $C_{f,x}$ peak on the windward slope (Sec.~\ref{subsub:pressure}). The two results answer different questions: the measures above perturb a single channel of the trained network, averaged over the entire wall, whereas Sec.~\ref{subsub:pressure} compares networks trained with and without these channels.

\begin{figure*}[t]
  \centering
  \includegraphics[scale=0.6]{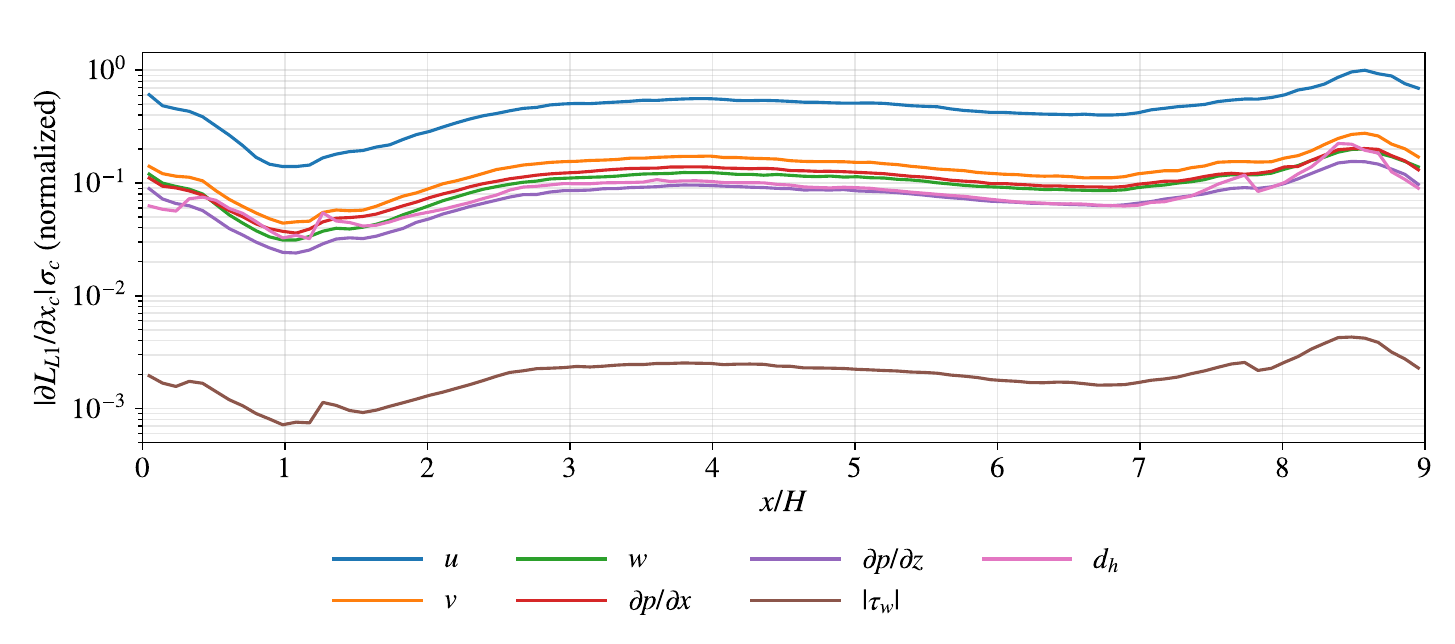}
  \caption{Streamwise distribution of the sensitivity measure of
  Fig.~\ref{fig:importance}(b), averaged over $z$, over 100 samples and over the eight offsets of the output tiles, normalized by their maximum (logarithmic scale).}
  \label{fig:importance_x}
\end{figure*}

Figure~\ref{fig:importance_x} shows measure (iii) as a function of $x/H$,
averaged over $z$ and over 100 samples, and over the eight possible offsets of the output tiles to remove artifacts of the tile boundaries. The seven channels vary in nearly the same way along the wall. The streamwise velocity is the most influential input at every streamwise location, and the wall-stress channel is about two orders of magnitude below the other channels everywhere. The sensitivity is highest on the windward slope toward the crest ($x/H\approx8$--$9$), lowest just downstream of the crest ($x/H\approx1$), and nearly constant for $3\lesssim x/H\lesssim7$. No channel is selectively more influential in a particular region; in particular, the pressure-gradient channels do not stand out in the regions of strong pressure gradient.

In summary, the network is most sensitive to the streamwise velocity; the other velocity components, the pressure gradients, and $d_h$ have secondary influences, and the wall-stress input is practically unused.

\section{\textit{A posteriori} results}
\label{sec:aposteriori}

While the \textit{a priori} assessment in Sec.~\ref{sec:4} evaluated the generator in isolation, the practical value of a wall model is determined by its behavior when coupled online with the flow solver, where prediction errors can accumulate and feed back into the resolved field. This section, therefore, evaluates the proposed GWMLES in coupled simulations at $Re = 5600$ for the two hill geometries used in training, $\alpha = 1.0$ and $\alpha = 0.5$. In all cases, GWMLES is compared against WRLES (reference), WURLES (no wall model), and CWMLES (equilibrium wall model based on Spalding's law, sampled at the input height of the proposed model) on the identical coarse grid summarized in Table~\ref{tab:grid}. For WURLES and CWMLES, the first $tU_b/H = 500$ is discarded and statistics are collected over the following $1000$ ($500$ for WRLES). PMLES and GWMLES are started from a developed flow field; after the first $200$ is discarded, statistics are collected over $1000$ for $\alpha = 1.0$ and over $500$ for the other conditions. Section~\ref{sec:pmles} compares GWMLES with a control simulation in which the time-averaged WRLES wall shear stress is imposed without the network (PMLES), and Section~\ref{sec:coupling_sensitivity} examines the coupling parameters $\gamma$ and $N$.

\subsection{Periodic hill at $Re=5600$, $\alpha=1.0$}
\label{sec:aposteriori_a10}

\begin{figure*}
\centering
\includegraphics[scale=0.6]{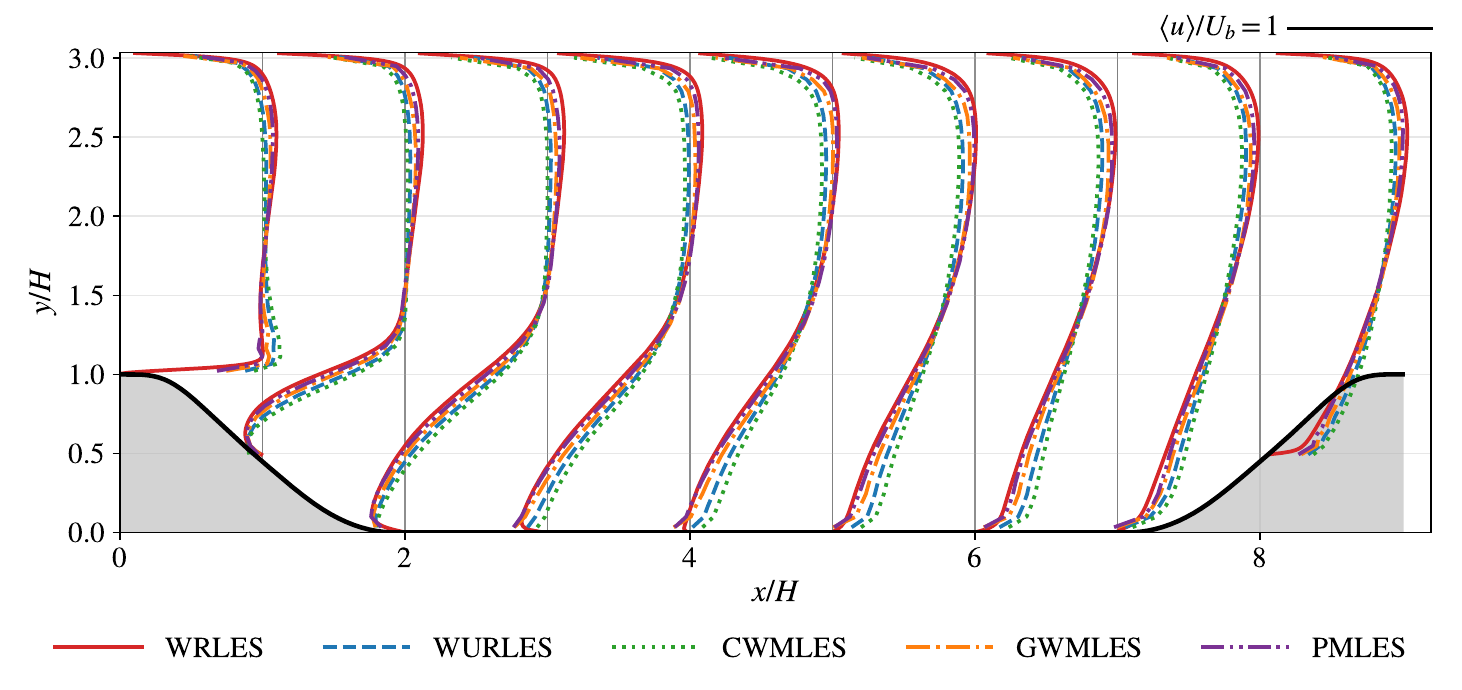}
\caption{\label{fig:apost_umean_a10}Mean streamwise velocity profiles at $x/H = 0$--$8$ for the online-coupled simulations at $Re = 5600$, $\alpha = 1.0$. Red solid: WRLES; blue dashed: WURLES; green dotted: CWMLES; orange dash-dotted: GWMLES; purple dash-dot-dotted: PMLES. Each profile is offset by its streamwise location (thin vertical lines); the bar at the top right indicates $\langle u\rangle/U_b = 1$.}
\end{figure*}

Fig.~\ref{fig:apost_umean_a10} shows the mean streamwise velocity profiles at $x/H = 0$--$8$, in increments of 1. The red solid line denotes WRLES, the blue dashed line WURLES, the green dotted line CWMLES, and the orange dash-dotted line GWMLES.

WURLES and CWMLES exhibit the deviations already identified in Sec.~\ref{sec:validation}: the separation bubble is too short, and the velocity in the recirculation region and the developing shear layer is consequently misrepresented. GWMLES, by contrast, is closer to WRLES than WURLES and CWMLES at all streamwise stations, including the recirculation region immediately downstream of the crest ($x/H = 1$--$3$), the reattachment region ($x/H \approx 5$), and the recovery region on the windward slope. The improvement is most pronounced in the lower half of the channel ($y/H \lesssim 1$), where the body force acts, while the outer region also shows reasonable agreement with WRLES relative to WURLES and CWMLES. As shown in Section~\ref{sec:pmles}, however, nearly the same mean velocity is obtained when the time-averaged WRLES wall shear stress is imposed without the network (PMLES).

\begin{figure*}
\centering
\includegraphics[scale=0.6]{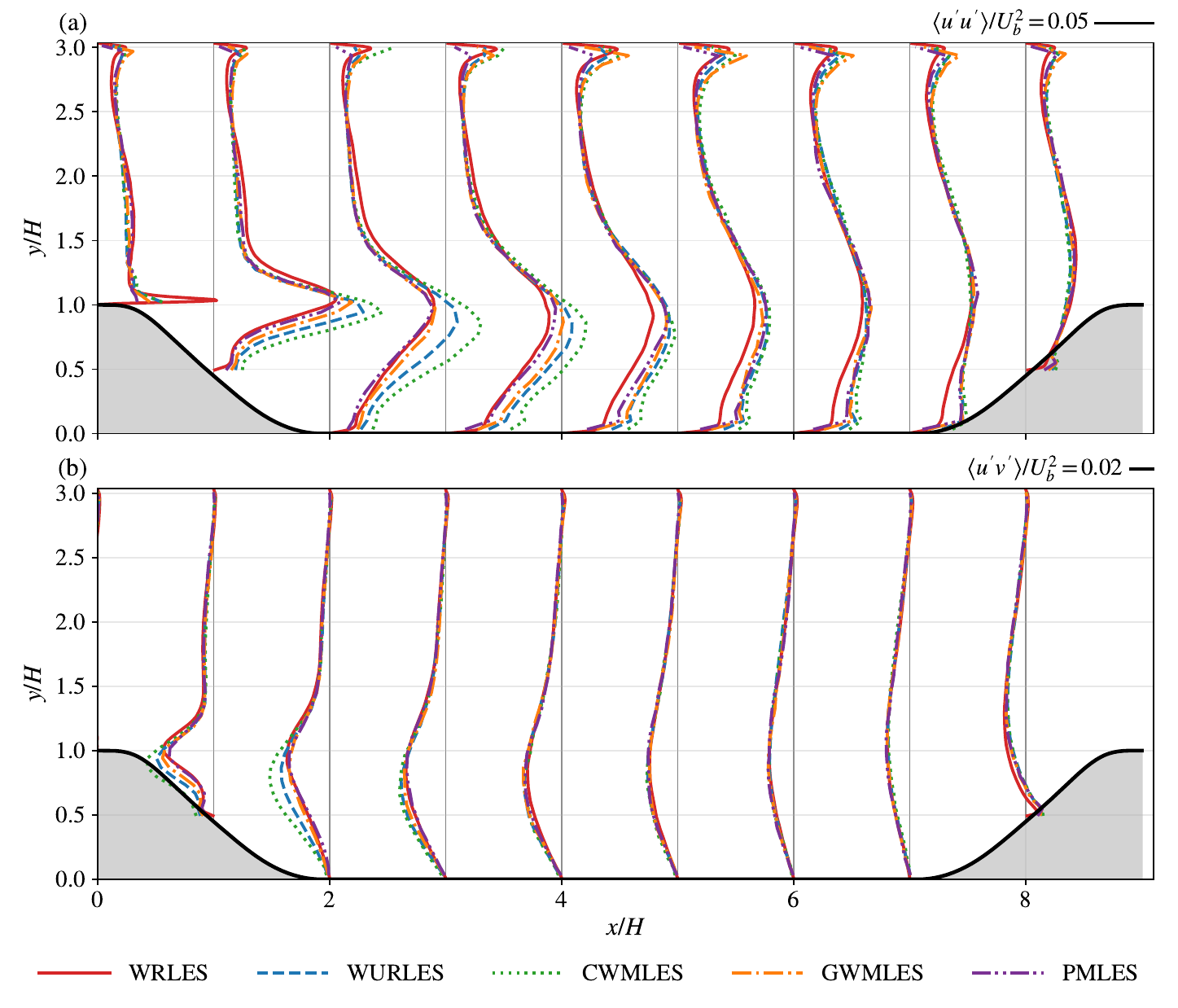}
\caption{\label{fig:apost_tauxx_a10}Reynolds stress profiles
at $x/H = 0$--$8$ at $Re = 5600$, $\alpha = 1.0$: (a) $\langle u'u' \rangle$ and (b) $\langle u'v' \rangle$, both multiplied by 10 for clarity. Line styles and offsets as in Fig.~\ref{fig:apost_umean_a10} (including PMLES).}
\end{figure*}

The corresponding Reynolds stress profiles are next examined over the same range $x/H = 0$--$8$, in increments of 1. Fig.~\ref{fig:apost_tauxx_a10} presents (a) the streamwise normal stress $\langle u'u' \rangle$ and (b) the shear stress $\langle u'v' \rangle$, where $u'$ and $v'$ denote the fluctuations about the time mean.

WURLES overpredicts the peak of $\langle u'u' \rangle$ in the detached shear layer, consistent with the delayed separation observed in the mean field. CWMLES nearly coincides with WURLES and deviates even more from WRLES. In the separated region, GWMLES approaches WRLES, whereas from the reattachment region to the windward slope ($x/H \approx 5$--$8$) it does not differ from WURLES and CWMLES. PMLES gives results similar to those of GWMLES. Similarly, for $\langle u'v' \rangle$, WURLES and CWMLES overpredict the stress in the separated region, whereas GWMLES and PMLES approach WRLES there.

\begin{figure*}
\centering
\includegraphics[scale=0.6]{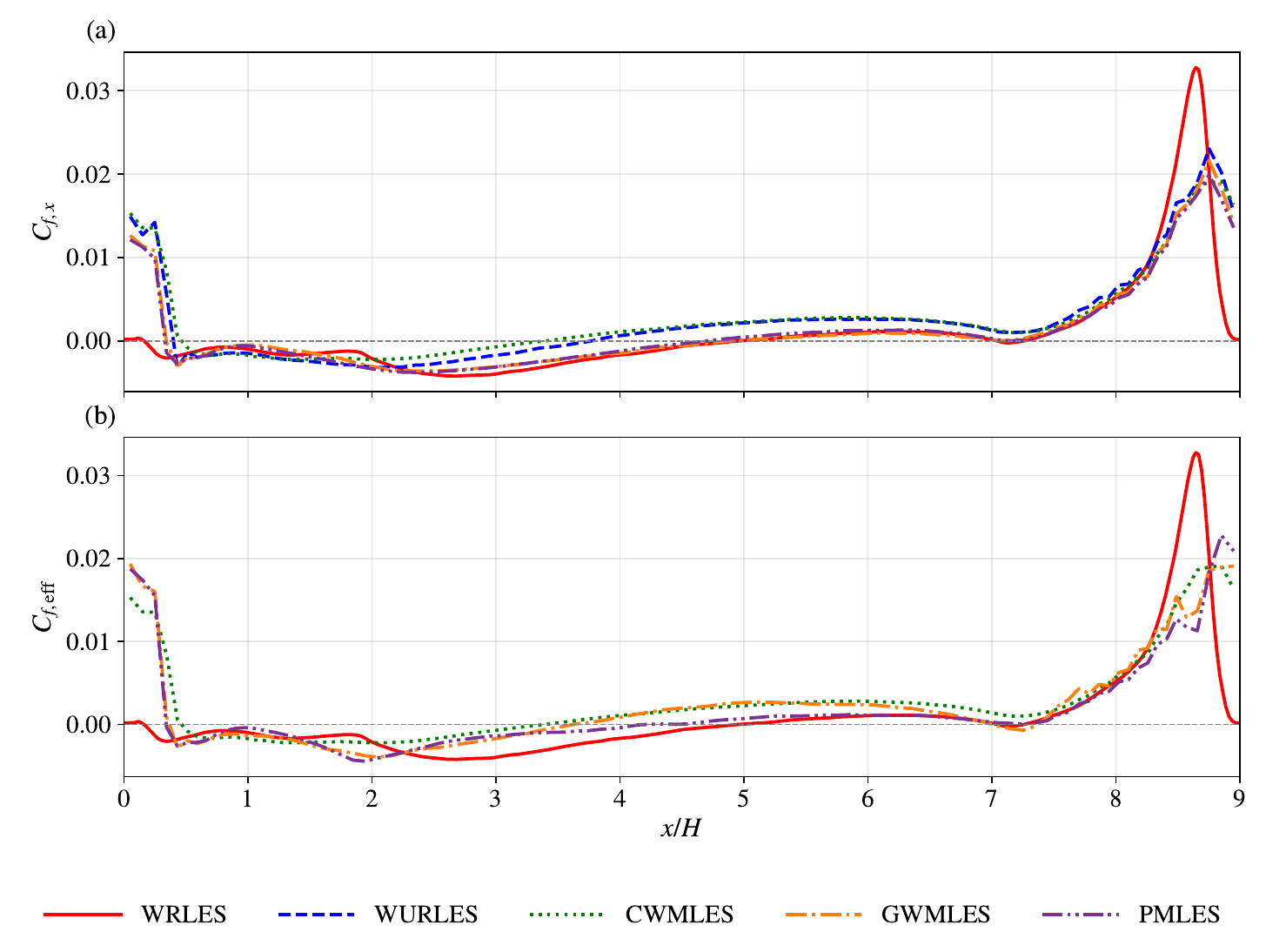}
\caption{\label{fig:apost_cf_a10}(a) Time-mean skin friction coefficient $C_{f,x}$ (viscous part) and (b) effective skin friction coefficient $C_{f,\mathrm{eff}}$ of GWMLES and PMLES, for the online-coupled simulations for $\alpha = 1.0$ at $Re = 5600$. In (b), the red and green lines are $C_{f,x}$ of WRLES and CWMLES (model stress), respectively. Line styles as in Fig.~\ref{fig:apost_umean_a10}.}
\end{figure*}

Fig.~\ref{fig:apost_cf_a10} shows the streamwise distribution of the skin friction coefficient $C_{f,x}$.
The $C_{f,x}$ of GWMLES is smooth: its r.m.s.\ deviation from the five-cell moving average for $x/H = 3.5$--$7.5$ is $5.6\times10^{-5}$, of the same magnitude as for PMLES and CWMLES (about $6\times10^{-5}$).

CWMLES predicts separation too far downstream ($x_\mathrm{sep} = 0.47H$, against $0.16H$ for WRLES) and reattachment much too early ($3.39H$, against $4.94H$). GWMLES captures the qualitative shape of the WRLES distribution over the entire hill, including the location of the sign change of $C_{f,x}$ from negative to positive in the recirculation region. The sharp peak on the windward slope, however, is not reproduced: the peak of GWMLES ($\approx 0.022$) is well below that of WRLES ($0.032$), slightly below that of WURLES ($\approx 0.023$) and above that of CWMLES ($\approx 0.019$). This peak is reproduced \textit{a priori} (Fig.~\ref{fig:pressure_information_cf}), and the peak of PMLES, which imposes the WRLES mean stress including the peak, is likewise reduced to about $0.020$ (Sec.~\ref{sec:pmles}). The loss of the peak is therefore attributed mainly to the body-force coupling (Secs.~\ref{sec:online} and \ref{sec:pmles}); since the prediction during the coupled simulation was not stored, a contribution of prediction errors cannot be excluded.

The separation point $x_{\mathrm{sep}}$, reattachment point $x_{\mathrm{reat}}$, and separation length $L_{\mathrm{sep}}$ are summarized in Table~\ref{tab:sep_a10}, together with the DNS of Krank \textit{et al.}~\cite{krank2018direct} as an additional reference.

\begin{table}[t]
  \caption{Separation point $x_\mathrm{sep}$, reattachment point $x_\mathrm{reat}$ and separation length $L_\mathrm{sep}$ at $Re=5600$, $\alpha=1.0$. Quantities and separation rule as in Table~\ref{tab:sep_a10_val}. $\Delta x_\mathrm{reat} = x_\mathrm{reat} - x_\mathrm{reat,DNS}$ is the difference of the reattachment point from the DNS (also in Tables~\ref{tab:sep_a05} and \ref{tab:sep_re10595}--\ref{tab:sep_a15}). PMLES (Sec.~\ref{sec:pmles}) imposes the time- and span-averaged WRLES wall shear stress without the network. ``GWMLES, smoothed'' applies the same rule to the $C_{f,x}$ of GWMLES after a five-cell moving average. The last two rows are evaluated from the effective skin friction $C_{f,\mathrm{eff}}$ (Sec.~\ref{sec:pmles}); all other rows, and all separation quantities quoted elsewhere, are evaluated from $C_{f,x}$.}
  \label{tab:sep_a10}
  \centering
  \begin{tabular}{lcccccc}
    \hline\hline
    Method & $x_\mathrm{sep}/H$ & $x_\mathrm{reat}/H$ & $\Delta x_\mathrm{reat}/H$ & $L_\mathrm{sep}/H$ & Error (\%) & $L_\mathrm{std}/H$ \\
    \hline
    Krank \textit{et al.}\cite{krank2018direct} & 0.17 & 5.04 & -- & 4.87 & -- & -- \\
    WRLES & 0.16 & 4.94 & $-$0.10 & 4.78 & $-$1.9 & 0.24 \\
    WURLES & 0.40 & 3.76 & $-$1.28 & 3.37 & $-$30.9 & 0.12 \\
    CWMLES & 0.47 & 3.39 & $-$1.65 & 2.92 & $-$40.0 & 0.12 \\
    GWMLES & 0.34 & 4.87 & $-$0.17 & 4.53 & $-$7.0 & 0.19 \\
    GWMLES,&  \multirow{2}{*}{0.46} &  \multirow{2}{*}{4.90} &  \multirow{2}{*}{$-$0.14} &  \multirow{2}{*}{4.45} &  \multirow{2}{*}{$-$8.7} &  \multirow{2}{*}{--} \\
    smoothed&&&&&& \\
    
    \hline
    PMLES & 0.33 & 4.68 & $-$0.36 & 4.35 & $-$10.6 & 0.05 \\
    \hline
    GWMLES ($C_{f,\mathrm{eff}}$) & 0.37 & 3.62 & $-$1.42 & 3.25 & $-$33.3 & -- \\
    PMLES ($C_{f,\mathrm{eff}}$) & 0.34 & 4.20 & $-$0.84 & 3.86 & $-$20.7 & -- \\
    \hline\hline
  \end{tabular}
\end{table}

The errors are relative to the DNS. WURLES and CWMLES underpredict the separation length by $30.9\%$ and $40.0\%$, respectively; in this strongly separated flow, the equilibrium wall model performs worse than the coarse grid without a wall model. GWMLES reduces this error to $-7.0\%$. The difference of the reattachment point from the DNS ($\Delta x_\mathrm{reat}$) is $-0.17H$ for GWMLES ($-0.10H$ for WRLES), compared with $-1.28H$ for WURLES and $-1.65H$ for CWMLES, so that GWMLES removes $87\%$ of the reattachment error of WURLES. This difference is comparable to the sub-window standard deviation $L_\mathrm{std}$ of GWMLES ($0.19H$). With the five-cell moving average of $C_{f,x}$, the separation point moves to $0.46H$ and the separation-length error becomes $-8.7\%$, whereas the reattachment point hardly changes ($4.90H$). The same moving average changes the separation length of the other methods by at most $3.6\%$. PMLES is discussed in Sec.~\ref{sec:pmles}.

\subsection{Periodic hill at $Re=5600$, $\alpha=0.5$}
\label{sec:aposteriori_a05}

The steeper hill geometry $\alpha = 0.5$ provides a second, physically distinct test case: the shorter domain and steeper leeward slope lead to separation further downstream of the crest. This geometry was also used in training. As shown in Sec.~\ref{sec:validation}, WRLES agrees with the DNS within $0.5\%$ in the separation length also for this geometry.

\begin{figure*}
\centering
\includegraphics[scale=0.6]{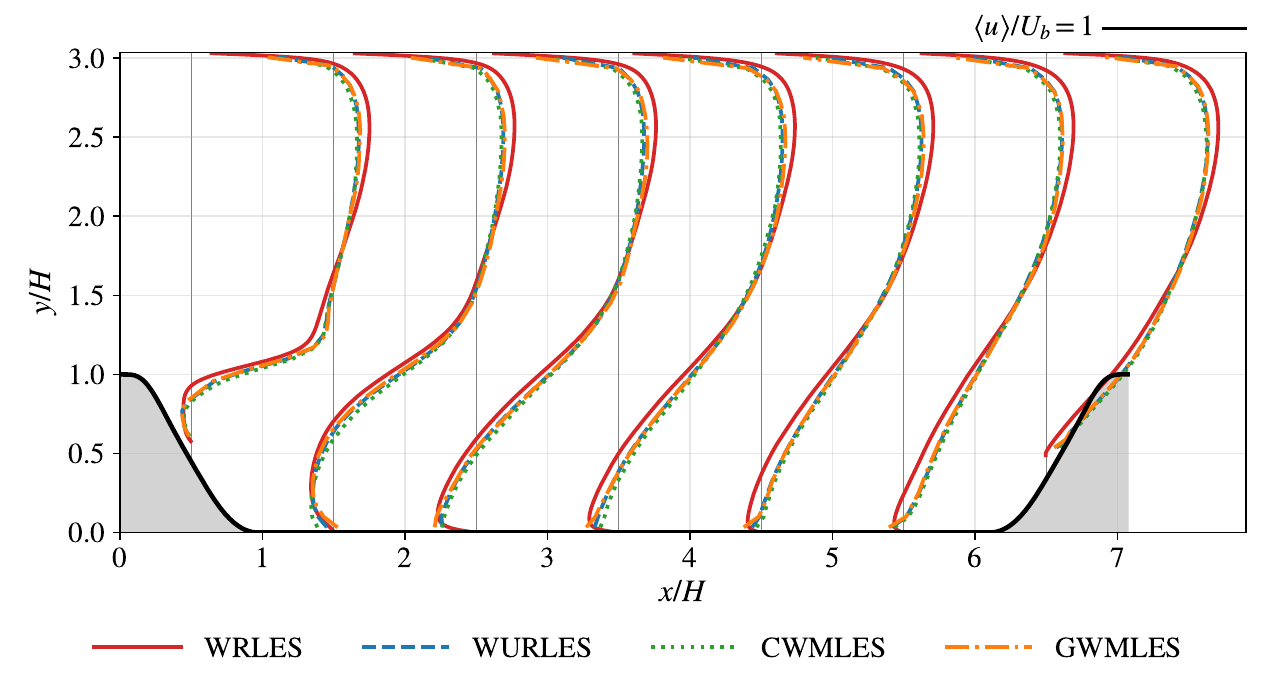}
\caption{\label{fig:apost_umean_a05}Mean streamwise velocity profiles at $x/H = 0.5$--$6.5$ for the online-coupled simulations at $Re = 5600$, $\alpha = 0.5$. Line styles and offsets as in Fig.~\ref{fig:apost_umean_a10}.}
\end{figure*}

Fig.~\ref{fig:apost_umean_a05} shows the mean streamwise velocity profiles at $x/H = 0.5$--$6.5$, in increments of 1.

Unlike for $\alpha = 1.0$, GWMLES does not substantially improve the mean velocity over WURLES and CWMLES: the three coarse-grid methods give nearly the same profiles, and their deviation from WRLES is common to all three. In the recirculation region, GWMLES is slightly closer to WRLES near the wall.

\begin{figure*}
\centering
\includegraphics[scale=0.6]{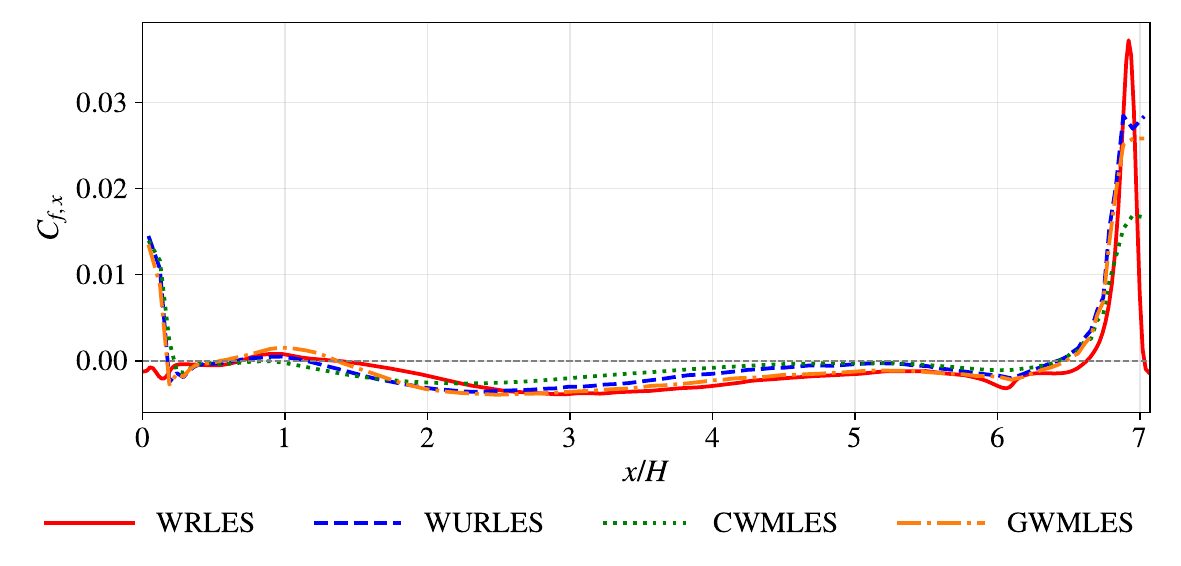}
\caption{\label{fig:apost_cf_a05}Time-mean skin friction coefficient $C_{f,x}$ for the online-coupled simulations for $\alpha = 0.5$ at $Re = 5600$. Line styles as in Fig.~\ref{fig:apost_umean_a10}.}
\end{figure*}

The skin-friction distribution is shown in Fig.~\ref{fig:apost_cf_a05}, and the separation quantities are summarized in Table~\ref{tab:sep_a05}, with the DNS of Xiao \textit{et al.}\cite{xiao_flows_2020} as the reference.
As for $\alpha = 1.0$, the cell-scale scatter of the $C_{f,x}$ of GWMLES is small ($3.3\times10^{-5}$ r.m.s.), and the standard deviation of the separation length over the four sub-windows is $0.07H$.

\begin{table}[t]
  \caption{Separation point $x_\mathrm{sep}$, reattachment point $x_\mathrm{reat}$ and separation length $L_\mathrm{sep}$ at $Re=5600$, $\alpha=0.5$. Quantities and separation rule as in Table~\ref{tab:sep_a10_val}; $\Delta x_\mathrm{reat}$ as in Table~\ref{tab:sep_a10}. Because $C_{f,x}$ is close to zero downstream of the crest in this geometry, $x_\mathrm{sep}$ and hence $L_\mathrm{sep}$ depend strongly on the separation rule, whereas $x_\mathrm{reat}$ does not.}
  \label{tab:sep_a05}
  \centering
  \begin{tabular}{lcccccc}
    \hline\hline
    Method & $x_\mathrm{sep}/H$ & $x_\mathrm{reat}/H$ & $\Delta x_\mathrm{reat}/H$ & $L_\mathrm{sep}/H$ & Error (\%) & $L_\mathrm{std}/H$ \\
    \hline
    Xiao \textit{et al.}\cite{xiao_flows_2020} & 1.27 & 6.57 & -- & 5.30 & -- & -- \\
    WRLES & 1.35 & 6.63 & $+$0.06 & 5.28 & $-$0.5 & 0.01 \\
    WURLES & 1.14 & 6.43 & $-$0.14 & 5.28 & $-$0.4 & 0.51 \\
    CWMLES & 0.22 & 6.43 & $-$0.14 & 6.21 & $+$17.2 & 0.02 \\
    GWMLES & 1.36 & 6.48 & $-$0.09 & 5.12 & $-$3.4 & 0.07 \\
    \hline\hline
  \end{tabular}
\end{table}

WRLES agrees with the DNS within $0.5\%$ in the separation length and within $0.06H$ in the reattachment point. Downstream of the crest, $C_{f,x}$ of all methods stays close to zero ($|C_{f,x}| \lesssim 10^{-3}$) up to $x/H \approx 1.4$. In WRLES and GWMLES, a weak positive region at $x/H \approx 0.6$--$1.4$ separates this region from the main recirculation region, so that the separation points ($1.35H$ and $1.36H$) are close to that of the DNS ($1.27H$). In WURLES, the length of this positive region ($0.50H$) is nearly equal to the merging threshold of the separation rule ($0.5H$). Its separation point is $1.14H$ and its separation-length error is $-0.4\%$, but the sub-window standard deviation of the separation length is large ($0.51H$), and with the five-cell moving average of $C_{f,x}$ the separation point moves to $0.26H$ and the error becomes $+16.3\%$. In CWMLES, this positive region is absent, so that the separation point is $0.22H$ and the error is $+17.2\%$. The reattachment points of all methods lie within $0.15H$ of the DNS ($6.57H$; range $6.43$--$6.63H$). GWMLES agrees with WRLES within $0.15H$ at both the separation and reattachment points, with a separation-length error of $-3.4\%$ ($-3.6\%$ with the five-cell moving average). In this geometry, however, the reattachment point does not distinguish between the methods, and the differences between them arise primarily from the presence or absence of a weak positive region downstream of the crest.

\subsection{Contribution of the predicted mean wall stress}
\label{sec:pmles}

To separate the contribution of the predicted mean wall stress from that of its temporal variation, a control simulation, PMLES, is performed. In PMLES, the time- and span-averaged wall shear stress of WRLES is coarse-grained onto the LES grid in the same way as the training targets and imposed through the body-force coupling of Sec.~\ref{sec:online} without the network. The grid, the coupling parameters ($\gamma = 0.1$, $N = 20$) and the first-cell distance used in the target velocity are the same as in GWMLES.

The mean velocity of PMLES is almost indistinguishable from that of GWMLES (Fig.~\ref{fig:apost_umean_a10}). Its $C_{f,x}$ is also smooth and has a single recirculation region (Fig.~\ref{fig:apost_cf_a10}(a), Table~\ref{tab:sep_a10}). The reattachment point is $4.68H$ for PMLES and $4.87H$ for GWMLES; both reattach slightly upstream of WRLES ($4.94H$), and the two are comparable. Both underpredict the windward peak (GWMLES $0.022$, PMLES $0.020$, WRLES $0.032$). Since PMLES imposes the reference values, this reduction of the peak is a limitation of the body-force coupling rather than of the model.

The momentum removed from the flow at the wall per unit area is the viscous stress minus the body force applied in the first cell. Written with the same sign as $C_{f,x}$, it is $C_{f,\mathrm{eff}} = C_{f,x} - 2\langle f_x\rangle V/(A U_b^2)$, where $V$ is the volume of the first cell, $A$ the area of its wall face, and $\langle f_x\rangle$ the time-mean body force per unit mass. The body-force contribution, $-2\langle f_x\rangle V/(A U_b^2)$, is thus positive when the force acts in the $-x$ direction and negative when it acts in the $+x$ direction. The distribution of $C_{f,\mathrm{eff}}$ is shown in Fig.~\ref{fig:apost_cf_a10}(b). $\langle f_x\rangle$ is obtained from the fields stored over the averaging interval, taking into account that the body force is applied only once every $N$ steps. Averaged over the wall, the viscous part, the body-force contribution and $C_{f,\mathrm{eff}}$ are $1.28\times10^{-3}$, $+0.40\times10^{-3}$ and $1.68\times10^{-3}$ for PMLES, and $1.36\times10^{-3}$, $+0.88\times10^{-3}$ and $2.24\times10^{-3}$ for GWMLES. The imposed value (time-mean WRLES stress coarse-grained onto the LES grid) is $1.03\times10^{-3}$, the same as the wall average of WRLES itself. In PMLES, too, the wall-averaged body-force contribution is positive, and $C_{f,\mathrm{eff}}$ is 1.6 times the imposed value; that of GWMLES is about 2.2 times the imposed value. The coupling controls the velocity of the first cell, i.e.\ the viscous part of the wall stress; the total momentum removed at the wall, including the body force, is not constrained to equal the imposed stress.

The excess is not uniform along the wall. We divide the wall into the crest and leeward slope ($0 \le x < W$, with the hill width $W = 1.93H$), the flat bottom ($W \le x < L_x - W$) and the windward slope ($L_x - W \le x < L_x$). On the windward slope, where most of the positive wall stress acts, $C_{f,\mathrm{eff}}$ of GWMLES is within $5\%$ of the imposed value ($7.95$ against $8.32\times10^{-3}$, averaged over the slope), and the body-force contribution is small ($+0.10\times10^{-3}$). On the flat bottom, the viscous part of GWMLES is close to the imposed value ($-1.01$ against $-1.13\times10^{-3}$), but the body force adds $+1.46\times10^{-3}$; about $70\%$ of the wall-averaged excess arises there. On the crest and leeward slope, $C_{f,\mathrm{eff}}$ is positive for GWMLES and PMLES ($+0.74$ and $+0.88\times10^{-3}$) and also for CWMLES ($+0.92\times10^{-3}$), whereas the imposed value is negative ($-1.17\times10^{-3}$); just downstream of the crest, upstream of separation, all coarse-grid methods give large positive values where the reference is close to zero. The PMLES values also differ locally from the imposed ones: at the windward peak ($x/H = 8.75$), $C_{f,\mathrm{eff}}$ is $0.018$ against an imposed value of about $0.03$, and near the crest ($x/H < 0.3$) it is $0.017$ against an imposed value close to zero. Thus, even when the reference mean stress is imposed as the target, the body force changes both the amount and the location of the momentum removal at the wall. The equilibrium wall model also removes more momentum than the reference over the whole wall ($2.6$ times). The agreement between the mean flow of PMLES and GWMLES and WRLES can therefore not be explained by correct mean momentum removal at the wall.

When the separation quantities are evaluated from $C_{f,\mathrm{eff}}$ with the same rule, $x_\mathrm{sep} = 0.34H$ and $x_\mathrm{reat} = 4.20H$ for PMLES and $0.37H$ and $3.62H$ for GWMLES; for both, the reattachment point moves upstream of the value obtained from the viscous part ($4.68H$ and $4.87H$). In this paper, the separation quantities of all methods, including those quoted in the Abstract and the Conclusions, are obtained from the viscous part $C_{f,x}$. Since the wall eddy viscosity is a scalar (Sec.~\ref{sec:online}), the sign of $C_{f,x}$ follows that of the velocity in the first cell in all coarse-grid methods, CWMLES included, so that these quantities describe the direction of the near-wall flow. $C_{f,\mathrm{eff}}$, in contrast, describes the momentum removed at the wall; for WURLES and CWMLES, which have no body force, the two coincide. Evaluated from $C_{f,\mathrm{eff}}$, the separation length of GWMLES ($3.25H$, $-33.3\%$) is comparable to that of WURLES ($-30.9\%$), and that of PMLES is $3.86H$ ($-20.7\%$) (Table~\ref{tab:sep_a10}).

On the upper wall, the wall-averaged $C_{f,\mathrm{eff}}$ is $19\%$ (GWMLES), $26\%$ (CWMLES, model stress) and $42\%$ (PMLES) below that of WRLES ($7.27\times10^{-3}$). There, the body force of PMLES acts in the $+x$ direction ($-1.65\times10^{-3}$), whereas that of GWMLES acts in the $-x$ direction ($+1.71\times10^{-3}$).

PMLES is a control simulation rather than a usable wall model: it requires the time-mean wall stress of a reference solution, which is not available in practical simulations. GWMLES obtains a comparable mean flow and reattachment point without this information.

\subsection{Sensitivity to the coupling parameters}
\label{sec:coupling_sensitivity}

The coupling of Eq.~\eqref{eq:bodyforce} has two parameters, the relaxation coefficient $\gamma$ and the update interval $N$. Their effects are examined at $Re=5600$, $\alpha=1.0$ with three cases at $\gamma=1$ and five cases at $\gamma=0.1$ (Table~\ref{tab:gammaN}). The ratio $\gamma/N$ is the correction applied per time step on average; comparing cases with the same $\gamma/N$ separates the effect of the size of each correction from that of the correction applied per unit time.

\subsubsection{Effect of the relaxation coefficient $\gamma$}

\begin{figure*}
   \centering
   \includegraphics[scale=0.6]{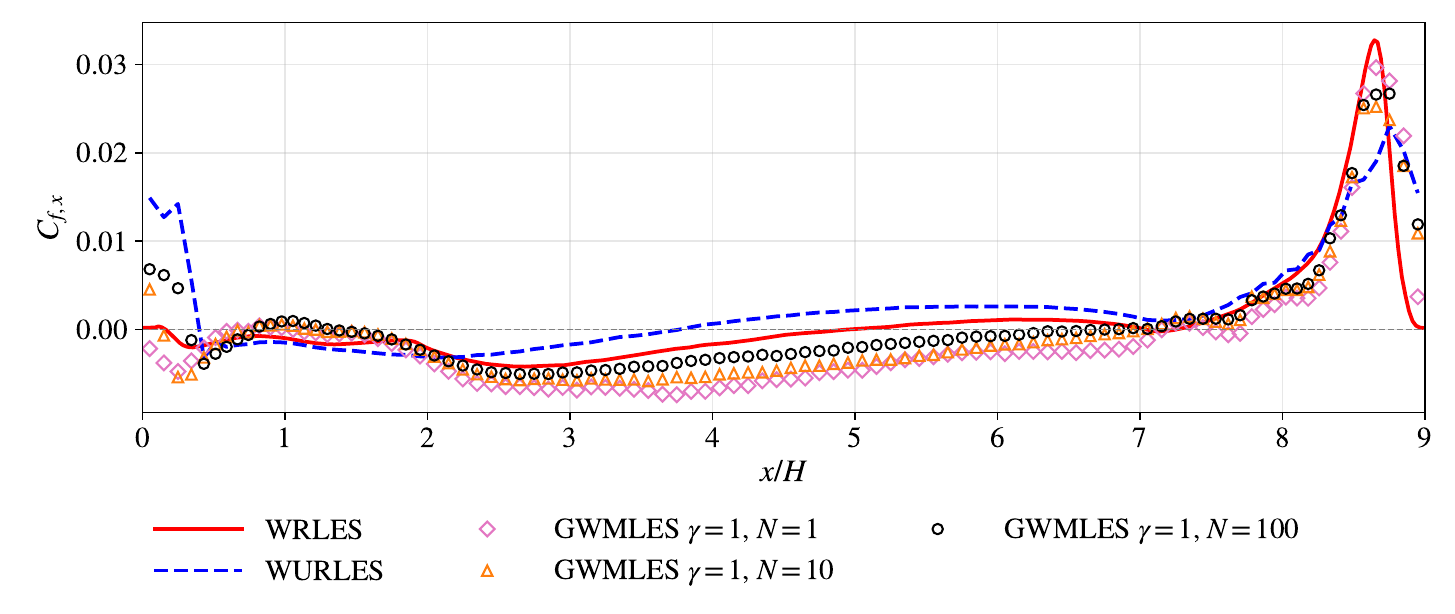}
   \caption{Time-mean skin friction coefficient $C_{f,x}$ of GWMLES with full correction ($\gamma=1$) for $\alpha = 1.0$ at $Re = 5600$. Red solid: WRLES; blue dashed: WURLES;
   open pink diamonds: $N=1$; open orange triangles: $N=10$; open black circles: $N=100$.}
   \label{fig:gamma1_cfx}
\end{figure*}

First, three cases with full correction ($\gamma = 1$) are computed,
varying the update interval as $N = 1, 10, 100$.
Fig.~\ref{fig:gamma1_cfx} shows the time-averaged streamwise skin
friction coefficient $C_{f,x}$.

\begin{table*}[t]
  \caption{Sensitivity of GWMLES to the relaxation coefficient $\gamma$ and the update interval $N$ at $Re=5600$, $\alpha=1.0$. $\gamma/N$ is the correction applied per time step on average; $N\Delta t^+=N\Delta t\,u_\tau^2/\nu$ is given for the range $u_\tau\approx0.043$--$0.110\,U_b$. The baseline is $\gamma=0.1$, $N=20$. Averaging interval $tU_b/H = 1000$ for $N=10$ and 20 and $500$ otherwise. Quantities and separation rule as in Table~\ref{tab:sep_a10_val}.}
  \label{tab:gammaN}
  \centering
  \begin{tabular}{cccccccc}
    \hline\hline
    $\gamma$ & $N$ & $\gamma/N$ & $N\Delta t^+$ & $x_\mathrm{sep}/H$ & $x_\mathrm{reat}/H$ & $L_\mathrm{sep}/H$ & Error (\%) \\
    \hline
    \multicolumn{4}{l}{Krank \textit{et al.}\cite{krank2018direct}} & 0.17 & 5.04 & 4.87 & -- \\
    \hline
    0.1 & 1 & 0.1 & 0.52--3.37 & 1.57 & 6.94 & 5.37 & $+$10.3 \\
    0.1 & 5 & 0.02 & 2.6--17 & 1.43 & 7.13 & 5.71 & $+$17.1 \\
    0.1 & 10 & 0.01 & 5.2--34 & 0.31 & 5.79 & 5.48 & $+$12.5 \\
    0.1 & 20$^\ast$ & 0.005 & 10.4--67 & 0.34 & 4.87 & 4.53 & $-$7.0 \\
    0.1 & 100 & 0.001 & 52.0--337 & 0.39 & 4.10 & 3.71 & $-$23.9 \\
    \hline
    1 & 1 & 1 & 0.52--3.37 & 0.01 & 7.72 & 7.71 & $+$58.3 \\
    1 & 10 & 0.1 & 5.2--34 & 0.14 & 7.02 & 6.89 & $+$41.4 \\
    1 & 100 & 0.01 & 52.0--337 & 1.33 & 6.75 & 5.42 & $+$11.2 \\
    \hline\hline
  \end{tabular}
  \par\smallskip\footnotesize $^\ast$ Baseline GWMLES (same run as in Table~\ref{tab:sep_a10}).
\end{table*}

In all three cases, the recirculation region extends to the foot of the windward slope of the next hill, and the reattachment point lies at $6.75H$--$7.72H$ (Table~\ref{tab:gammaN}). The separation length is strongly overpredicted for $N = 1$ ($+58.3\%$). The result is not determined by the time-averaged correction $\gamma/N$ alone. For $\gamma/N = 0.01$, $\gamma = 1$ ($N = 100$) gives a reattachment point of $6.75H$, far downstream of that for $\gamma = 0.1$ ($N = 10$, $5.79H$), so that the size of each correction, $\gamma$, also matters. For the larger value $\gamma/N = 0.1$, in contrast, $(\gamma, N) = (0.1, 1)$ and $(1, 10)$ both extend the recirculation region to the foot of the next hill ($6.94H$ and $7.02H$): once the correction per unit time is too large, it determines the result regardless of $\gamma$. The r.m.s.\ deviation of $C_{f,x}$ from its five-cell moving average is $0.9\times10^{-4}$--$1.9\times10^{-4}$ for $\gamma = 1$, 1.5--3.5 times that of the baseline, but remains of the same order as for PMLES.

The effect of $\gamma$ can be partly understood from how the force is applied. Immediately
after the body force of Eq.~\eqref{eq:bodyforce} is applied, the
first-cell velocity can be written, in a linearized approximation
that neglects the contributions of advection and diffusion, as
\begin{equation}
  \tilde{\bm{u}}^{\,n+1} \approx
  (1 - \gamma)\,\tilde{\bm{u}}^{\,n}
  + \gamma\,\bm{u}_{\mathrm{target}}^{\,n},
  \label{eq:relaxation_map}
\end{equation}
which is identical in form to an under-relaxation iteration in
numerical analysis, with $\gamma$ playing the role of the relaxation
factor. 
The integral time scale of the autocorrelation of $\tau_{wx}$ obtained from WRLES is $T_{\mathrm{int}} \approx 0.42$--$0.59$ at four stations (Appendix~\ref{app:Tint}). The baseline update interval $N\Delta t = 1.0$ ($N = 20$) is 1.7--2.4 times $T_{\mathrm{int}}$ and close to the first zero crossing $s_0$ (0.96--1.34), so that successive inferences see nearly uncorrelated fields ($R(1.0) = -0.03$--$0.19$). For the update interval of $\gamma = 1$, $N = 10$ (0.5), the correlation is 0.35--0.51.
The autocorrelation of the generator output itself was not evaluated, since its time series was not stored. Setting $\gamma = 1$ amounts to forcing the first-cell velocity to follow each instantaneous prediction completely at every update, so that the scatter of the predictions is passed to the flow without attenuation; this is consistent with the somewhat larger cell-scale scatter of $C_{f,x}$ for $\gamma = 1$ (1.5--3.5 times that of the baseline). For $\gamma < 1$, in the absence of the flow response between updates, Eq.~\eqref{eq:relaxation_map} acts as an exponential moving average over successive inference outputs, with a time constant of about $N\Delta t/\gamma$ ($=10$ for the baseline), i.e.\ about 17--24 times $T_{\mathrm{int}}$, and therefore smooths the scatter of the predictions in time. This linear argument, however, does not explain the main effect of the coupling parameters, the shift of the reattachment point.

\subsubsection{Effect of the update interval $N$}

\begin{figure*}
    \centering
    \includegraphics[scale=0.6]{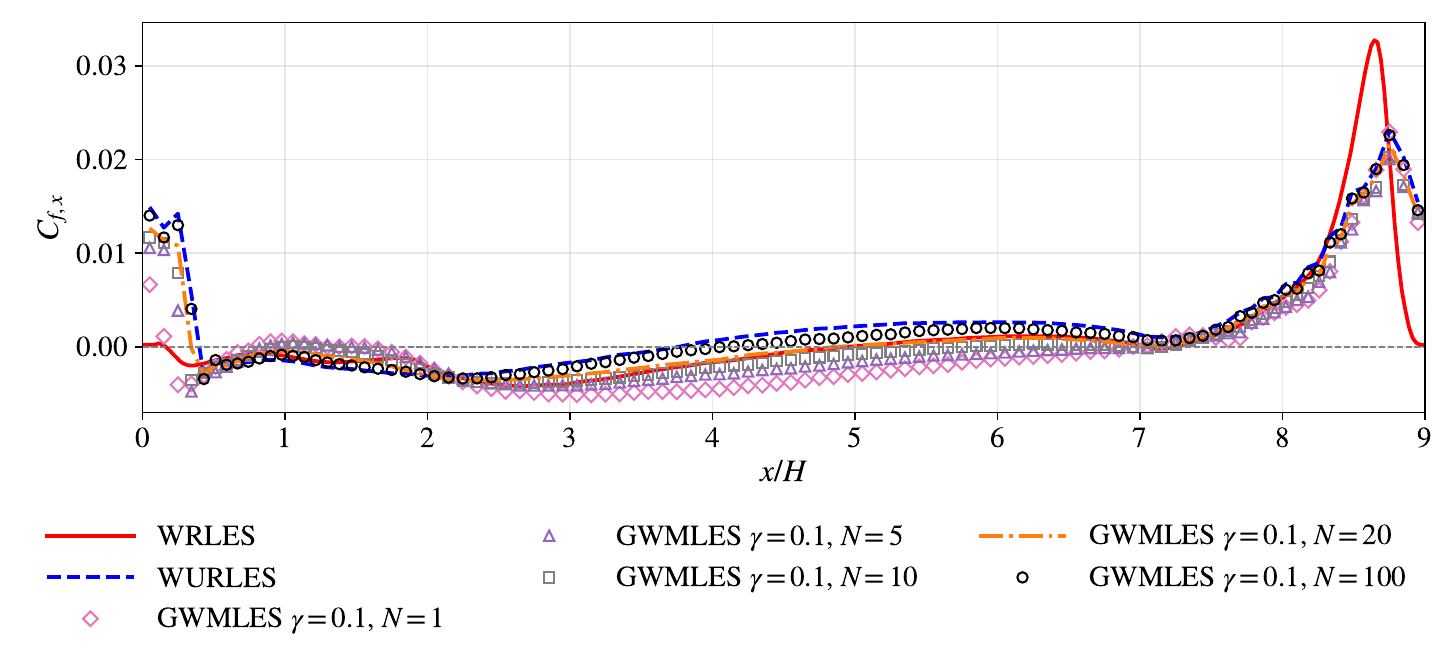}
    \caption{Time-mean skin friction coefficient $C_{f,x}$ of GWMLES with $\gamma = 0.1$ for $\alpha = 1.0$ at $Re = 5600$. Red solid: WRLES; blue dashed: WURLES; open pink diamonds: $N=1$; open purple triangles: $N=5$; open gray squares: $N=10$; orange dash-dotted: $N=20$ (baseline); open black circles: $N=100$.}
    \label{fig:N_sensitivity_cfx}
\end{figure*}

Next, with the relaxation coefficient fixed at
$\gamma = 0.1$, five cases with update intervals
$N = 1, 5, 10, 20, 100$ are compared.
Fig.~\ref{fig:N_sensitivity_cfx} shows the $C_{f,x}$ distributions,
and Table~\ref{tab:gammaN} summarizes the separation point,
reattachment point, and separation length. The table also lists the
update interval expressed in wall units,
$N\Delta t^+ = N\Delta t\, u_\tau^2/\nu$; since $u_\tau$ varies from
the windward accelerating region to the leeward separated region as
$u_\tau \approx 0.043$--$0.110$, it is given as a range.

The results show a clear trend with the correction per unit time, $\gamma/(N\Delta t)$: the stronger the correction, the farther downstream the reattachment point. For $N = 1$ and 5, the recirculation region extends to the foot of the next hill ($x_\mathrm{reat} = 6.94H$ and $7.13H$); for $N = 10$, $20$ and $100$, $x_\mathrm{reat} = 5.79H$, $4.87H$ and $4.10H$, respectively. For $N = 100$, the correction is reduced to one fifth of the baseline, the effect of the model is lost, and the result approaches WURLES ($3.76H$). This is a loss of the model's influence rather than a numerical instability; the update interval for $N = 100$, $N\Delta t = 5$, exceeds half the flow-through time $L_x/U_b = 9$. Because a short positive region downstream of the crest makes the detected separation point switch between about $0.3H$ and $1.3$--$1.6H$, the cases are compared here by the reattachment point.

Together with the results for $\gamma$ in the preceding section, the coupling requires two conditions. First, the size of each correction, $\gamma$, must be sufficiently small. Second, with $\gamma \ll 1$, the correction per unit time, $\gamma/N$, must lie in an appropriate range: if it is too large, the recirculation region becomes too long, and if it is too small, the effect of the model is lost. Even within this range, the separation quantities are sensitive to $N$ (the reattachment points for $N = 10$ and 20 differ by $0.9H$), and $N$ cannot be selected by a clear criterion. In the present study, $N = 20$, for which the reattachment point is closest to the DNS in this \textit{a posteriori} comparison, is used as the baseline, and the same value is used for all other conditions (Sec.~\ref{sec:generalization}). The agreement under the training condition is therefore a result that includes this choice of parameter. With $N = 20$, the number of inferences is also half that for $N = 10$. The cell-scale scatter of $C_{f,x}$ is $4\times10^{-5}$--$8\times10^{-5}$ (r.m.s.) for all $N$ with $\gamma = 0.1$ and depends little on $N$.

In summary, at the training condition ($\alpha = 1.0$), GWMLES on the WURLES grid brings the mean velocity and the Reynolds stresses in the separated region into close agreement with WRLES, predicts the reattachment point within $0.17H$ of the DNS, and reduces the separation-length error from $-31\%$ (WURLES) and $-40\%$ (CWMLES) to $-7.0\%$. The simulation with the reference mean wall stress imposed (PMLES) gives a comparable mean flow and reattachment point. The mean momentum removed at the wall, however, is about 2.2 times the reference for GWMLES and 1.6 times for PMLES, so that the agreement of the mean flow cannot be explained by the mean wall stress. The separation quantities are sensitive to the coupling parameter $N$. The reduction of the windward peak of $C_{f,x}$ is attributed mainly to the body-force coupling. At $\alpha = 0.5$, GWMLES agrees with WRLES within $0.15H$ in both the separation and the reattachment point, with a separation-length error of $-3.4\%$. The reattachment points of all methods, however, are close to the DNS, and the differences between the methods arise mainly from the presence or absence of the weak positive region downstream of the crest.

\section{Generalization}
\label{sec:generalization}

A central requirement for a practically useful machine-learning-based wall model is that it remain predictive beyond the conditions of its training data. The generator was trained exclusively on data at $Re = 5600$ for $\alpha = 1.0$ and $\alpha = 0.5$. This section evaluates the trained model, without any retraining or parameter adjustment, at an unseen Reynolds number ($Re = 10595$, Sec.~\ref{sec:gen_re}) and unseen hill geometries ($\alpha = 0.8$, Sec.~\ref{sec:gen_alpha_08} and $\alpha = 1.5$, Sec.~\ref{sec:gen_alpha_15}). The coupling parameters ($\gamma = 0.1$, $N = 20$) and the target height of the input cell ($0.30H$; Table~\ref{tab:grid}) are the same as at the training condition.

\subsection{Generalization to $Re = 10595$}
\label{sec:gen_re}

\begin{figure*}
\centering
\includegraphics[scale=0.6]{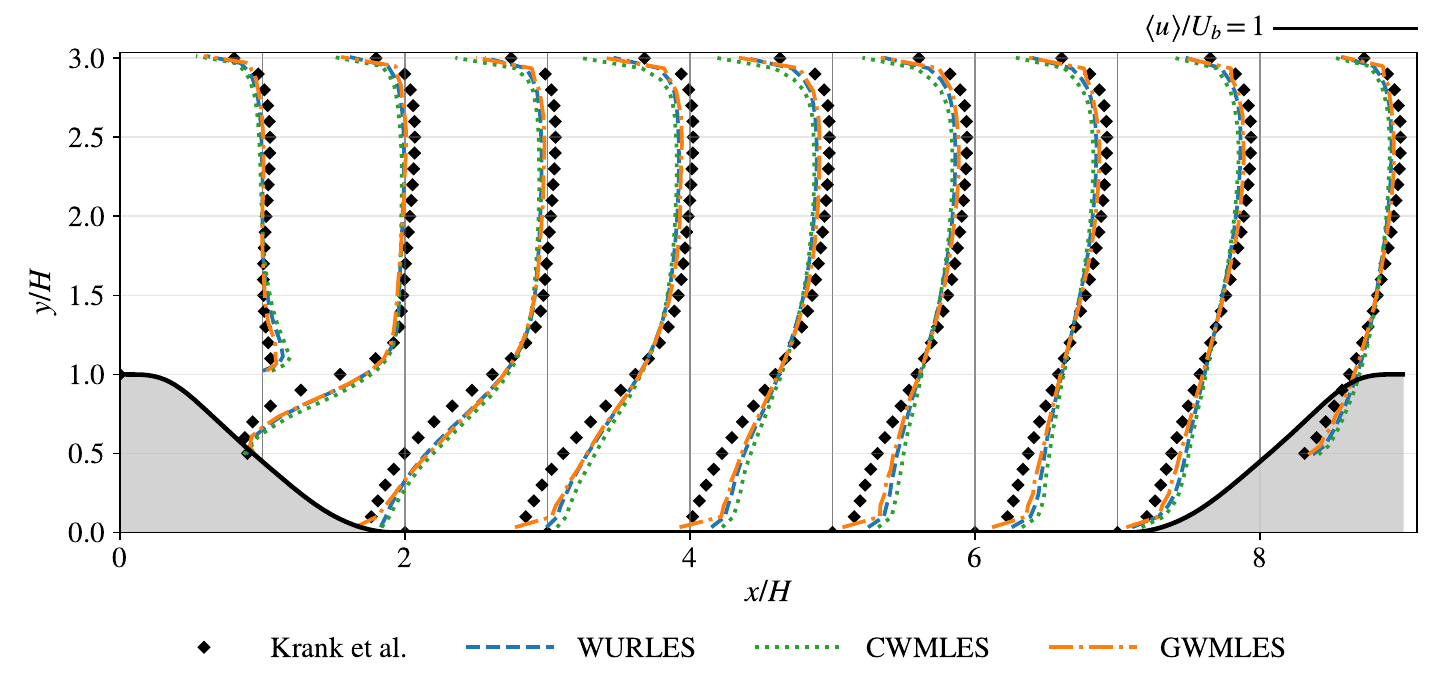}
\caption{\label{fig:gen_re_umean}Mean streamwise velocity profiles at $x/H = 0$--$8$ for $Re = 10595$, $\alpha = 1.0$. Black diamonds: DNS of Krank \textit{et al.}\cite{krank2018direct}; blue dashed: WURLES; green dotted: CWMLES; orange dash-dotted: GWMLES. Offsets as in Fig.~\ref{fig:apost_umean_a10}.}
\end{figure*}

Fig.~\ref{fig:gen_re_umean} shows the mean streamwise velocity profiles at $Re = 10595$, $\alpha = 1.0$, comparing the DNS of Krank \textit{et al.}\cite{krank2018direct}, WURLES, CWMLES, and GWMLES.

Note that no WRLES is performed at this Reynolds number; the DNS of Krank \textit{et al.}\cite{krank2018direct} serves as the reference. At this higher Reynolds number the first off-wall grid point of the coarse grid lies at $\Delta y^+_1 \approx 9$--$22$ (Table~\ref{tab:grid}), i.e., the near-wall resolution is even further from wall-resolving requirements than at $Re = 5600$. Accordingly, WURLES deviates strongly from the DNS, and CWMLES does not improve on WURLES. GWMLES does not show a marked improvement either.

\begin{figure*}
\centering
\includegraphics[scale=0.6]{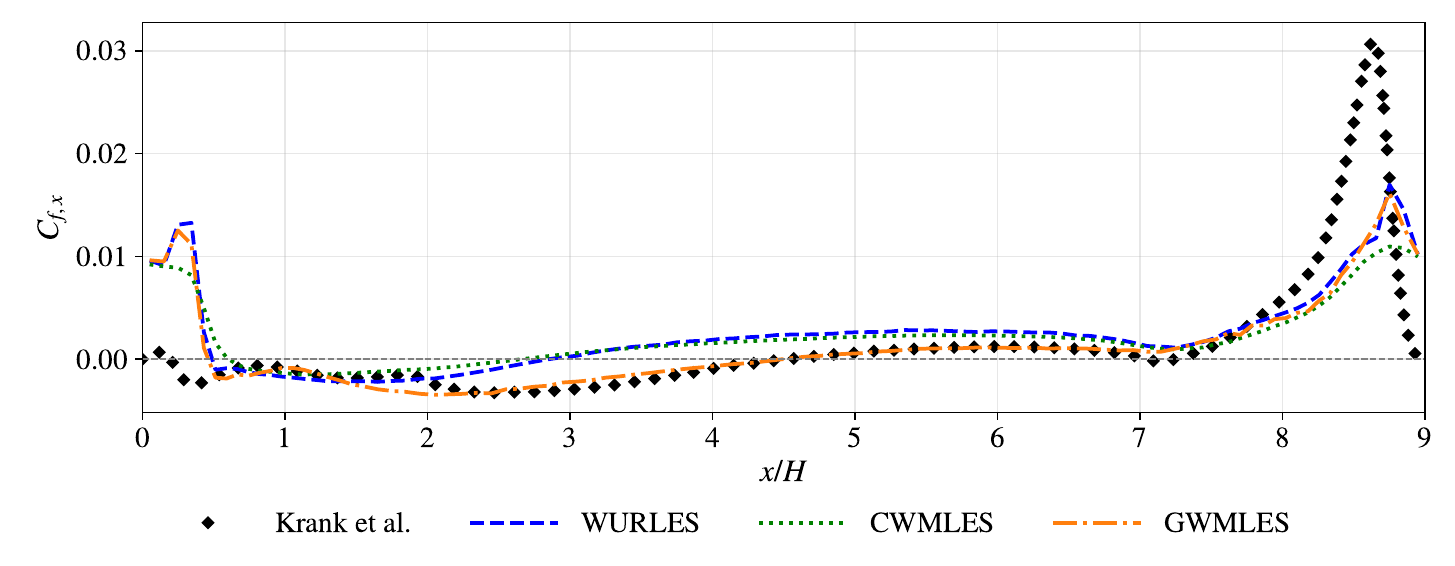}
\caption{\label{fig:gen_re_cf}Time-mean skin friction coefficient $C_{f,x}$ for $Re = 10595$, $\alpha = 1.0$. Black diamonds: DNS of Krank \textit{et al.}\cite{krank2018direct}; blue dashed: WURLES; green dotted: CWMLES; orange dash-dotted: GWMLES.}
\end{figure*}

Fig.~\ref{fig:gen_re_cf} shows $C_{f,x}$. WURLES and CWMLES exceed the DNS for $x/H \approx 3$--$7$, whereas GWMLES agrees closely with the DNS for $x/H \approx 0.6$--$7.3$. The windward peak is about half of the DNS value for all coarse-grid methods. The r.m.s.\ deviation of the $C_{f,x}$ of GWMLES from its five-cell moving average is $4.8\times10^{-5}$, of the same magnitude as for CWMLES ($3.6\times10^{-5}$). At this Reynolds number, the mean velocity profiles of the three coarse-grid methods are nearly the same (Fig.~\ref{fig:gen_re_umean}); the difference between them appears in the wall stress, which is evaluated in the first cell and is directly influenced by the body-force coupling.

The separation quantities are summarized in Table~\ref{tab:sep_re10595}. WURLES and CWMLES underpredict the separation length by $45.4\%$ and $52.6\%$, respectively, larger errors than at $Re = 5600$. CWMLES samples the velocity at $0.305H$, as at $Re = 5600$; with a sampling height of $0.185H$, its separation quantities differ by at most $0.01H$, so that the equilibrium model is insensitive to this change here. GWMLES gives $L_\mathrm{sep} = 4.02H$ ($-6.7\%$) and a reattachment point of $4.48H$ (DNS $4.51H$). The difference of the reattachment point from the DNS is $-0.03H$, compared with $-1.67H$ for WURLES and $-1.86H$ for CWMLES, so that GWMLES removes $98\%$ of the reattachment error of WURLES. The reattachment point of the DNS moves upstream from $5.04H$ at $Re = 5600$ to $4.51H$; that of GWMLES moves from $4.87H$ to $4.48H$. The table also lists the results of Duprat \textit{et al.}~\cite{duprat2011wall} for the same configuration. Their errors are relative to the LES of Breuer \textit{et al.}~\cite{breuer2007development} ($L_\mathrm{sep} = 4.50H$) used there as the reference, so the table gives, for all rows, the errors relative to both the DNS and this LES, together with the difference of the reattachment point from the DNS. Relative to the DNS, the separation-length error is $-50.1\%$ for Spalding's law, $-0.9\%$ ($y^+_f = 5$) and $-19.5\%$ ($y^+_f = 40$) for the model of Duprat \textit{et al.}, and $-9.7\%$ for the model of Manhart (the LES of Breuer \textit{et al.} itself gives $+4.4\%$); GWMLES ($-6.7\%$) is comparable to these non-equilibrium models. Since the grids, numerical methods and reference data differ, this comparison is only indicative.

\begin{table*}[t]
  \caption{Separation point $x_\mathrm{sep}$, reattachment point $x_\mathrm{reat}$ and separation length $L_\mathrm{sep}$ at $Re=10595$, $\alpha=1.0$ (Reynolds number not included in training). Quantities and separation rule as in Table~\ref{tab:sep_a10_val}; $\Delta x_\mathrm{reat}$ as in Table~\ref{tab:sep_a10}. The lower part lists the values reported by Duprat \textit{et al.}~\cite{duprat2011wall} for the same configuration (33 wall-normal grid points, first grid point at $y^+_f$). ``Error (DNS)'' and ``Error (LES)'' are the errors of $L_\mathrm{sep}$ relative to the DNS of Krank \textit{et al.}~\cite{krank2018direct} and to the wall-resolved LES of Breuer \textit{et al.}~\cite{breuer2007development} ($L_\mathrm{sep} = 4.50H$), respectively; for the models of Duprat \textit{et al.}, ``Error (LES)'' is the value reported by them. The grids, numerical methods and reference data differ from those of the present study, so that this comparison is only indicative.}
  \label{tab:sep_re10595}
  \centering
  \begin{tabular}{lcccccc}
    \hline\hline
    Method & $x_\mathrm{sep}/H$ & $x_\mathrm{reat}/H$ & $\Delta x_\mathrm{reat}/H$ & $L_\mathrm{sep}/H$ & Error (DNS, \%) & Error (LES, \%) \\
    \hline
    Krank \textit{et al.}\cite{krank2018direct} & 0.20 & 4.51 & -- & 4.31 & -- & $-$4.2 \\
    WURLES & 0.49 & 2.84 & $-$1.67 & 2.36 & $-$45.4 & $-$47.6 \\
    CWMLES & 0.61 & 2.65 & $-$1.86 & 2.04 & $-$52.6 & $-$54.7 \\
    GWMLES & 0.46 & 4.48 & $-$0.03 & 4.02 & $-$6.7 & $-$10.7 \\
    GWMLES ($y_h=0.185H$) & 0.46 & 7.13 & $+$2.62 & 6.67 & $+$54.7 & $+$48.2 \\
    \hline
    \multicolumn{7}{l}{Duprat \textit{et al.}~\cite{duprat2011wall}} \\
    Breuer \textit{et al.}~\cite{breuer2007development} & 0.19 & 4.69 & $+$0.18 & 4.50 & $+$4.4 & -- \\
    Duprat model, $y^+_f=5$ & 0.38 & 4.65 & $+$0.14 & 4.27 & $-$0.9 & $-$5.2 \\
    Duprat model, $y^+_f=40$ & 0.45 & 3.92 & $-$0.59 & 3.47 & $-$19.5 & $-$23.0 \\
    Manhart model, $y^+_f=5$ & 0.38 & 4.27 & $-$0.24 & 3.89 & $-$9.7 & $-$13.6 \\
    Spalding's law, $y^+_f=5$ & 0.53 & 2.68 & $-$1.83 & 2.15 & $-$50.1 & $-$52.3 \\
    \hline\hline
  \end{tabular}
\end{table*}

All input channels are made dimensionless with $U_b$ and $H$ [Eq.~(\ref{eq:channels})], and the network is trained at $Re = 5600$ only. The input plane is therefore placed at the same height in outer units as in training ($y_h = 0.305H$), so that every input channel has the same definition as in the training data. In wall units, this plane lies higher than at $Re = 5600$ ($y_h^+ = 127$--$298$, against $74$--$188$; Table~\ref{tab:grid}). For comparison, the input plane was also placed at the same height in wall units as in training ($0.185H$, $y_h^+ = 77$--$181$). The $d_h$ channel, which the network uses as information on the position (Sec.~\ref{sec:importance}), then lies below its training range (about $0.12H$--$0.19H$, against $0.22H$--$0.33H$ at $\alpha = 1.0$ and $0.19H$--$0.31H$ at $\alpha = 0.5$), and the reattachment point moves to $7.13H$, $2.6H$ downstream of the DNS (Table~\ref{tab:sep_re10595}). For the present model, the inputs must therefore be given in the same nondimensional form as in training; the wall-unit argument for the sampling height of conventional wall models, whose inputs are expressed in wall units, does not apply. The network has no information on $\nu$, and at $Re = 10595$ the Reynolds-number dependence enters the prediction only through the resolved flow at the input plane. The wall-stress channel could carry such information through the local friction velocity, but its influence on the prediction is negligible (Sec.~\ref{sec:importance}). The result at one additional Reynolds number therefore does not show that the model represents the Reynolds-number dependence of the wall stress in general.

\subsection{Generalization to $\alpha = 0.8$}
\label{sec:gen_alpha_08}

Geometric generalization is first assessed with the intermediate hill shape $\alpha = 0.8$, which was not included in the training data. This geometry differs from the training cases in domain length, hill slope, and consequently in the streamwise distribution of the pressure gradient; the reference is the DNS of Xiao \textit{et al.}\cite{xiao_flows_2020}. The coarse grid for this geometry has 88 instead of 96 cells in the streamwise direction (Table~\ref{tab:grid}); its mean streamwise spacing ($0.094H$) is nearly the same as at $\alpha = 1.0$, but differs from that at $\alpha = 0.5$ ($0.074H$).

\begin{figure*}
\centering
\includegraphics[scale=0.6]{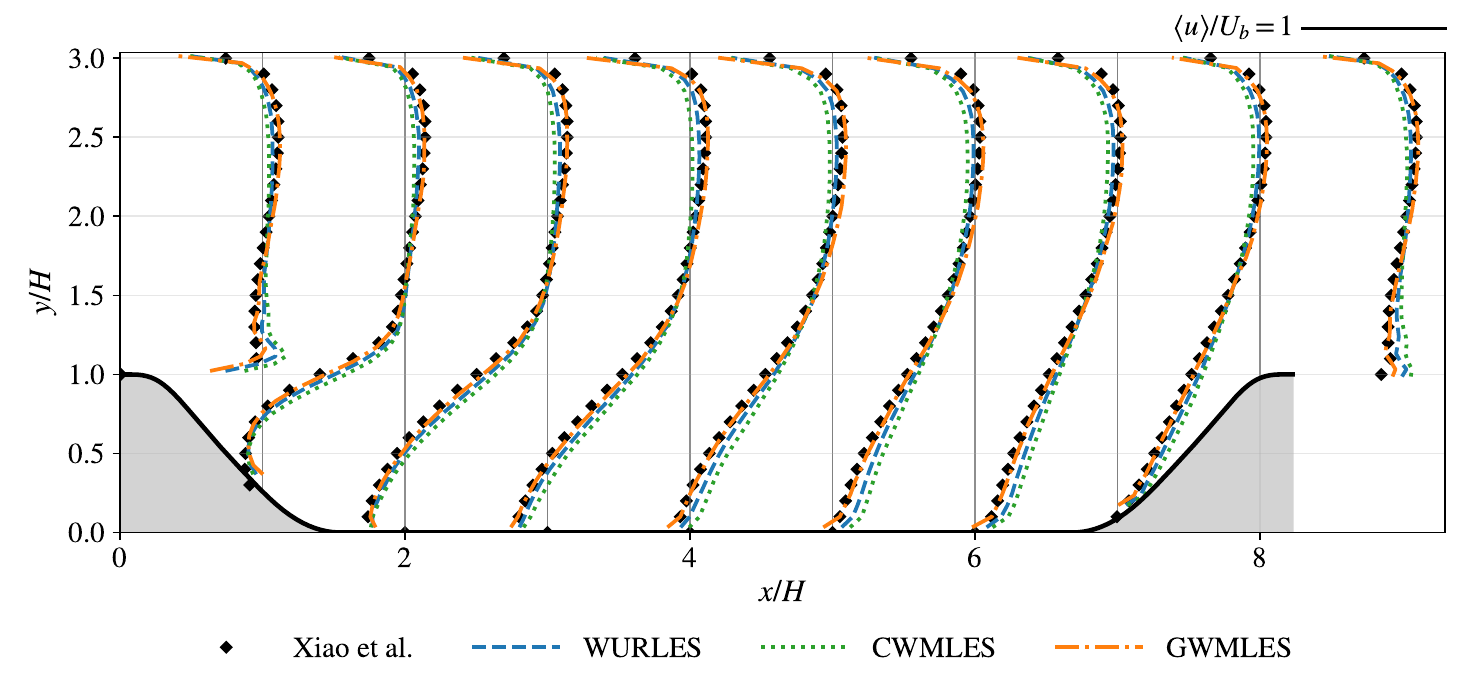}
\caption{\label{fig:gen_a08_umean}Mean streamwise velocity profiles at $x/H = 0$--$8$ for $Re = 5600$, $\alpha = 0.8$. Black diamonds: DNS of Xiao \textit{et al.}\cite{xiao_flows_2020}; blue dashed: WURLES; green dotted: CWMLES; orange dash-dotted: GWMLES. Offsets as in Fig.~\ref{fig:apost_umean_a10}.}
\end{figure*}

Fig.~\ref{fig:gen_a08_umean} shows the mean velocity. GWMLES improves on WURLES and CWMLES throughout the domain, most visibly in the recirculation region.

\begin{figure*}
\centering
\includegraphics[scale=0.6]{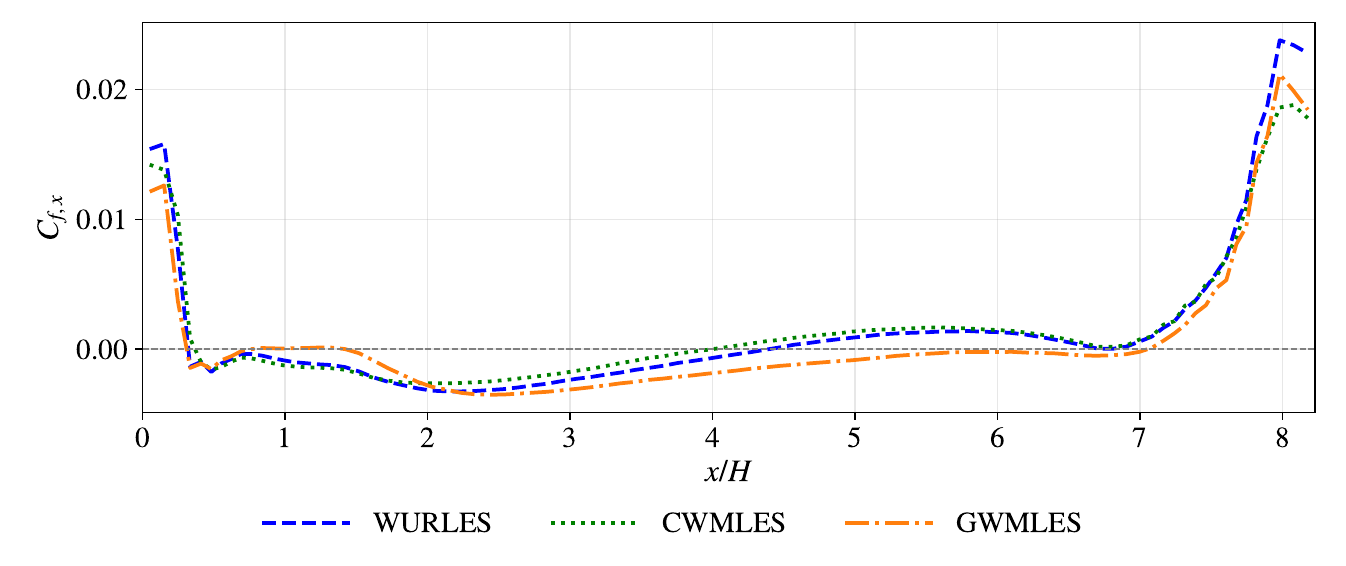}
\caption{\label{fig:gen_a08_cf}Time-mean skin friction coefficient $C_{f,x}$ for $Re=5600$, $\alpha=0.8$. Blue dashed: WURLES; green dotted: CWMLES; orange dash-dotted: GWMLES.}
\end{figure*}

Fig.~\ref{fig:gen_a08_cf} shows $C_{f,x}$. Since a reliable $C_{f,x}$ distribution cannot be obtained from the DNS, only WURLES, CWMLES and GWMLES are shown. The $C_{f,x}$ of WURLES and CWMLES becomes positive at $x/H \approx 4$--$4.4$ and is about $+0.0015$ for $x/H \approx 5$--$6.5$, whereas that of GWMLES stays just below zero ($|C_{f,x}| < 5\times10^{-4}$) for $x/H \approx 5$--$7$. The cell-scale scatter of GWMLES is small ($2.1\times10^{-5}$ r.m.s.).

The separation quantities are given in Table~\ref{tab:sep_a08}. In the DNS, the separation and reattachment points are obtained from the sign change of the tangential velocity at $0.006H$ from the wall; in the LES, they are obtained from $C_{f,x}$ with the rule of Table~\ref{tab:sep_a10_val}. WURLES and CWMLES predict the reattachment point $0.83H$ and $1.23H$ upstream of the DNS ($5.22H$). Since the $C_{f,x}$ of GWMLES stays just below zero, the rule places its reattachment point at the foot of the next hill ($7.05H$, $+1.83H$). The wall stress of the DNS is also close to zero in this region; after reattaching at $5.22H$, the DNS has a small separation region at the foot ($6.44H$--$7.04H$). In such a region, the reattachment point is sensitive to small differences near zero. The methods are therefore compared with the reattachment point defined as the position where $C_{f,x}$ exceeds $-\varepsilon$, for several values of $\varepsilon$ (Table~\ref{tab:a08_eps}). For $\varepsilon = 2.5\times10^{-4}$--$1\times10^{-3}$, the differences from the DNS are $-0.97H$ to $-1.43H$ for WURLES, $-1.41H$ to $-1.83H$ for CWMLES and $+0.44H$ to $-0.44H$ for GWMLES, so that GWMLES is closest to the DNS for every $\varepsilon > 0$. The reattachment point of GWMLES, however, moves by $1.4H$--$2.3H$ with $\varepsilon$, much more than those of the other methods ($0.14H$--$0.60H$). The separation point also lies at the margin of the rule because of a short positive region downstream of the crest ($0.76H$--$1.43H$), and $L_\mathrm{sep}$ ($5.63H$, $+11.2\%$) and $L_\mathrm{std}$ ($0.48H$) include the instability of these detections. At this geometry, the separation quantities of GWMLES depend strongly on the detection criterion.

\begin{table}[t]
  \caption{Separation point $x_\mathrm{sep}$, reattachment point $x_\mathrm{reat}$ and separation length $L_\mathrm{sep}$ at $Re=5600$, $\alpha=0.8$ (geometry not included in training). Quantities and separation rule as in Table~\ref{tab:sep_a10_val}; $\Delta x_\mathrm{reat}$ as in Table~\ref{tab:sep_a10}.}
  \label{tab:sep_a08}
  \centering
  \begin{tabular}{lccccc}
    \hline\hline
    Method & $x_\mathrm{sep}/H$ & $x_\mathrm{reat}/H$ & $\Delta x_\mathrm{reat}/H$ & $L_\mathrm{sep}/H$ & Error (\%) \\
    \hline
    Xiao \textit{et al.}\cite{xiao_flows_2020} & 0.16 & 5.22 & -- & 5.06 & -- \\
    WURLES & 0.32 & 4.39 & $-$0.83 & 4.07 & $-$19.6 \\
    CWMLES & 0.37 & 3.99 & $-$1.23 & 3.62 & $-$28.4 \\
    GWMLES & 1.43 & 7.05 & $+$1.83 & 5.63 & $+$11.2 \\
    \hline\hline
  \end{tabular}
\end{table}
\begin{table}[t]
  \caption{Sensitivity of the reattachment point $x_\mathrm{reat}/H$ at $\alpha=0.8$ to the threshold $\varepsilon$ (difference from the DNS value $5.22H$ in parentheses). The reattachment point is the position where $C_{f,x}$ exceeds $-\varepsilon$; $\varepsilon = 0$ corresponds to the rule of Table~\ref{tab:sep_a10_val}.}
  \label{tab:a08_eps}
  \centering
  \begin{tabular}{lccc}
    \hline\hline
    $\varepsilon$ & WURLES & CWMLES & GWMLES \\
    \hline
    0 (rule) & 4.39 ($-$0.83) & 3.99 ($-$1.23) & 7.05 ($+$1.83) \\
    $2.5\times10^{-4}$ & 4.25 ($-$0.97) & 3.81 ($-$1.41) & 5.66 ($+$0.44) \\
    $5\times10^{-4}$ & 4.10 ($-$1.12) & 3.67 ($-$1.55) & 5.30 ($+$0.08) \\
    $1\times10^{-3}$ & 3.79 ($-$1.43) & 3.39 ($-$1.83) & 4.78 ($-$0.44) \\
    \hline\hline
  \end{tabular}
\end{table}

\subsection{Generalization to $\alpha = 1.5$}
\label{sec:gen_alpha_15}

The second geometric test uses the hill shape $\alpha = 1.5$. Whereas $\alpha = 0.8$ lies between the two training geometries ($\alpha = 1.0$ and $\alpha = 0.5$) and therefore represents an interpolation, $\alpha = 1.5$ lies outside the training range and constitutes a genuine extrapolation in geometry. The reference is again the DNS of Xiao \textit{et al.}\cite{xiao_flows_2020}.

\begin{figure*}
\centering
\includegraphics[scale=0.6]{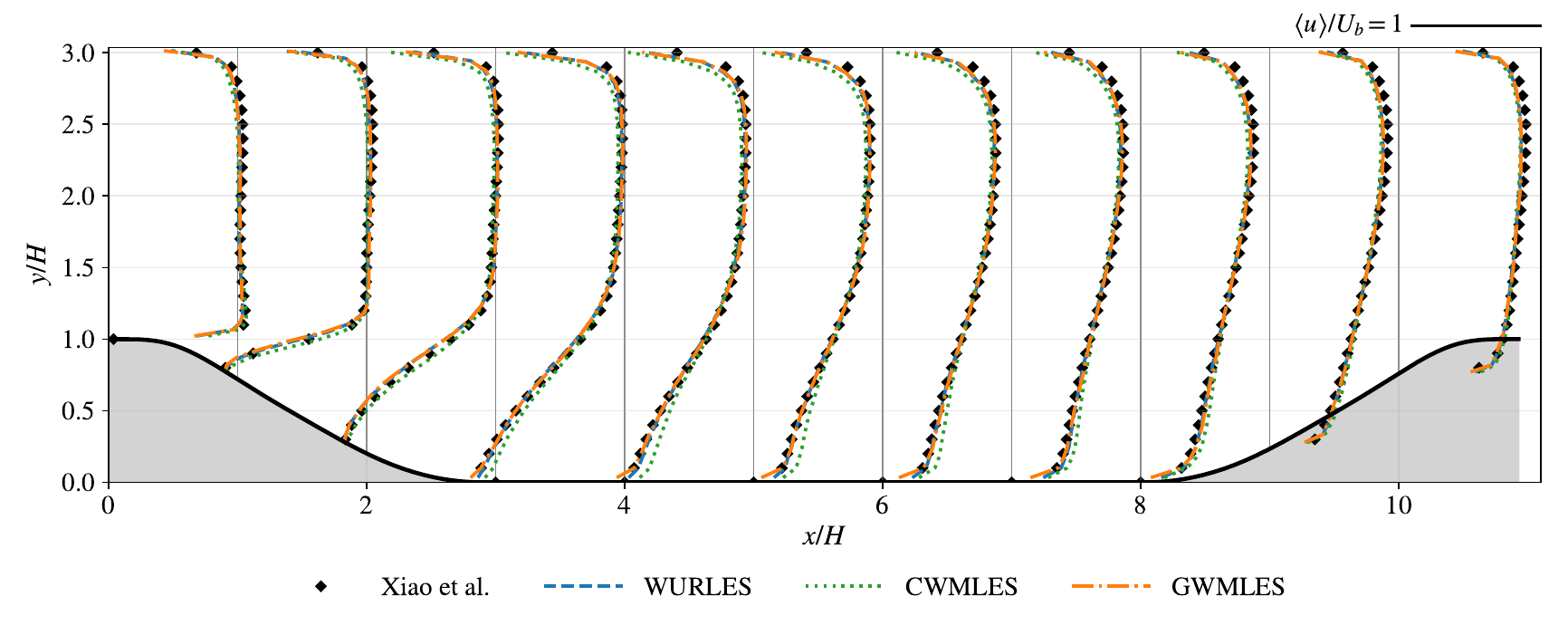}
\caption{\label{fig:gen_a15_umean}Mean streamwise velocity profiles at $x/H = 0$--$10$ for $Re = 5600$, $\alpha = 1.5$. Black diamonds: DNS of Xiao \textit{et al.}\cite{xiao_flows_2020};blue dashed: WURLES; green dotted: CWMLES; orange dash-dotted: GWMLES. Offsets as in Fig.~\ref{fig:apost_umean_a10}.}
\end{figure*}

Fig.~\ref{fig:gen_a15_umean} shows the mean velocity profiles. In this case, the mean velocity of WURLES itself already agrees well with the DNS. Consequently, GWMLES does not show a large improvement in the mean velocity, but, importantly, it does not degrade it either.

\begin{figure*}
\centering
\includegraphics[scale=0.6]{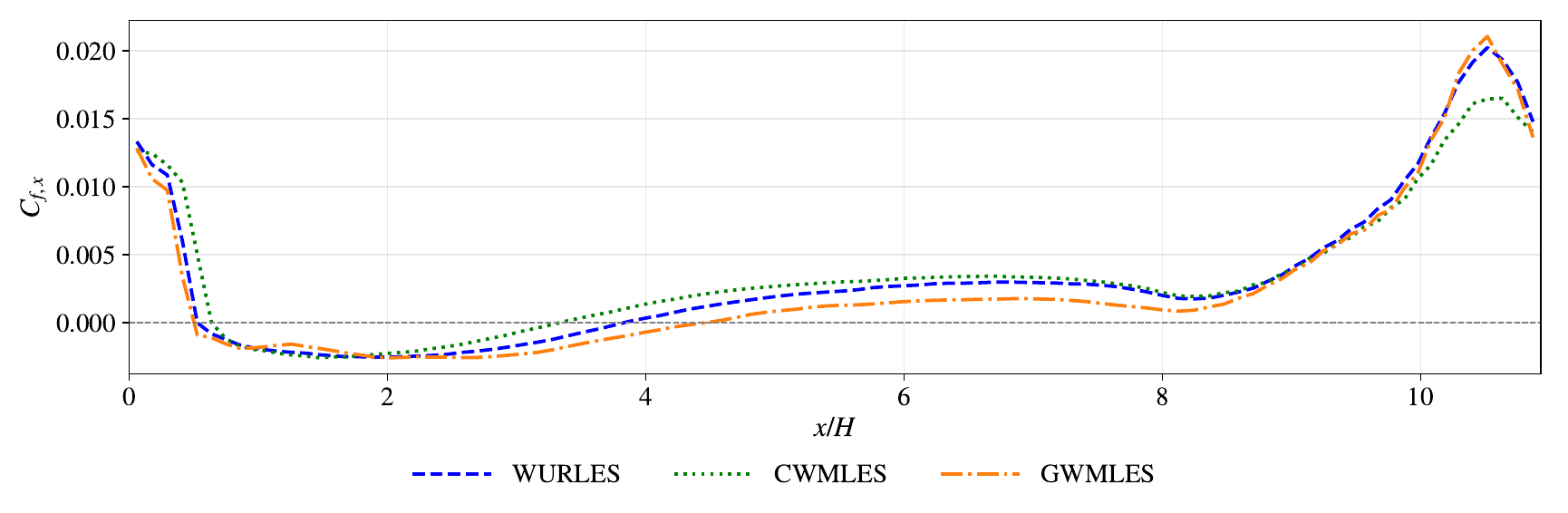}
\caption{\label{fig:gen_a15_cf}Time-mean skin friction coefficient $C_{f,x}$ for $Re=5600$, $\alpha=1.5$. Blue dashed: WURLES; green dotted: CWMLES; orange dash-dotted: GWMLES.}
\end{figure*}

Fig.~\ref{fig:gen_a15_cf} shows the time-mean skin friction coefficient $C_{f,x}$. As for $\alpha = 0.8$, the DNS is not shown. WURLES and CWMLES separate at nearly the same point, but WURLES reattaches further downstream ($3.82H$, against $3.33H$), and the windward peak of CWMLES is lower. Compared with both, GWMLES separates further upstream and reattaches further downstream. The cell-scale scatter of GWMLES is small ($4.7\times10^{-5}$ r.m.s.).

The separation quantities are summarized in Table~\ref{tab:sep_a15}. WURLES and CWMLES underpredict the separation length by $11.9\%$ and $28.2\%$, respectively. GWMLES gives $L_\mathrm{sep} = 3.95H$ ($+5.5\%$), the smallest error of the three methods, and its reattachment point differs from the DNS by $+0.24H$ (WURLES $-0.39H$, CWMLES $-0.88H$).

\begin{table}[t]
  \caption{Separation point $x_\mathrm{sep}$, reattachment point $x_\mathrm{reat}$ and separation length $L_\mathrm{sep}$ at $Re=5600$, $\alpha=1.5$ (geometry not included in training). Quantities and separation rule as in Table~\ref{tab:sep_a10_val}; $\Delta x_\mathrm{reat}$ as in Table~\ref{tab:sep_a10}.} %
  \label{tab:sep_a15}
  \centering
  \begin{tabular}{lccccc}
    \hline\hline
    Method & $x_\mathrm{sep}/H$ & $x_\mathrm{reat}/H$ & $\Delta x_\mathrm{reat}/H$ & $L_\mathrm{sep}/H$ & Error (\%) \\
    \hline
    Xiao \textit{et al.}\cite{xiao_flows_2020} & 0.47 & 4.21 & -- & 3.74 & -- \\
    WURLES & 0.53 & 3.82 & $-$0.39 & 3.30 & $-$11.9 \\
    CWMLES & 0.64 & 3.33 & $-$0.88 & 2.69 & $-$28.2 \\
    GWMLES & 0.50 & 4.45 & $+$0.24 & 3.95 & $+$5.5 \\
    \hline\hline
  \end{tabular}
\end{table}

The two geometries thus give different results. At $\alpha = 1.5$, outside the training range, GWMLES is closer to the DNS than WURLES and CWMLES in both the separation length and the reattachment point, and removes $38\%$ of the reattachment error of WURLES. At the intermediate geometry $\alpha = 0.8$, the reattachment point of GWMLES depends strongly on the detection criterion because of the long region of nearly zero wall stress. Since the input channels are made dimensionless with $U_b$ and $H$, the model can be applied to other geometries without retraining, but the $d_h$ channel is also used as information on the position along the hill (Sec.~\ref{sec:importance}). The result at $\alpha = 0.8$ shows that the transferability to other geometries is not complete; directions for improvement, including conditioning the input on the local surface curvature, are discussed in Sec.~\ref{sec:conclusions}.

\section{Computational cost}
\label{sec:cost}

The practical motivation for wall modeling is the reduction of computational cost relative to WRLES. This section evaluates the overhead introduced by the online inference of the generator and the overall computational cost of the proposed GWMLES. The aim here is to demonstrate that GWMLES operates at a practically acceptable cost; a detailed performance-optimization study is beyond the scope of this paper.

All simulations were performed on a compute node with two sockets of Intel(R) Xeon(R) CPU E5-2650 v4 @ 2.20GHz (12 physical cores per socket, 24 physical cores in total, 48 logical threads with hyperthreading). All simulations in this section use 16 MPI ranks, i.e.\ 16 of the 24 physical cores. The generator inference is implemented as an OpenFOAM boundary condition (\texttt{fvPatchVectorField}) and is invoked directly within the same process as the solver; there is accordingly no communication with a separate process or service, and no inter-process communication overhead is incurred. Inference is performed using libtorch 2.6.0 (pre-cxx11 ABI, FP32), with the generator converted to and executed as a TorchScript model.

To build the patches, the input values of all wall columns are gathered on all processes before the inference; each process then evaluates only the patches of its own wall faces in one batch. Since this collective communication must be called by all processes at the same time, the inference is synchronized across processes by the common time-step index. The number of inference threads is fixed to one (\texttt{torch::set\_num\_threads(1)}).

Table~\ref{tab:cost} compares the computational cost of the different methods at $Re = 5600$, $\alpha = 1.0$. Because WRLES and the coarse-grid methods (WURLES, CWMLES, GWMLES) use different time-step sizes ($\Delta t = 0.01$ for WRLES versus $\Delta t = 0.05$ for the others), a naive comparison at equal step counts is not meaningful: WRLES would then cover only $1/5$ of the physical time of the coarse-grid runs. The table therefore reports the wall-clock time required to advance the same physical time, $T = tU_b/H = 100$.

\begin{table}
\caption{\label{tab:cost}Computational cost at $Re = 5600$, $\alpha = 1.0$,
given as the wall-clock time with 16 MPI ranks required to advance the physical
time $T = tU_b/H = 100$.}
\begin{ruledtabular}
\begin{tabular}{lccc}
Method & Grid points & Wall-clock time (h) & Relative cost \\
\hline
WRLES  & $4.7\times10^6$ & 9:15:29 & 1.000 \\
WURLES & $4.9\times10^4$ & 0:00:51 & 0.0015 \\
CWMLES & $4.9\times10^4$ & 0:01:46 & 0.0032 \\
GWMLES & $4.9\times10^4$ & 0:02:11 & 0.0039 \\
\end{tabular}
\end{ruledtabular}
\end{table}

Since the three coarse-grid methods use the same time-step size $\Delta t = 0.05$, the times in Table~\ref{tab:cost} correspond to the same number of time steps (2000), and the overhead of the inference of GWMLES can be read directly from the table. The computational time of GWMLES is about 2.6 times that of WURLES and about 1.2 times that of CWMLES. This value includes the effects of performing the inference only once every $N = 20$ steps and of evaluating, on each process, only the patches of its own wall faces in one batch. Since there is one patch per wall face, the cost of the inference is proportional to the number of wall faces. Compared at the same physical time, the overall cost of GWMLES is about $0.4\%$ of that of WRLES. Further acceleration, such as parallelization or multithreading of the inference, is left for future work.

We note further that the larger time-step size of the coarse-grid simulations relative to WRLES ($\Delta t = 0.05$ versus $0.01$) results from the Courant–Friedrichs–Lewy condition on the coarser grid; this difference in time-step size, in addition to the reduction in the number of grid points, is itself a contributing factor to the cost difference. This effect is already incorporated into the physical-time-based comparison in the table above.

\section{Conclusions}
\label{sec:conclusions}

A patch-based adversarial wall model was developed and coupled online with LES of separated turbulent flows over periodic hills. The model estimates the two components of the wall shear stress from a local $12\times12$ patch of outer-layer flow data using a U-Net generator trained in the WGAN-GP framework, and applies the predicted stress via a body-force formulation that respects the local wall geometry. The design rests on the assumption that the dominant information needed to estimate the wall shear stress is contained in a local region of the resolved outer-layer flow; the patch size was selected by an \textit{a priori} comparison.

The main findings are as follows.

First, the model predicts wall-stress distributions that are statistically consistent with the reference solution, without access to the reference solution, using only local outer-layer information (\textit{a priori}, with the tiled assembly used in training). In the coupled simulation at $Re = 5600$, $\alpha = 1.0$, GWMLES predicted the reattachment point within $0.17H$ of the DNS ($4.87H$, against $5.04H$) and reduced the separation-length error from $-30.9\%$ (WURLES) and $-40.0\%$ (CWMLES) to $-7.0\%$. The mean velocity, and the Reynolds stresses in the separated region, agreed closely with WRLES at the coarse-grid resolution. A control simulation in which the mean WRLES wall stress is imposed without the network (PMLES) gave nearly the same mean velocity and a comparable reattachment point ($4.68H$). The mean momentum removed at the wall, however, was about 2.2 times the reference for GWMLES and 1.6 times for PMLES, so that the agreement of the mean flow cannot be explained by the mean wall stress alone. The separation quantities are sensitive to the coupling parameter $N$, which was selected by an \textit{a posteriori} comparison at the training condition. The reduction of the windward peak of $C_{f,x}$ was attributed mainly to the body-force coupling. At $\alpha = 0.5$, GWMLES agreed with WRLES within $0.15H$ in both the separation and the reattachment point, with a separation-length error of $-3.4\%$; the reattachment points of all methods, however, were close to the DNS, and the differences between the methods arose mainly from the presence or absence of the weak positive region downstream of the crest.

Second, within the present loss formulation, the adversarial term is needed both to locate the predicted wall-stress pattern and to retain its temporal variability. In an \textit{a priori} comparison with a generator trained with the same objective but without the adversarial term (three seeds each), the error of the time-mean $C_{f,x}$ was about eight times larger without the adversarial term, the temporal fluctuations dropped to $0.37$ of the reference, and the predicted pattern was displaced downstream by up to $1.6H$, because the remaining loss terms are insensitive to such a shift when inputs and targets are not synchronized. In the \textit{a priori} tests, the pressure-gradient channels were needed to predict the $C_{f,x}$ peak on the windward slope (this peak is not reproduced in the coupled simulations). The $12\times12$ input patch gave the smallest spectral errors ($e_x$, $e_z$) among the patch sizes tested, whereas the differences in the error of the time-mean $C_{f,x}$ were comparable to the seed-to-seed scatter.

Third, without retraining, at $Re = 10595$ on the training geometry and for the geometry $\alpha = 1.5$ outside the training range, GWMLES was closer to the DNS than WURLES and CWMLES in both the separation length and the reattachment point. At $Re = 10595$, with the input plane placed at the training height in outer units, it reduced the separation-length error from $-45.4\%$ (WURLES) and $-52.6\%$ (CWMLES) to $-6.7\%$; its reattachment point differed from the DNS by $-0.03H$, removing $98\%$ of the error of WURLES, and moved with $Re$ by $-0.39H$, against $-0.53H$ in the DNS. The mean velocity, however, did not visibly improve at this Reynolds number, and the reattachment point is determined from the wall stress in the first cell, which is directly influenced by the coupling. At $\alpha = 1.5$, it reduced the separation-length error from $-11.9\%$ and $-28.2\%$ to $+5.5\%$, and its reattachment point differed from the DNS by $+0.24H$, removing $38\%$ of the error of WURLES. For the intermediate geometry $\alpha = 0.8$, by contrast, the reattachment point depended strongly on the detection criterion because of a long region in which $C_{f,x}$ stays just below zero: with the rule, it lies at the foot of the next hill ($+1.83H$), and with a threshold $\varepsilon = 2.5\times10^{-4}$--$1\times10^{-3}$ it differs from the DNS by $+0.44H$ to $-0.44H$, the closest of the three methods. Each case was computed on a single coarse grid, and the dependence on the grid resolution was not examined.

Fourth, the overall cost of GWMLES is about $0.4\%$ of that of WRLES for the same physical time, and about 1.2 times that of CWMLES and 2.6 times that of WURLES on the same grid. The cost of the inference is proportional to the number of wall faces (Sec.~\ref{sec:cost}).

Several limitations indicate directions for future work. Since the training pairs are not time-synchronized, the instantaneous correspondence between the input and the predicted wall stress cannot be verified. The network has no information about $\nu$ and is trained on two geometries at a single Reynolds number, so it cannot be expected to represent the Reynolds-number dependence of the wall stress in general. The result at $\alpha = 0.8$ shows that its transferability to other geometries is incomplete. All coupled simulations use a single trained model, and the seed dependence of the coupled results was not evaluated. The method has parameters that are chosen for the problem ($\gamma$, $N$, the input height, and the patch size), and the separation quantities are sensitive to $N$. Training over a wider range of geometries and Reynolds numbers, conditioning the input on the local surface curvature, and verification on finer and coarser grids are the next steps. Furthermore, the present validation is limited to the smooth walls of periodic hills at moderate Reynolds numbers; higher Reynolds numbers, rough walls, and more complex geometries such as the Ahmed body will be investigated in future work.

\begin{acknowledgments}
Takumi Endo thanks the Studienstiftung des deutschen Volkes for financial
support. In the preparation of this manuscript, Takumi Endo used Grammarly
for grammar checking and AI-assisted tools (ChatGPT/Claude) for language
editing and revision. All content was reviewed and verified by Takumi Endo,
who is responsible for the accuracy and integrity of the work.
\end{acknowledgments}

\section*{AUTHOR DECLARATIONS}

\subsection*{Conflict of Interest}
The authors have no conflicts to disclose.

\subsection*{Author Contributions}

\textbf{Takumi Endo}: Conceptualization (lead); Data curation (lead); Formal analysis (lead); Funding acquisition (lead); Investigation (lead); Methodology (lead); Software (lead); Validation (lead); Visualization (lead); Writing -- original draft (lead); Writing -- review \& editing (equal).

\textbf{Thomas Indinger}: Project administration (lead); Resources (lead); Supervision (lead); Writing -- review \& editing (equal).

\section*{DATA AVAILABILITY STATEMENT}
The data that support the findings of this study are available from the
corresponding author upon reasonable request.

\appendix
\section{Generator details}
\label{app:generator}
 
The generator is a U-Net consisting of a two-stage encoder, a bottleneck, and a two-stage decoder with skip connections (Section~\ref{sec:architecture}). Each block consists of two layers of Conv2d $\rightarrow$ InstanceNorm $\rightarrow$ LeakyReLU(0.2). Downsampling is performed by $2\times2$ MaxPooling (stride 2), and upsampling by $2\times2$ transposed convolution (stride 2). Table~\ref{tab:gen_arch} summarizes the architecture details.
 
\begin{table}
\caption{\label{tab:gen_arch}Generator architecture. Input: $12\times12\times7$; output: $8\times8\times2$ (central crop).}
\begin{ruledtabular}
\begin{tabular}{lcccc}
Stage & Layer & Channels & Kernel & Output size \\
\hline
Encoder 1    & Conv2d $\times 2$        & 32  & $3\times3$ & $12\times12$ \\
Down 1       & MaxPool2d                 & 32  & $2\times2$ & $6\times6$   \\
Encoder 2    & Conv2d $\times 2$        & 64  & $3\times3$ & $6\times6$   \\
Down 2       & MaxPool2d                 & 64  & $2\times2$ & $3\times3$   \\
Bottleneck   & Conv2d $\times 2$        & 128 & $3\times3$ & $3\times3$   \\
Up 1         & ConvTranspose2d           & 64  & $2\times2$ & $6\times6$   \\
Decoder 1    & Conv2d $\times 2$        & 64  & $3\times3$ & $6\times6$   \\
Up 2         & ConvTranspose2d           & 32  & $2\times2$ & $12\times12$ \\
Decoder 2    & Conv2d $\times 2$        & 32  & $3\times3$ & $12\times12$ \\
\multirow{2}{*}{Output} &\multirow{2}{*}{Conv2d} &\multirow{2}{*}{2} &\multirow{2}{*}{$1\times1$} &$12\times12$\\
&&&&($\to 8\times8$ crop) \\
\end{tabular}
\end{ruledtabular}
\end{table}
 
Both the downsampling and upsampling layers use a stride of 2. The $3\times3$ convolutions use zero padding of one cell, so that they preserve the size of the feature maps. The outputs of Up 1 and Up 2 are concatenated, along the channel dimension, with the corresponding encoder outputs (Encoder 2 and Encoder 1, respectively) via skip connections before being passed to the decoder convolutional layers. The final output is reduced to two channels by a $1\times1$ convolution, after which the central $8\times8$ region is cropped to obtain the output.
 
For the patch-size comparison in Sec.~\ref{spatialextent}, the same architecture is used for the $8\times8$ input, whereas the $4\times4$ input uses a single encoder and decoder stage.

No special weight-initialization scheme was applied; the default PyTorch initialization was used (Kaiming uniform, $a=\sqrt{5}$, for convolutional layers). The model was trained using the Adam optimizer with a learning rate of $1\times10^{-4}$, $\beta_1 = 0.0$, $\beta_2 = 0.9$, and a batch size of 32, for a maximum of 500 epochs. The learning rate was linearly decayed from its initial value to $1\%$ of that value over the 500 epochs. The loss weights were $\lambda_{GP} = 10.0$, $\lambda_{mean} = 1.0$, $\lambda_{L1} = 10.0$, $\lambda_{spec} = 1.0$, and $\lambda_{adv} = 0.1$. The critic (discriminator) was updated five times for every generator update. Training was terminated early if the generator loss did not improve for 200 consecutive epochs. No validation set was used; the checkpoint with the lowest generator training loss was used for all \textit{a priori} tests and coupled simulations.
 
\section{Discriminator details}
\label{app:discriminator}
 
The discriminator (critic) consists of four convolutional layers with Spectral Normalization applied, followed by fully connected layers that output a scalar score. Each convolutional layer is followed by $2\times2$ MaxPooling (stride 2). The input is a full wall-stress field ($96\times16\times2$), either generated ($\mathbf{x}_{\mathrm{gen}}$) or coarse-grained from WRLES ($\mathbf{x}_{\mathrm{ref}}$).
Table~\ref{tab:disc_arch} summarizes the architecture details.
 
\begin{table}
\caption{\label{tab:disc_arch}Discriminator architecture. Input: $96\times16\times2$ wall-stress field.}
\begin{ruledtabular}
\begin{tabular}{lcccc}
Layer & Channels & Kernel & Stride & 
\begin{tabular}{c} 
Output\\ size 
\end{tabular} \\
\hline
SN-Conv2d 1 + Pool & 16 & $3\times3$ (+$2\times2$ pool) & 1 (+2) & $48\times8$ \\
SN-Conv2d 2 + Pool & 32 & $3\times3$ (+$2\times2$ pool) & 1 (+2) & $24\times4$ \\
SN-Conv2d 3 + Pool & 64 & $3\times3$ (+$2\times2$ pool) & 1 (+2) & $12\times2$ \\
SN-Conv2d 4 + Pool & 64 & $3\times3$ (+$2\times2$ pool) & 1 (+2) & $6\times1$  \\
Fully connected 1  & 128 & --- & --- & --- \\
Fully connected 2  & 1   & --- & --- & scalar \\
\end{tabular}
\end{ruledtabular}
\end{table}
 
Each convolutional layer applies Spectral Normalization followed by a ReLU activation, and is then followed by $2\times2$ MaxPooling. After the four convolutional blocks, the resulting feature map ($64$ channels $\times 6 \times 1$) is flattened and passed through a fully connected layer (128 units, ReLU activation), followed by a final fully connected layer that outputs the scalar score. As is usual for a WGAN critic, no sigmoid is applied to the output, so the score is not restricted to $[0,1]$.

\section{Estimation of the correlation time scale of the wall shear stress}
\label{app:Tint}

To assess the time scale over which the instantaneous wall shear
stress $\tau_{wx}(t)$ retains memory of its past state --- used in the
discussion of the relaxation coefficient $\gamma$ in
Sec.~\ref{sec:coupling_sensitivity} --- the temporal autocorrelation of $\tau_{wx}$ is
evaluated from WRLES data at the native solver time-step resolution
($\Delta t = 0.01$, saved at every step over 500 snapshots, i.e.\ a
total record length of $tU_b/H= 5$) at $Re=5600$, $\alpha=1.0$.

Denoting the fluctuating component as
$\tau_{wx}'(t) = \tau_{wx}(t) - \langle \tau_{wx} \rangle$, the normalized
autocorrelation function is defined as
\begin{equation}
  R(s) = \frac{\langle \tau_{wx}'(t)\,\tau_{wx}'(t+s) \rangle}
                 {\langle \tau_{wx}'(t)^2 \rangle},
\end{equation}
and the integral time scale is given by
\begin{equation}
  T_{\mathrm{int}} = \int_0^{\infty} R(s)\, \mathrm{d}s.
\end{equation}

\begin{figure}[h]
  \centering
  \includegraphics[scale=0.6]{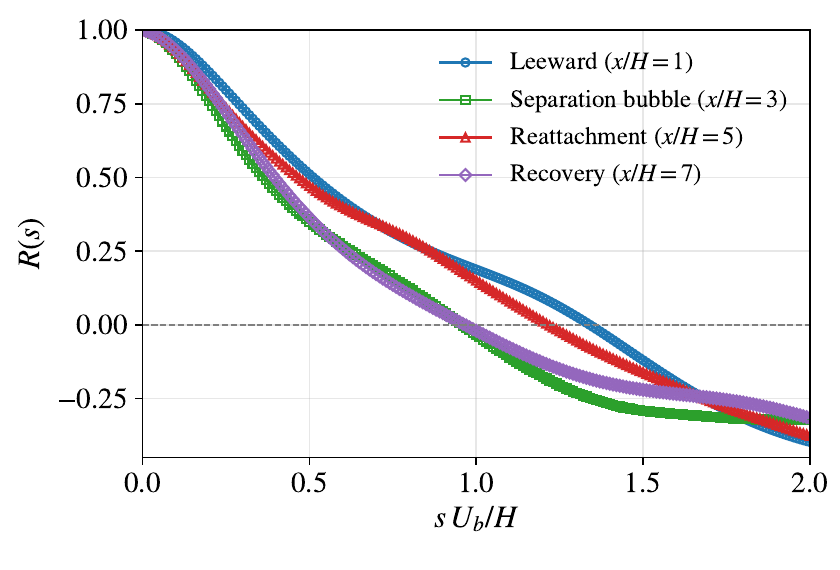}
  \caption{Normalized autocorrelation $R(s)$ of $\tau_{wx}$ at the four monitor points of Table~\ref{tab:Tint} (WRLES, $Re=5600$, $\alpha=1.0$). The sampling interval is $\Delta t = 0.01$.}
  \label{fig:Rtau}
\end{figure}

In practice, $T_{\mathrm{int}}$ is evaluated by truncating the
integral at the first zero crossing of $R(s)$. $R(s)$ is computed for each wall face, with $\langle\cdot\rangle$ denoting the average over the record, and then averaged over the faces in the spanwise direction. This is done at four streamwise monitor points spanning the leeward-APG region, the separation bubble, the reattachment region, and the recovery region (Table~\ref{tab:Tint}); the corresponding autocorrelation functions are shown in Fig.~\ref{fig:Rtau}.

At all four points, $R(s)$ decreases slowly: after one sampling interval it is above $0.99$, and it first crosses zero at $s \approx 1.0$--$1.3$. The resulting integral time scale is $T_{\mathrm{int}} \approx 0.42$--$0.59$ (Table~\ref{tab:Tint}), i.e.\ well resolved by the sampling interval. Because the record length ($tU_b/H = 5$) is only about 8--12 times $T_{\mathrm{int}}$, these values are rough estimates: extending the record from $tU_b/H=4$ to $5$ changes $T_{\mathrm{int}}$ at $x/H=1$ and $5$ from $0.37$ to $0.59$ and $0.54$, and by at most $0.03$ at $x/H=3$ and $7$. 
The negative values of $R(s)$ beyond the first zero crossing are not interpreted.

\begin{table}[h]
  \centering
  \caption{Temporal autocorrelation $R(s)$ of $\tau_{wx}$ at
  representative streamwise locations, its first zero crossing $s_0$ and the integral time scale $T_{\mathrm{int}}$ (integral up to $s_0$), estimated from WRLES data at
  native solver resolution ($Re=5600$, $\alpha=1.0$, $\Delta t = 0.01$, record length $tU_b/H=5$). $R(0.5)$ and $R(1.0)$ are the correlations at the update intervals $N\Delta t$ for $N=10$ and $N=20$ (baseline).}
  \label{tab:Tint}
  \begin{tabular}{lcccccc}
    \hline
    Location & $x/H$ & $R(0.01)$ & $R(0.5)$ & $R(1.0)$ & $s_0$ & $T_{\mathrm{int}}$ \\
    \hline
    Leeward (APG region)  & 1 & 1.00 & 0.51 & 0.19 & 1.34 & 0.59 \\
    Separation bubble     & 3 & 1.00 & 0.35 & $-$0.03 & 0.96 & 0.42 \\
    Reattachment          & 5 & 1.00 & 0.47 & 0.15 & 1.22 & 0.54 \\
    Recovery region       & 7 & 1.00 & 0.36 & $-$0.02 & 0.97 & 0.43 \\
    \hline
  \end{tabular}
\end{table}

The update interval of the baseline coupled simulation ($N\Delta t = 1.0$ for $N = 20$) is 1.7--2.4 times $T_{\mathrm{int}}$ and close to the first zero crossing, and the correlation at this interval is $R(1.0) = -0.03$--$0.19$. With the baseline setting, successive updates therefore see nearly uncorrelated fields. For $N = 10$ ($N\Delta t = 0.5$), in contrast, the correlation is 0.35--0.51, so that successive updates see correlated fields. The behavior for $\gamma = 1$, $N = 10$ (Sec.~\ref{sec:coupling_sensitivity}) can therefore not be explained by a lack of temporal correlation of the wall stress.

\end{document}